\documentclass[10pt]{article}
\usepackage{amsmath, amssymb, graphicx, color, setspace}
\IfFileExists{dsfont.sty}{\usepackage{dsfont}\newcommand{\ind}{\mathds{1}}}{\newcommand{\ind}{\mathbf{1}}}
\usepackage[margin=1in]{geometry}
\usepackage[round,authoryear]{natbib}
\usepackage{booktabs}
\usepackage[hidelinks]{hyperref}
\usepackage{xcolor}

\newcommand{\e}[1]{\times 10^{#1}}
\newcommand{\nn}{\nonumber}
\newcommand{\eq}[1]{(\ref{#1})}
\newcommand{\eqs}[2]{(\ref{#1}) and (\ref{#2})}
\newcommand{\fig}[1]{Fig.~\ref{fig:#1}}
\newcommand{\figs}[2]{Figs.~\ref{fig:#1} and \ref{fig:#2}}
\newcommand{\SIref}[1]{SI Sect.~\ref{S-#1}}  %
\newcommand{\bigo}[1]{\mathcal{O}\!\left(#1\right)}  %

\newcommand{\freq}{f}        %
\newcommand{\fit}{w}         %
\newcommand{\rr}{r}          %
\newcommand{\nloci}{L}       %
\newcommand{\pA}{p}          %
\newcommand{\clset}{U}       %
\newcommand{\fU}{\freq_{\clset}} %
\newcommand{\bgsel}{\delta}  %
\newcommand{\LD}{D}          %
\newcommand{\ydrv}{y}        %
\newcommand{\Rres}{x}        %
\newcommand{\hy}{h_y}        %
\newcommand{\goff}{\nu}      %
\newcommand{\sres}{s}        %
\newcommand{\wD}{w_D}        %
\newcommand{\wO}{w_O}        %
\newcommand{\zoff}{z}        %
\newcommand{\pert}{\epsilon} %
\newcommand{\epsr}{\varepsilon} %
\newcommand{\sresc}{\sigma}  %
\newcommand{\bgselc}{\Delta} %
\newcommand{\ts}{\tilde t}   %
\newcommand{\Pv}{\pi}        %
\newcommand{\Yv}{\eta}       %
\newcommand{\Zv}{\zeta}      %
\newcommand{\Rv}{\xi}        %
\newcommand{\Jpd}{K}         %
\newcommand{\gen}[1]{\mathbf{#1}}
\newcommand{\gnum}[2]{#1_{\gen{#2}}}
\newcommand{\lft}[1]{\freq^{\le #1}_{\gen i}}   %
\newcommand{\rgt}[1]{\freq^{> #1}_{\gen i}}     %

\newcommand{\tauH}{\tau_0}

\newcommand{\push}{h}
\newcommand{\grow}{\lambda}
\newcommand{\udrv}{u_a}
\newcommand{\vdrv}{u_A}
\newcommand{\trdrv}{T}
\newcommand{\Hdrv}{H}
\newcommand{\Kregen}{G}
\newcommand{\xres}{\tilde x}
\newcommand{\eres}{e}
\newcommand{\Jslow}{\Sigma}
\newcommand{\Pdrv}{P_D}
\newcommand{\Poff}{P_O}
\newcommand{\Pres}{P_R}
\newcommand{\Ty}{T_y}
\newcommand{\kapy}{\kappa_y}
\newcommand{\Zoff}{Z_O}
\newcommand{\Mcl}{\phi}
\newcommand{\Toff}{\kappa_O}
\newcommand{\Gpush}{\Gamma}
\newcommand{\Qreg}{Q}
\newcommand{\gres}{\psi}
\newcommand{\Wleth}{W}
\newcommand{\fc}{\freq_c}
\newcommand{\lowpass}{\Phi}
\newcommand{\Xoff}{X}
\newcommand{\Jt}{J_t}
\newcommand{\xoff}{\vartheta}
\newcommand{\greg}{g}
\newcommand{\kres}{\kappa}
\newcommand{\bgres}{\Lambda}
\newcommand{\lr}{\theta}
\newcommand{\sgnx}{\chi}
\makeatletter
\renewcommand*\l@section[2]{\ifnum \c@tocdepth >\z@ \addpenalty\@secpenalty \addvspace{1.0em \@plus\p@}\setlength\@tempdima{2.3em}\begingroup \parindent \z@ \rightskip \@pnumwidth \parfillskip -\@pnumwidth \leavevmode \bfseries \advance\leftskip\@tempdima \hskip -\leftskip #1\nobreak\hfil \nobreak\hb@xt@\@pnumwidth{\hss #2\kern-\p@\kern\p@}\par \penalty\@highpenalty \endgroup \fi}
\makeatother
\begin{document}
\addtocontents{toc}{\protect\setcounter{tocdepth}{-10}}%

\title{Constant selection on haplotypes can maintain genetic diversity and lead to cycles and chaos}
\author{Daniel B. Weissman\\ \small Department of Physics, Emory University, Atlanta, GA 30322, USA}
\date{}
\maketitle

\begin{abstract}
It is generally believed that selection with constant, frequency-independent fitnesses can only maintain genetic variation if there is dominance, as in the classic example of heterozygote advantage.
This belief that selection on haplotypes cannot maintain diversity has been proven for a single locus, for loci in linkage equilibrium, and for two loci.
Here we show that the belief is false for three or more loci.
We give examples of stable polymorphic equilibria with three to six loci.
In addition to equilibria, we also find stable limit cycles and chaos.
This is the first time that constant, frequency-independent selection has been shown to lead to chaos, with or without dominance.
The three-locus examples share a common architecture, with one locus with a high-frequency polymorphism loosely linked to a pair of tightly linked loci carrying rare minor alleles, and the examples with more loci extend this architecture by adding additional loosely linked loci.
The basins of attraction and the regions of parameter space leading to these dynamics are fairly small, 
so it is unclear how prevalent they should be in natural populations, but their existence shows that even in this simplest setting evolution does not in general have a Lyapunov function, i.e., it is not optimizing anything, and that we are only beginning to understand the range of possible dynamics.
\end{abstract}

\section*{Introduction}

What determines the genetic diversity of a population?
One natural possibility is that the diversity is a balance between the influx of new alleles from mutation and loss of variation due to selection and drift.
But it is also possible that selection alone can be maintaining the diversity at some loci.
Clearly, if selection varies across space and time so as to create multiple distinct niches, 
or if it is frequency-dependent, with rare genotypes having higher fitness, it can act to maintain diversity.
Even in the absence of such effects, selection can maintain diversity in diploids if there is dominance. 
In the simple case of a single diploid locus with two alleles, if there is heterozygote advantage, both alleles will be maintained in the population, as in the famous explanation of the prevalence of 
sickle-cell anemia in populations that historically suffered from malaria.
But for haploid populations or diploid populations where there is no dominance and evolution can be described at the haplotype level, each haplotype has a fixed fitness that does not depend on what else is in the population, so there is no obvious way for selection to drive an allele to an intermediate frequency.
A long-standing, widely believed conjecture holds that in this case constant, frequency-independent selection always drives populations towards fixation by a single haplotype \citep{BartonNovakPaixao2014,MehtaPanageasPiliouras2015, NovakBarton2017,PontzFeldman2020}.

This conjecture is known to be true in limiting cases where one force is very weak or strong.
With no recombination the problem reduces to a single locus with many alleles, 
and the fittest allele trivially fixes.
In the opposite limit of extremely frequent recombination, such that different loci are in perfect linkage equilibrium with each other, the different loci can be seen as playing a potential game with each other, with the implication that mean fitness always increases and every polymorphic equilibrium is unstable \citep{MehtaPanageasPiliouras2015, NovakBarton2017}.
Similarly, if there is no epistasis, the population generically converges to fixation by a single haplotype \citep{KirzhnerLyubich1997};
\citet{NagylakiHofbauerBrunovsky1999}'s results imply that this is still true as long as epistasis is sufficiently weak compared to allelic selection and recombination.
Beyond these limiting cases, for the simple genetic architecture of two (non-neutral) biallelic loci, 
it has been shown that there is at most one polymorphic equilibrium, and it is always unstable \citep{Feldman1971,Rutschman1994,BankEtAl2012,PontzFeldman2020}.
For the general multilocus case with linkage disequilibrium, \citet{NovakBarton2017} computed the stability of equilibria at thousands of randomly sampled haplotype frequencies for up to six loci and found none that were stable.

Diploid two-locus models are a useful contrast.
There, stable polymorphisms are common, and the interplay of epistasis and linkage produces a rich equilibrium structure, with multiple stable equilibria and simultaneously stable states with and without linkage disequilibrium \citep{LewontinKojima1960, KarlinFeldman1970, FranklinFeldman1977, FeldmanLiberman1979}.
Mean fitness need not increase once recombination acts \citep{Moran1964}, and \citet{Akin1979, Akin1982, Akin1983} and \citet{Hastings1981} showed that constant viability selection on two diploid loci can even produce stable limit cycles, in continuous and discrete time respectively.
These examples depend on dominance, though, and the folklore that selection on haplotypes cannot do anything comparable has persisted.

In this manuscript we show that the folklore is wrong once there are three loci by
finding a family of stable polymorphic equilibria.
They all share a common architecture: a ``pivot'' locus segregating at intermediate frequency, loosely linked to two tightly linked ``partner'' loci whose minor alleles form a small cluster of haplotypes.
The pivot alleles are nearly selectively equivalent on the background of the common partner alleles, but have strong epistatic interactions with the minor partner alleles.
The pivot and the cluster form a negative feedback loop: the pivot frequency controls whether the cluster grows or shrinks, while the cluster shifts the frequency of the pivot allele.
The examples can be extended to more than three loci by adding additional loosely linked loci.
Tweaking the parameters of these three-locus equilibria can destabilize them through a Hopf bifurcation to produce a stable limit cycle; further still, the cycle goes through a cascade of period-doubling bifurcations to chaos.
While this manuscript was in preparation, \citet{ShenFeldman2026} independently found a stable three-locus polymorphism in a discrete-generation model, and showed numerically that beyond a bifurcation it gives way to an attracting oscillation.
Here we work in continuous time, explain the mechanism that stabilizes the equilibria, prove that a stable limit cycle exists, and show that the dynamics can be chaotic.

\section*{Model}

We consider an infinite, well-mixed population in which selection acts on haplotypes, with $\nloci$ biallelic loci arranged along a chromosome in the order $1, 2, \dots, \nloci$.
This describes haploid organisms and selection during a haploid phase of the life cycle, but also randomly mating diploids in which the fitness of an individual is the sum of the Malthusian fitnesses of its two haplotypes (in discrete time, the product), i.e., in which there is no dominance and no epistasis between alleles on different haplotypes.
We denote haplotypes by vectors $\gen i = (i_1, \dots, i_\nloci)$ with $i_k \in \{0,1\}$; when we write haplotypes out we use an uppercase letter for $i_k = 0$ and lowercase for $i_k = 1$ (so with three loci, $\gen i = (0,1,1)$ is $Abc$).
The frequency of haplotype $\gen i$ is $\gnum{\freq}{i}$, and its Malthusian fitness is $\gnum{\fit}{i}$, which is constant: it does not depend on time or on the haplotype frequencies.
The mean fitness is $\bar \fit = \sum_{\gen i} \gnum{\fit}{i} \gnum{\freq}{i}$.
Recombination occurs by crossovers between adjacent loci $k$ and $k+1$ at rate $\rr_k$.
When two haplotypes recombine with a crossover between loci $k$ and $k+1$, the new haplotype takes loci $1,\dots,k$ from one of them and loci $k+1, \dots, \nloci$ from the other.
For each haplotype $\gen i$, let $\lft{k}$ be the frequency of haplotypes that match $\gen i$ at loci $1, \dots, k$, and let $\rgt{k}$ be the frequency of haplotypes that match it at loci $k+1, \dots, \nloci$.
(For example, with three loci, $\freq^{\le 1}_{AbC}$ is the frequency of allele $A$, and $\freq^{>1}_{AbC} = \freq_{AbC} + \freq_{abC}$ is the frequency of the $bC$ haplotype at loci 2 and 3.)
Then the haplotype frequencies change as:
\begin{equation}
\frac{d\gnum{\freq}{i}}{dt} = (\gnum{\fit}{i} - \bar \fit)\gnum{\freq}{i} + \sum_{k=1}^{\nloci-1} \rr_k \left(\lft{k}\rgt{k} - \gnum{\freq}{i}\right).
\label{dynamics}
\end{equation}
\eq{dynamics} is the standard continuous-time limit of the discrete-generation model when selection and recombination are both weak on the single-generation time scale \citep{Nagylaki1993, Burger2000}, and is the model analyzed by \citet{NovakBarton2017}.
Only differences in fitness matter, so we are free to set the fitness of one haplotype to zero, and only ratios of rates matter, so we measure time in units of $1/\rr_1$, i.e., set $\rr_1 = 1$.
An equilibrium is stable if all eigenvalues of the Jacobian of \eq{dynamics}, restricted to the simplex of haplotype frequencies (i.e., $\sum_{\gen i} \gnum{\freq}{i} = 1$), have negative real parts.

Finding the equilibria of \eq{dynamics} is hard, but \citet{NovakBarton2017} pointed out that the inverse problem is much easier:
setting the left-hand side of \eq{dynamics} to zero and solving for the fitnesses gives
\begin{equation}
\gnum{\fit}{i} = \bar \fit + \sum_{k=1}^{\nloci-1} \rr_k \left( 1 - \frac{\lft{k}\rgt{k}}{\gnum{\freq}{i}} \right).
\label{eqfitness}
\end{equation}
So for any set of haplotype frequencies and recombination rates with all $\gnum{\freq}{i}, \rr_k > 0$, there is exactly one fitness landscape (up to an additive constant) for which it is an equilibrium.
The search for stable equilibria can thus be done purely in the space of haplotype frequencies and recombination rates, although it will sometimes be helpful to consider fitnesses directly.

\section*{Background: instability of two-locus polymorphism}
\label{sec:two-loci}

We first briefly describe the known result that with two loci any polymorphic equilibrium must be unstable to build intuition for the challenge that must be overcome to maintain diversity.
With two loci $A/a$ and $B/b$, 
 there are three independent variables (e.g., the two allele frequencies $p_A$, $p_B$ and the linkage disequilibrium $\LD = \freq_{AB}\freq_{ab} - \freq_{Ab}\freq_{aB}$), so the Jacobian at an interior equilibrium is a $3 \times 3$ matrix $M$.
Substituting the equilibrium fitnesses \eq{eqfitness} into it and simplifying gives (\SIref{si:det2})
\begin{equation}
\det M = \frac{\rr_1^3 \LD^2 \left(\LD^2 + p_A(1-p_A)p_B(1-p_B)\right)}{\freq_{AB}\freq_{Ab}\freq_{aB}\freq_{ab}}.
\label{det2}
\end{equation}
This is positive whenever $\LD \neq 0$.
(Polymorphic equilibria with $\LD = 0$ require all fitnesses to be equal, i.e., neutrality.)
But if all three eigenvalues of a real $3 \times 3$ matrix had negative real parts, its determinant (their product) would be negative.
So every interior two-locus equilibrium that is not neutral has an eigenvalue with positive real part and is unstable.
(\citet[][Theorem~S.2]{BankEtAl2012} and \citet[][Theorem~4]{PontzFeldman2020} obtained this instability indirectly, from an index theorem; the determinant gives a short, direct proof.)

To understand this intuitively, note that this polymorphic equilibrium can only exist if there is reciprocal 
sign epistasis \citep{BankEtAl2012};
we can label the alleles so that $\fit_{AB}, \fit_{ab} > \fit_{aB}, \fit_{Ab}$.
If we slightly increase the frequency of the $A$ allele from the equilibrium value, this increases 
the mean fitness of the $B$ allele relative to $b$, causing it to increase in frequency.
The increase in the frequency of $B$ in turn increases the mean fitness of $A$ relative to $a$, 
creating a positive feedback.
The basic mechanism, that increasing the frequency of an allele will tend to promote alleles at other loci that form favorable combinations with it, leading to positive feedback, would seem to apply to any number of loci.

\section*{Three or more loci can maintain stable polymorphisms}
\label{sec:stable}

In this section, we show that three loci are sufficient to produce stable polymorphic equilibria. 
We begin with a three-locus example with parameter values taken to extremes to effectively reduce the system to a simpler two-dimensional one, then give examples with moderate parameter values, and finally extend to more loci.

\subsection*{A simple stable three-locus polymorphism}
\label{sec:mechanism}

We show that a simple family of fitnesses has a stable polymorphic equilibrium, by an expansion in one small parameter in which the order of every omitted term is stated.

\begin{figure}[t]
\centering
\includegraphics[width=0.75\textwidth]{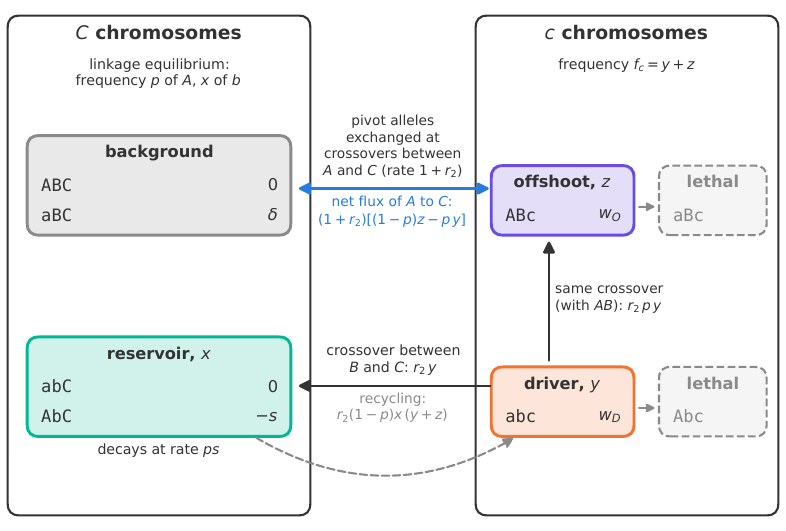}
\caption{\textbf{Schematic of the dynamics near the stable polymorphism.}
The haplotypes of the family of Table~\ref{tab:example}, split by their allele at the third locus, with the terms of \eq{split-dynamics} (in the original variables) that each crossover contributes.
Solid arrows: a crossover between $B$ and $C$ that joins a driver and a $C$ chromosome makes a reservoir haplotype and, if the $C$ chromosome carries $AB$, an offshoot.
Double arrow: crossovers between the pivot and the third locus exchange pivot alleles between $c$ and $C$ chromosomes.
Dashed arrow: recycling, a crossover between $B$ and $C$ that joins the $ab$ of $abC$ to a $c$, which leaves a driver intact or turns an offshoot back into a driver.
Gray: $c$ chromosomes that carry $Ab$ or $aB$ are lethal.}
\label{fig:crossovers}
\end{figure}

The first locus, $A/a$, is the \emph{pivot}, and the second and third, $B/b$ and $C/c$, are the \emph{partner} loci.
Crossovers occur between the pivot and the partner loci at rate $\rr_1 = 1$, and between the two partner loci at a much lower rate $\rr_2$.
Almost every individual carries the major partner alleles $B$ and $C$.
The minor allele $c$ survives only in the combinations $abc$ and $ABc$, because the other two $c$ haplotypes, $Abc$ and $aBc$, are lethal (Table~\ref{tab:example}).
We call $abc$ the \emph{driver}, $ABc$ the \emph{offshoot}, $abC$ and $AbC$ the \emph{reservoir}, $ABC$ and $aBC$ the \emph{background}, and the two lethal haplotypes the \emph{sinks} (\fig{crossovers}).
All haplotypes other than the background carry a minor partner allele, $b$ or $c$; together they form the \emph{cluster} $\clset$, whose total frequency $\fU$ is small.

We measure all fitnesses relative to that of $ABC$ and $abC$, which we assume to be selectively equivalent.
(The equilibrium does not rely on their having exactly equal fitnesses; we make this choice only for simplicity.)
The family then has five parameters.
Of these, we take two---the fitnesses $\wD$ of the driver and $\wO$ of the offshoot---to be of order one, and the remaining three---the crossover rate $\rr_2$ between the partner loci, the fitness advantage $\bgsel$ of $aBC$,  and the fitness cost $\sres$ of $AbC$---to be small.
With these choices, selection among the haplotypes carrying $C$ is weak relative to pivot recombination,
so they stay close to linkage equilibrium and can be described by just two frequencies. 
It is mathematically convenient to choose these to be the frequency $\pA$ of $A$ among the $C$ haplotypes and the reservoir frequency $\Rres = \freq_{abC} + \freq_{AbC}$.
The $c$ haplotypes can also be described by just two frequencies,
the driver frequency $\ydrv = \freq_{abc}$ and offshoot frequency $\zoff = \freq_{ABc}$,
since the other two haplotypes are lethal.

We first see what an equilibrium must look like; we denote equilibrium values by hats.
The driver can be at equilibrium only if its net growth rate vanishes.
A driver loses its $c$ when it recombines between the partner loci (at rate $\rr_2$, since nearly every individual carries $C$), and it dies when a crossover between the pivot and the partner loci brings in an $A$ (at rate $\pA$).
Mean fitness is negligible here, so the driver grows at net rate $\wD - \rr_2 - \pA$, which vanishes only at the threshold pivot frequency
\begin{equation}
\pA^* = \wD - \rr_2.
\label{pstar-example}
\end{equation}
So $\hat\pA \approx \pA^*$: below the threshold the driver grows, and above it the driver shrinks.

The offshoot and the reservoir are both maintained by the inflow of recombinants from drivers.
When a driver recombines between the partner loci with an individual carrying $C$, it leaves its $ab$ on a $C$ haplotype, making a reservoir haplotype, and its $c$ goes to the other haplotype, making an offshoot if the individual it recombined with carried $AB$ (\fig{crossovers}).
Offshoots are therefore made at rate $\rr_2\pA\ydrv$.
An offshoot is lost when it recombines, in either interval, with an individual carrying $a$, which happens at rate $(1+\rr_2)(1-\pA)$, so at $\pA = \pA^*$ it decays at the net rate
\begin{equation}
\rr_2\goff = (1+\rr_2)(1-\pA^*) - \wO,
\label{nu-def}
\end{equation}
and $\hat\zoff \approx \pA^*\hat\ydrv/\goff$.
For offshoots to be about as common as drivers, although they are made only at rate of order $\rr_2$, they must be nearly self-sustaining.
So we take $0 < \pA^* < 1$ and $\goff > 0$ both of order one, which puts $\wO$ in a narrow band, of width of order $\rr_2$, just below the loss rate $(1+\rr_2)(1-\pA^*)$; 
this is the only fine-tuning required for a stable equilibrium in this parametrization.
The reservoir is made at rate $\rr_2\ydrv$ and decays at rate $\pA\sres$, because $b$ costs $\sres$ when it is with $A$, so $\hat\Rres \approx \rr_2\hat\ydrv/(\pA^*\sres)$.

Finally, the pivot frequency $\pA$ is at equilibrium only if the cluster exerts a pressure in favor of $A$ that balances the selective advantage $\bgsel$ that $a$ has on the $BC$
background.
Of the cluster haplotypes, the offshoot increases $\pA$ via recombination, 
while the driver decreases it via recombination and the reservoir decreases it via selection $\sres$ against $AbC$; 
there can be an equilibrium only if the first effect is stronger than the latter two.
Since all three cluster haplotype frequencies are proportional to $\hat\ydrv$, the requirement that their net effect balance against selection for $aBC$ makes $\hat\ydrv$ proportional to $\bgsel$, with a constant of proportionality that we find below.

Near this equilibrium, the pivot and the driver chase each other.
If $\pA$ rises above $\pA^*$, drivers are broken up more frequently by recombination and decline.
This reduces the overall frequency of the cluster, weakening its flow of $A$ alleles onto the $BC$ background and driving $\pA$ back down.
Note that this mechanism requires that the reservoir and offshoot frequencies quickly relax to quasi-equilibrium given the pivot and driver frequencies.
To leading order this oscillation is neutral, like the Lotka--Volterra cycles of predators and prey, and whether it decays is decided by smaller effects.
The main one is that the reservoir lags slightly behind the drivers, and this damps the oscillation.
When $\pA > \pA^*$ the drivers are declining, so the reservoir, which reflects earlier and more numerous drivers, is larger than the current drivers would sustain, and its extra push toward $a$ pulls $\pA$ back toward $\pA^*$; when $\pA < \pA^*$, the reservoir is smaller than the drivers would sustain, and its weaker push again moves $\pA$ toward $\pA^*$.
Two other effects amplify the oscillation.
One is that the offshoot also slightly lags behind the driver;
since the offshoot is the avenue by which increasing cluster frequency drives $\pA$ back up, 
this works against the main negative feedback loop.
The other effect is akin to the basic positive feedback that kept the two-locus polymorphism unstable:
as the rare cluster alleles become more common, the drivers are broken up less often by recombination, and produced more often by recombination between the offshoot and the reservoir, increasing their growth rate.
The equilibrium is stable if the reservoir's damping beats these two effects.

\begin{table}[t]
\centering
\caption{\textbf{A simple stable polymorphism with extreme parameters.}
Fitnesses are Malthusian growth rates in units of $\rr_1$ (time is measured in units of $1/\rr_1$).
The other recombination rate is $\rr_2 = 0.1$.
Fitness values are exact, while haplotype frequencies are rounded to two significant figures.}
\label{tab:example}
\small
\begin{tabular}{llrrr}
\toprule
Role & Haplotype & Fitness & Value & Frequency \\
\midrule
background & $ABC$ & 0 & 0 & 0.30 \\
           & $aBC$ & $\bgsel$ & $10^{-8}$ & 0.70 \\
driver     & $abc$ & $\wD$ & $0.4$ & $1.2\e{-8}$ \\
offshoot   & $ABc$ & $\wO$ & $0.73$ & $8.8\e{-9}$ \\
reservoir  & $abC$ & 0 		& 0 & $2.8\e{-6}$ \\
           & $AbC$ & $-\sres$ & $-10^{-3}$ & $1.2\e{-6}$ \\
sinks      & $Abc$ & lethal & $-10^4$ & $3.5\e{-13}$ \\
           & $aBc$ & lethal & $-10^4$ & $7.6\e{-13}$ \\
\bottomrule
\end{tabular}
\end{table}

To make the reasoning above precise, we expand in a small parameter $\epsr \ll 1$. 
We let $\rr_2 = \epsr$, and write the other two small parameters as an order-one coefficient times a power of $\epsr$:
\begin{equation}
\sres = \sresc\,\epsr^3, \qquad \bgsel = \bgselc\,\epsr^8.
\label{param-scaling}
\end{equation}
The example in Table~\ref{tab:example} has $\epsr = 1/10$ and $\sresc = \bgselc = 1$; with $\wD = 2/5$ and $\wO = 73/100$, it has $\pA^* = 3/10$ and $\goff = 2/5$.
We measure time on the slow scale $\ts = \epsr^4 t$, and write the four frequencies in terms of rescaled variables $\Pv$, $\Yv$, $\Zv$, and $\Rv$ of order one:
\begin{equation}
\pA = \pA^* + \epsr^4\Pv, \qquad \Rres = \epsr^6\Rv, \qquad \ydrv = \epsr^8\Yv, \qquad \zoff = \epsr^8\Zv.
\label{var-scaling}
\end{equation}
For $\Rres$, $\ydrv$, and $\zoff$, these are the scales of their equilibrium values ($\hat\ydrv$ and $\hat\zoff$ are proportional to $\bgsel$, and $\hat\Rres \approx \rr_2\hat\ydrv/(\pA^*\sres)$), with oscillations on the same order.
For $\pA$, this is the scale of the oscillation. 
(We find below that the displacement of the exact equilibrium $\hat \pA$ from $\pA^*$ is smaller still, of order $\epsr^7$.)

In the rescaled variables, the dynamics \eq{dynamics} become (\SIref{si:family})
\begin{align}
\frac{d\Pv}{d\ts} &= (1+\epsr)\left[(1-\pA^*)\Zv - \pA^*\Yv\right] - \pA^*(1-\pA^*)\left[\bgselc + \epsr\sresc\Rv\right] + \bigo{\epsr^4}, \nn\\
\epsr\frac{d\Rv}{d\ts} &= \Yv - \pA^*\sresc\Rv + \bigo{\epsr^3}, \nn\\
\frac{d\Yv}{d\ts} &= -\Pv\Yv + \epsr^3(1-\pA^*)\Rv(\Yv + \Zv) + \bigo{\epsr^4}, \nn\\
\epsr^3\frac{d\Zv}{d\ts} &= \pA^*\Yv - \goff\Zv + \epsr^3(1+\epsr)\Pv\Zv + \bigo{\epsr^4}.
\label{split-dynamics}
\end{align}
Each term is one process (\fig{crossovers}).
In the first line, crossovers between the pivot and the third locus (in either interval, so at total rate $1 + \epsr$) exchange pivot alleles between $c$ and $C$ chromosomes, and selection among $C$ chromosomes ($aBC$ has advantage $\bgsel$, and $AbC$ cost $\sres$) changes $\pA$ at rate $-\pA(1-\pA)(\bgsel + \sres\Rres)$.
In the second, each crossover between the partner loci that breaks up a driver leaves its $ab$ on a $C$ chromosome (rate $\rr_2\ydrv$), and the reservoir decays at rate $\pA\sres$, because $b$ costs $\sres$ when it is with $A$.
In the third, a driver grows at net rate $\pA^* - \pA$, as above, except that a crossover between the partner loci with an $abC$ chromosome, whose frequency is $(1-\pA)\Rres$, does not break it up, and the same crossover turns an offshoot back into a driver; we call this \emph{recycling}, because it puts the reservoir's $ab$ back onto a $c$.
In the fourth, the crossovers that break up drivers make offshoots when the other chromosome carries $AB$ (rate $\rr_2\pA\ydrv$), and offshoots are lost at net rate $\rr_2\goff - (1+\rr_2)(\pA - \pA^*)$.
The neglected remainders come from the linkage disequilibrium between the pivot and $b$ among $C$ chromosomes, from the deviation of the mean fitness from 0, and from the $A$ alleles carried by $c$ chromosomes.

The offshoot and the reservoir relax faster than the pivot and the driver change: by the last line of \eq{split-dynamics}, $\Zv$ relaxes at rate $\goff/\epsr^3$, and by the second, $\Rv$ relaxes at rate $\pA^*\sresc/\epsr$, while $\Pv$ and $\Yv$ change at rates of order one.
So after short transients both follow the driver:
\begin{equation}
\Zv = \frac{\pA^*}{\goff}\,\Yv + \bigo{\epsr^3}, \qquad \Rv = \frac{\Yv}{\pA^*\sresc}\left[1 + \epsr\,\frac{\Pv}{\pA^*\sresc}\right] + \bigo{\epsr^2}.
\label{slaved}
\end{equation}
The correction to $\Rv$ is the reservoir's lag: when $\Pv > 0$, drivers are declining ($d\Yv/d\ts = -\Pv\Yv$ to leading order), so the reservoir, which reflects earlier and more numerous drivers, is larger than the current drivers would sustain.

Substituting \eq{slaved} into the first and third lines of \eq{split-dynamics} leaves two equations for the pivot and the driver,
\begin{align}
\frac{d\Pv}{d\ts} &= \hy\Yv - \pA^*(1-\pA^*)\bgselc - \epsr^2\,\frac{(1-\pA^*)\Pv\Yv}{\pA^*\sresc} + \bigo{\epsr^3}, \nn\\
\frac{d\Yv}{d\ts} &= -\Pv\Yv + \bigo{\epsr^3},
\label{planar}
\end{align}
with
\begin{equation}
\hy = (1+\epsr)\,\pA^*\left(\frac{1-\pA^*}{\goff} - 1\right) - \epsr(1-\pA^*).
\label{export}
\end{equation}
Here $\hy\Yv$ is the net push of the cluster on the pivot: its first term is the flux of $A$ from $c$ to $C$ chromosomes, the $A$ carried by offshoots minus the $a$ carried by drivers, and its second is the push of the reservoir toward $a$.
Through first order in $\epsr$, \eq{planar} is the Lotka--Volterra system $d\Pv/d\ts = \hy\Yv - \pA^*(1-\pA^*)\bgselc$, $d\Yv/d\ts = -\Pv\Yv$, whose orbits around its equilibrium are all closed (it conserves $\Pv^2/2 + \hy\Yv - \pA^*(1-\pA^*)\bgselc\ln\Yv$): this is the neutral oscillation described above.
The term of order $\epsr^2$ is the reservoir's lag, and it damps the oscillation.
The two effects that amplify it, the offshoot's lag and recycling, enter only at order $\epsr^3$ (\SIref{si:family}).

At the equilibrium, \eq{split-dynamics} and \eq{planar} give $\hat\Pv = \bigo{\epsr^3}$ and $\hy\hat\Yv = \pA^*(1-\pA^*)\bgselc + \bigo{\epsr^3}$; in the original variables,
\begin{equation}
\hat\ydrv = \frac{\pA^*(1-\pA^*)\,\bgsel}{\hy}\left[1 + \bigo{\epsr^3}\right], \qquad
\hat\zoff = \frac{\pA^*}{\goff}\,\hat\ydrv\left[1 + \bigo{\epsr^3}\right], \qquad
\hat\Rres = \frac{\rr_2}{\pA^*\sres}\,\hat\ydrv\left[1 + \bigo{\epsr^3}\right],
\label{equilibrium-example}
\end{equation}
and $\hat\pA - \pA^* = \bigo{\epsr^7}$; this confirms the consistency of our scaling ansatz.
The cluster frequency is $\hat\freq_{\clset} = \hat\Rres + \hat\ydrv + \hat\zoff$, and the reservoir makes up almost all of it, since $\hat\ydrv/\hat\Rres = \pA^*\sres/\rr_2$ is of order $\epsr^2$.
So an equilibrium with $\hat\ydrv > 0$ exists if $\bgsel$ and $\hy$ have the same sign.

Linearizing \eq{planar} about the equilibrium, the deviations $\delta\Pv$ and $\delta\Yv$ obey $d(\delta\Pv, \delta\Yv)^{\mathsf T}/d\ts = \Jpd\,(\delta\Pv, \delta\Yv)^{\mathsf T}$, with
\begin{equation}
\Jpd = \begin{pmatrix}
-\epsr^2\,\dfrac{(1-\pA^*)\hat\Yv}{\pA^*\sresc} + \bigo{\epsr^3} & \hy + \bigo{\epsr^3} \\[2ex]
-\hat\Yv + \bigo{\epsr^3} & \bigo{\epsr^3}
\end{pmatrix}.
\label{reduced-jacobian}
\end{equation}
Its trace, $-\epsr^2(1-\pA^*)\hat\Yv/(\pA^*\sresc) + \bigo{\epsr^3}$, is negative, and its determinant, $\hy\hat\Yv + \bigo{\epsr^3} = \pA^*(1-\pA^*)\bgselc + \bigo{\epsr^3}$, is positive if $\bgsel > 0$.
The other eigenvalues of the full model are all negative: those of the reservoir, $-\pA^*\sres[1 + \bigo{\epsr^3}]$, of the offshoot, $-\rr_2\goff[1 + \bigo{\epsr^3}]$, and of the fast variables (the sinks and the linkage disequilibrium among $C$ chromosomes).
So for small enough $\epsr$, the equilibrium is stable whenever it exists with $\bgsel > 0$, i.e., whenever $\hy > 0$: the offshoots' push toward $A$ must beat the pushes of the drivers and the reservoir toward $a$, which is the condition that $\wO$ lie in the band below \eq{nu-def}.
In the original time $t$, the slow eigenvalues are $-\gamma \pm i\omega$, with the damping rate and the frequency of the oscillation
\begin{equation}
\gamma = \tfrac12(1-\pA^*)\hat\Rres\left[1 + \bigo{\epsr}\right], \qquad
\omega^2 = \pA^*(1-\pA^*)\bgsel\left[1 + \bigo{\epsr^3}\right].
\label{damping-example}
\end{equation}
Stability ends only at the edges of this ordering: when the offshoot's decay rate becomes as small as $\rr_2$, recycling outweighs the reservoir's lag; when the reservoir's cost becomes as large as $\rr_2^2$, the offshoot's lag does; and when the reservoir's cost becomes so small that the reservoir cannot keep up with the oscillation, its lag no longer damps it (\SIref{si:family}).

Table~\ref{tab:predictions} compares \eq{equilibrium-example} and \eq{damping-example} with the exact equilibrium and eigenvalues of the full model \eq{dynamics} for the example.
All the errors are below 1\%, except that of the damping rate, whose corrections of relative order $\epsr$, from recycling and the offshoot's lag, are 18\% and 13\% of its leading term at $\epsr = 0.1$; with them, its error is 2.4\% (\SIref{si:family}).
We proved the existence and stability of the example's equilibrium with rigorous interval arithmetic: a small box around the numerical equilibrium contains exactly one equilibrium for the exact fitnesses of Table~\ref{tab:example}, and every point of the box passes the Routh--Hurwitz test (Appendix~\ref{app:verification}).

\begin{table}[t]
\centering
\caption{\textbf{The leading-order formulas predict the example's equilibrium and its slow dynamics.}
Predictions from \eqs{equilibrium-example}{damping-example}, with $\pA^* = 0.3$ and $\goff = 0.4$; exact values from the full model \eq{dynamics} for the fitnesses of Table~\ref{tab:example}.
The predicted decay rates of the reservoir and of the offshoot are $\pA^*\sres$ and $\rr_2\goff$; the exact ones are the corresponding real eigenvalues of the Jacobian.
The damping rate is predicted only to leading order; its corrections of relative order $\epsr$ are large at $\epsr = 0.1$ (see text).}
\label{tab:predictions}
\small
\begin{tabular}{lrrr}
\toprule
quantity & predicted & exact & error \\
\midrule
driver frequency $\hat\ydrv$ & $1.183\e{-8}$ & $1.178\e{-8}$ & $+0.4\%$ \\
cluster frequency $\fU$ & $3.964\e{-6}$ & $3.951\e{-6}$ & $+0.3\%$ \\
frequency of the oscillation $\omega$ & $4.583\e{-5}$ & $4.599\e{-5}$ & $-0.4\%$ \\
damping rate $\gamma$ & $1.38\e{-6}$ & $9.37\e{-7}$ & $+47\%$ \\
reservoir decay rate & $3.00\e{-4}$ & $2.98\e{-4}$ & $+0.8\%$ \\
offshoot decay rate & $0.0400$ & $0.0400$ & $+0.1\%$ \\
\bottomrule
\end{tabular}
\end{table}

\subsection*{Stable equilibria do not need extreme frequencies, but do need moderate tuning}
\label{sec:not-fine-tuned}

\begin{figure}[t]
\centering
\includegraphics[width=\textwidth]{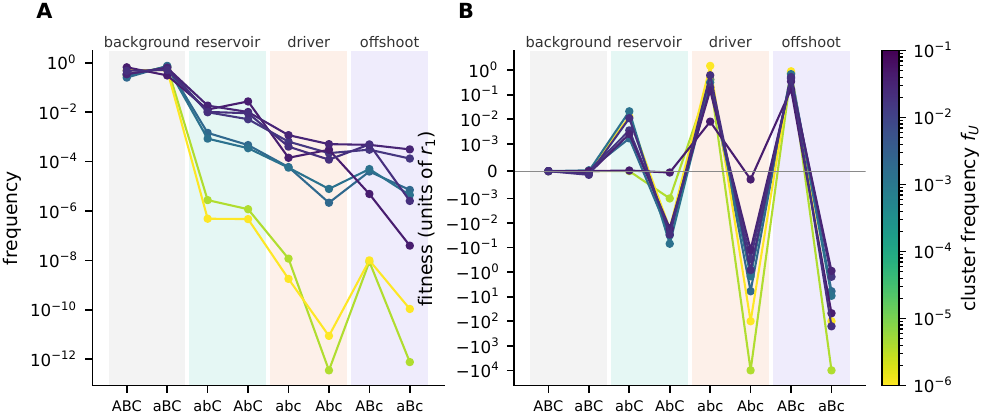}
\caption{\textbf{Stable equilibria need not have extreme frequencies, and all share the pattern of fitnesses of the example.}
(A) Haplotype frequencies and (B) fitnesses (in units of $\rr_1$, on a scale that is linear between $\pm10^{-3}$ and logarithmic outside it) of the eight stable three-locus equilibria of Table~\ref{tab:examples}, with haplotypes grouped by their roles in the simple example.
Each line is one example, colored by the frequency $\fU$ of its cluster.}
\label{fig:examples-gallery}
\end{figure}

The above example used extreme fitnesses and haplotype frequencies to simplify the problem.
Here we give examples showing that these are not necessary for a stable polymorphism.
Table~\ref{tab:examples} and \fig{examples-gallery}A compare the example with seven other stable three-locus equilibria, whose full fitnesses and frequencies are in Appendix~\ref{app:data}.
In one, every haplotype has frequency at least $1.3\e{-4}$, no fitness exceeds $1.6$ in magnitude, and the cluster makes up 1.6\% of the population; the largest stable cluster that we have found makes up 4.0\%.
Tight linkage between the partner loci seems to be an important feature.
It is not strictly required: one certified example has equal crossover rates, $\rr_2 = \rr_1$, and at leading order the small-cluster theory allows $\rr_2/\rr_1$ up to $(1+\sqrt5)/2$ (\SIref{si:theory}).
But such examples are extreme: the example with equal rates has a cluster making up $10^{-6}$ of the population, haplotypes as rare as $9\e{-12}$, and nearly lethal haplotypes, and it remains stable only under random changes of its fitnesses of order 0.01\% (Table~\ref{tab:examples}).
All of our examples with moderate fitnesses and frequencies have $\rr_2 \le 0.2\,\rr_1$.
All of these examples have the structure of the simple example: the same roles, and the same signs of the fitness effects, $\fit_{abc} > 0 > \fit_{Abc}$, $\fit_{ABc} > 0 > \fit_{aBc}$, and $\fit_{abC} > \fit_{AbC}$ with both small (\fig{examples-gallery}B).
Stable equilibria in which the offshoot pair takes over the reservoir's role, with the opposite signs at $bC$, also exist (\SIref{si:theory}); whether there are ones with a different mechanism is an open question.

Stability does need tuning, but only of a single fitness in this parametrization.
The family of the simple example has eight parameters: seven fitness differences and the ratio of the crossover rates.
One combination of them must be tuned: the offshoot's fitness $\wO$ must lie in a band, of width of order $\rr_2$, just below its loss rate $(1+\rr_2)(1-\pA^*)$ (SI Fig.~\ref{S-fig:window}); in the example, $\wO$ can move by about 3\% at fixed $\wD$, or $\wD$ by about 4\% at fixed $\wO$ (Table~\ref{tab:fitness-ranges}).
Of the other parameters, three must be small (the fitness differences among the $C$ haplotypes), two must be large (the lethal haplotypes), and two are free over a wide range (the driver's fitness, provided the offshoot's moves with it, and $\rr_2/\rr_1$).
Each of the large ones, and the small $\bgsel$ and $\sres$, can vary over a factor of 30 or more without losing stability, while $\fit_{abC}$ must stay within about $3\e{-4}$ of zero (Table~\ref{tab:fitness-ranges}).
For a rough comparison across all the examples, we multiplied every fitness by an independent random factor $1 + \pert u$, with $u$ uniform on $[-1, 1]$, and recomputed the equilibrium (Table~\ref{tab:examples}).
The simple example, which lies in the middle of its window, tolerates such changes of 1\%; most of the frequency-first examples tolerate much smaller ones (down to 0.01\% or less), and those that we analyzed lie close to the edge of the stable region at which the net push of the cluster vanishes (\SIref{si:search}).
Note that a different parametrization (e.g., changing the zero of the fitnesses or writing them in terms of main allelic effects and epistatic coefficients) would give a different apparent degree of tuning.

The basins of attraction are narrow in the pivot frequency $\pA$ but wide in the cluster frequency $\fU$: for instance, the example with moderate frequencies returns to equilibrium after $\pA$ is shifted by up to $4\e{-3}$, or $\fU$ is scaled by a factor between 0.3 and 1.8 (\SIref{si:robustness}).
A rough test on all the examples, in which every haplotype frequency is changed at random, gives a similar picture (Table~\ref{tab:examples}): half of the examples return from frequency changes of 0.5--2\%, while the simple example, whose oscillation spans only about $10^{-4}$ in $\pA$, and the examples that are fragile to changes of their fitnesses return only from much smaller ones.

\begin{table}[t]
\centering
\caption{\textbf{Each fitness of the example can move over a finite range without losing stability.}
Each fitness of the simple example (Table~\ref{tab:example}, $\bgsel = 10^{-8}$, lethal haplotypes at $-10^4$) was changed on its own, with the others fixed, and the equilibrium was followed until it disappeared or became unstable [numerical, full model].
For the lethal haplotypes, the scan did not reach either limit.}
\label{tab:fitness-ranges}
\small
\begin{tabular}{llrll}
\toprule
haplotype & role & example & stable range & what sets the edges \\
\midrule
$aBC$ & background & $10^{-8}$ & $0$ to $1.8\e{-6}$ & larger clusters lose stability \\
$abC$ & reservoir & $0$ & $-3\e{-4}$ to $3\e{-4}$ & the reservoir must be nearly neutral \\
$AbC$ & reservoir & $-0.001$ & $-0.0064$ to $-0.0002$ & the offshoot's lag; larger clusters \\
$ABc$ & offshoot & $0.73$ & $0.712$ to $0.752$ & the band of $\wO$ \\
$abc$ & driver & $0.40$ & $0.384$ to $0.418$ & the window, through $\pA^*$ \\
$Abc$, $aBc$ & lethal & $-10^4$ & at least $-400$ to $-29500$ & --- \\
\bottomrule
\end{tabular}
\end{table}

\begin{table}[t]
\centering
\caption{\textbf{Stable three-locus equilibria exist with moderate fitnesses and frequencies, and most tolerate small random changes of all fitnesses and of all frequencies.}
For each example, we give a brief description and list the frequency $\fU$ of the cluster, the frequency of the rarest haplotype, the largest fitness magnitude (in units of $\rr_1$), and the ratio of the two crossover rates; 
as well as the largest random change tolerated of both fitnesses and haplotype frequencies.
For the penultimate column, every fitness was multiplied by an independent random factor $1 + \pert u$, with $u$ uniform on $[-1,1]$, and the equilibrium recomputed; the entry is the largest $\pert$ on our grid (0.01\%, 0.02\%, 0.05\%, 0.1\%, 0.2\%, 0.5\%, 1\%, 2\%, \dots) at which all of 200 such changes left the equilibrium stable.
For the final column, every haplotype frequency was multiplied by an independent log-normal factor $e^{\pert Z}$, with $Z$ standard normal, and the full model integrated; the entry is the largest $\pert$ on the grid (0.001\%, 0.002\%, 0.005\%, 0.01\%, \dots) at which all of 20 such perturbations returned to the equilibrium without the cluster frequency falling below $10^{-3}$ times its equilibrium value (\SIref{si:robustness}).
In ``background favors $A$'' the signs are the reverse of the simple example's (background selection favors $A$, $\bgsel < 0$, and the net push of the cluster favors $a$), so that its family of equilibria is unstable while the cluster is small and becomes stable only once the cluster is large (\SIref{si:search}).
All eight equilibria are certified stable (Appendix~\ref{app:verification}), and their full fitnesses and frequencies are in Appendix~\ref{app:data}.}
\label{tab:examples}
\small
\setlength{\tabcolsep}{4.5pt}
\begin{tabular}{lrrrrrr}
\toprule
 & & & & & \multicolumn{2}{c}{largest random change of} \\
\cmidrule(l){6-7}
example & $\fU$ & rarest & max $|\fit|$ & $\rr_2/\rr_1$ & fitnesses & frequencies \\
\midrule
simple example (Table~\ref{tab:example}) & $4.0\e{-6}$ & $3.5\e{-13}$ & $10^4$ & 0.1 & 1\% & 0.02\% \\
moderate fitnesses & 0.20\% & $2.2\e{-6}$ & 6 & 0.2 & 0.2\% & 0.5\% \\
equal crossover rates & $9.7\e{-7}$ & $8.8\e{-12}$ & 100 & 1 & 0.01\% & 0.005\% \\
small cluster & 0.13\% & $4.4\e{-6}$ & 9.2 & 0.1 & 0.05\% & 0.5\% \\
moderate frequencies (Table~\ref{tab:moderate-cluster}) & 1.6\% & $1.3\e{-4}$ & 1.5 & 0.076 & 0.05\% & 0.5\% \\
largest cluster & 4.0\% & $3.9\e{-8}$ & 47 & 0.0025 & 0.5\% & 2\% \\
background favors $A$ & 3.1\% & $3.1\e{-4}$ & 0.89 & 0.070 & $< 0.01\%$ & 0.002\% \\
$\rr_2 = 0.3\,\rr_1$ & 2.0\% & $2.6\e{-6}$ & 160 & 0.3 & $< 0.01\%$ & 0.002\% \\
\bottomrule
\end{tabular}
\end{table}

\subsection*{Adding loci near linkage equilibrium gives stable equilibria with more loci}
\label{sec:more-loci}

The examples above can naturally be extended to more than three loci.
Adding a locus in linkage equilibrium with the rest gives an equilibrium with one new eigenvalue equal to zero, since the new locus is neutral.
A small perturbation of the haplotype frequencies, creating weak linkage disequilibrium between the new locus and the others, can move this eigenvalue into the left half-plane while keeping the others there.
In this way, starting from the equilibrium with a small cluster of Table~\ref{tab:examples}, we obtained stable equilibria with four, five, and six loci, appending loci with allele frequencies $\approx 1/2$ at the end of the chromosome, with crossover rate $\rr_1$ to their neighbors; their stability is verified in exact arithmetic (Appendix~\ref{app:data}).
We expect that this works for any number of loci, but have verified it only in these cases.

\section*{Stable limit cycle}
\label{sec:cycle}

\begin{figure}[t]
\centering
\includegraphics[width=\textwidth]{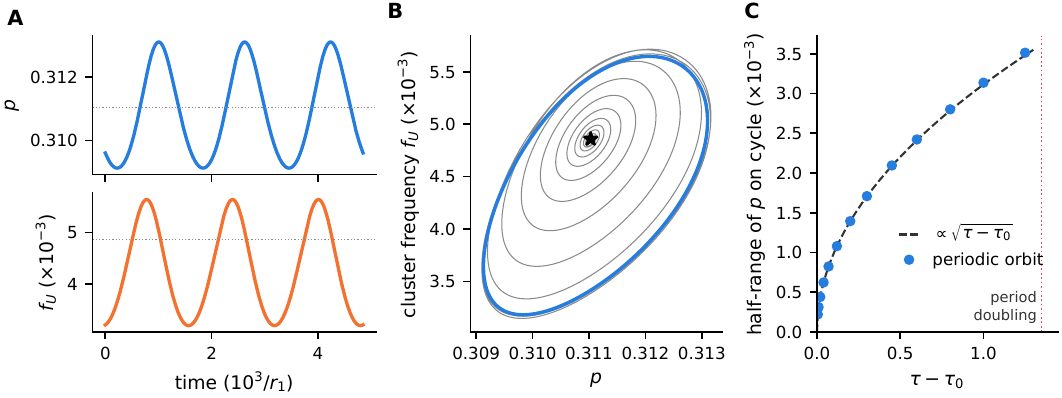}
\caption{\textbf{Constant haplotype selection can produce a stable limit cycle.}
(A) Pivot allele frequency $\pA$ and cluster frequency $\fU$ over three periods of the limit cycle for the fitnesses in Table~\ref{tab:cycle}.
Dotted lines show the values at the unstable equilibrium.
(B) A trajectory starting $10^{-4}$ (relative) from the unstable equilibrium (star) spirals out (gray) onto the limit cycle (blue; times $t > 1.2\e{5}$).
(C) Amplitude of the cycle along the family of equilibria through the example with a small cluster (Table~\ref{tab:examples}), as a function of the distance $\tau - \tauH$ past the Hopf bifurcation.
Points are periodic orbits computed by Newton shooting and re-integrated for one period with an independent implementation of \eq{dynamics}; the dashed line is $c\sqrt{\tau - \tauH}$ fitted to the points with $\tau - \tauH \le 0.04$.
The dotted line marks the first period-doubling bifurcation (\fig{chaos}).}
\label{fig:cycle}
\end{figure}

By changing the parameters of the examples above, we can turn the stable equilibrium into a stable limit cycle.
As the cluster grows, the oscillation speeds up ($\omega^2 \approx \pA(1-\pA)\bgsel$ grows with the cluster), while the reservoir still relaxes at the same rate $\pA\sres$.
Once the oscillation is about as fast as the reservoir, the reservoir can no longer keep up, so its lagged push weakens, while the offshoot's antidamping does not.
The damping then vanishes and a pair of complex eigenvalues crosses into the right half-plane, which is a Hopf bifurcation; if the bifurcation is supercritical, a small stable periodic orbit appears around the now unstable equilibrium \citep{Kuznetsov2004}.
Table~\ref{tab:cycle} gives fitnesses for which this happens.
We obtain them from the parameters of the ``small cluster'' example in Table~\ref{tab:examples}
by multiplying all cluster frequencies by a factor $\tau \approx 3.6$ at fixed pivot frequency and recomputing the fitnesses using \eq{eqfitness}.
Stability is first lost at $\tau = \tauH \approx 3.3$ (\SIref{si:cycle}).
The cycle has period 1616 (\fig{cycle}A,B). 
On the cycle, the pivot allele frequency oscillates slightly, between 0.309 and 0.313, while the frequencies of $b$ and of $c$ vary by about a factor of two.

With the fitnesses exactly as given in Table~\ref{tab:cycle}, a computer-assisted argument in interval arithmetic shows that there is a unique periodic orbit near the numerical one, with period between 1616.41 and 1616.44, and that all of its nontrivial Floquet multipliers (the factors by which perturbations away from the orbit are multiplied over one period) have modulus at most 0.671, so it is asymptotically stable (Appendix~\ref{app:verification}).
The cycle's basin of attraction is limited: it coexists with stable boundary states, and when each equilibrium haplotype frequency is multiplied by an independent log-normal factor with standard deviation 1\%, 2\%, or 5\% (in log), 74\%, 58\%, and 26\% of trajectories reach the cycle, most of the others ending in fixation of $ABc$.

\begin{table}[t]
\centering
\caption{\textbf{Fitnesses that produce a stable limit cycle.}
Malthusian fitnesses in units of $\rr_1$, with $\rr_2 = \rr_1/10$ (\fig{cycle}).
The interior equilibrium is an unstable focus; its frequencies are given for reference.}
\label{tab:cycle}
\small
\begin{tabular}{llrr}
\toprule
role & haplotype & fitness & equilibrium frequency \\
\midrule
background & $ABC$ & 0 & 0.309530 \\
           & $aBC$ & $+4.773\e{-6}$ & 0.685612 \\
driver     & $abc$ & $+0.3157$ & $2.10265\e{-4}$ \\
           & $Abc$ & $-1.478$ & $2.88743\e{-5}$ \\
offshoot   & $ABc$ & $+0.6873$ & $1.83573\e{-4}$ \\
           & $aBc$ & $-9.206$ & $1.62810\e{-5}$ \\
reservoir  & $abC$ & $+0.02110$ & $3.13179\e{-3}$ \\
           & $AbC$ & $-0.06981$ & $1.28751\e{-3}$ \\
\bottomrule
\end{tabular}
\end{table}

\section*{Chaotic dynamics}
\label{sec:chaos}

\begin{figure}[tp]
\centering
\includegraphics[width=\textwidth]{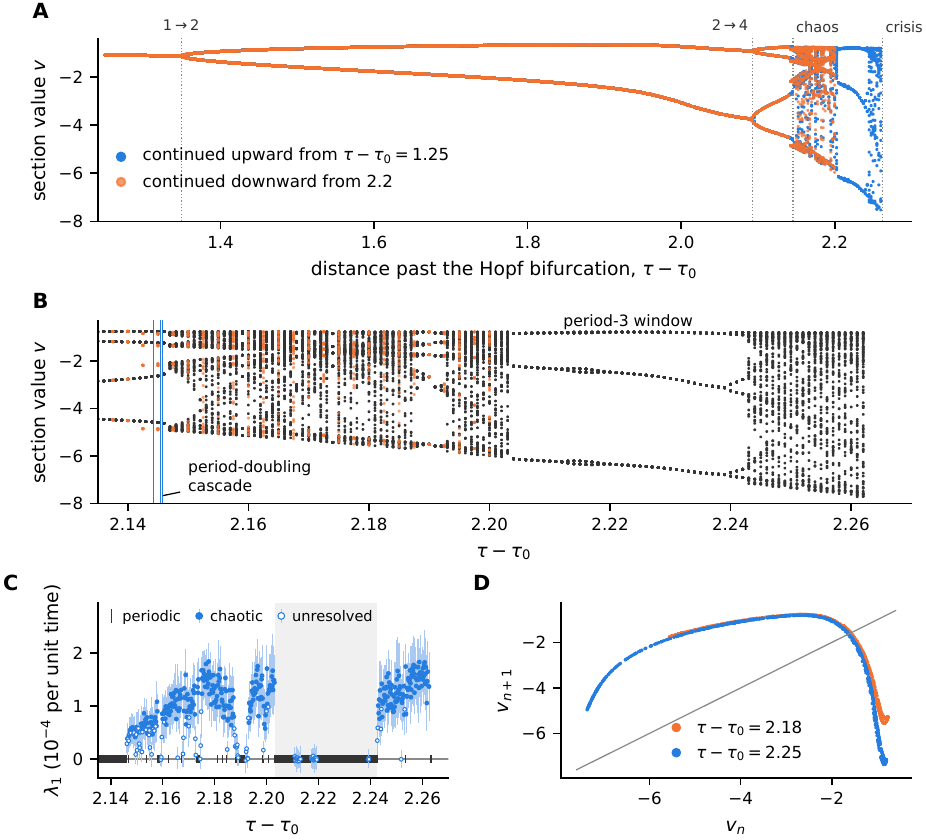}
\caption{\textbf{Constant haplotype selection can produce chaos, via a period-doubling cascade.}
(A) Bifurcation diagram along the family of \fig{cycle}C, past the Hopf bifurcation.
Each oscillation of the attractor is summarized by its depth $v$, the minimum of $\log(\freq_{ABc}/\freq_{ABC})$ relative to its equilibrium value; for each value of $\tau - \tauH$, points show the values of $v$ on the attractor, continued upward from $\tau - \tauH = 1.25$ (blue) and downward from 2.2 (orange).
The cycle period-doubles at 1.349 and 2.093, and the attractor is chaotic, apart from periodic windows, between the accumulation of a period-doubling cascade at 2.1458 and a boundary crisis at 2.262, beyond which trajectories leave the interior.
(B) Detail of the chaotic range (black: fine scan; orange: downward continuation).
Blue lines mark the period doublings $4\to8\to16\to32\to64$ of the cascade.
(C) Largest Lyapunov exponent $\lambda_1$ along the scan of $\tau - \tauH$, in steps of $1.7\e{-4}$ ($\pm$2 standard errors; runs of $3\e{5}$--$9\e{5}$ time units with a pre-aligned tangent vector), for points classified as chaotic (filled circles) or unresolved (open circles); periodic points are shown at zero, and points past the crisis whose trajectories leave the interior are omitted.
The shaded band is the period-3 window.
(D) The depth of each oscillation plotted against the depth of the previous one, for two chaotic attractors.
The points lie close to a single one-humped curve (on its steep branch they form two thin strands), so the dynamics reduce approximately to a one-dimensional map.
All results numerical.}
\label{fig:chaos}
\end{figure}

If we continue along the same family of parameters in the previous section by increasing the multiplier $\tau$ of the cluster frequency, 
 the amplitude of the cycle grows as $\sqrt{\tau - \tauH}$ (\fig{cycle}C), and then the cycle goes through a cascade of period doublings to a chaotic attractor (\figs{chaos}{attractor}).
At one point in the chaotic range, we prove by a computer-assisted argument that the dynamics are chaotic, in the sense that trajectories can follow two different loops in any order; 
all other results in this section, including that this chaos is attracting, are numerical.

To follow the attractor, we record one number per oscillation, its depth $v$: the minimum of $\log(\freq_{ABc}/\freq_{ABC})$ relative to its value at the interior equilibrium, which measures how close the cluster came to being lost.
The cycle doubles its period at $\tau - \tauH = 1.349$ and again at 2.093; a second branch of period-4 orbits then doubles through periods 8, 16, 32, and 64, with ratios of successive intervals (4.10 and 4.55) approaching Feigenbaum's universal value 4.669 \citep{Feigenbaum1978}, and the cascade accumulates at $\tau - \tauH \approx 2.1458$ (\fig{chaos}A,B).
Past this point the attractor is chaotic, interrupted by periodic windows (the widest have periods 5 and 3), until a boundary crisis at $\tau - \tauH \approx 2.262$, beyond which trajectories leave the interior.

\begin{figure}[tp]
\centering
\includegraphics[width=\textwidth]{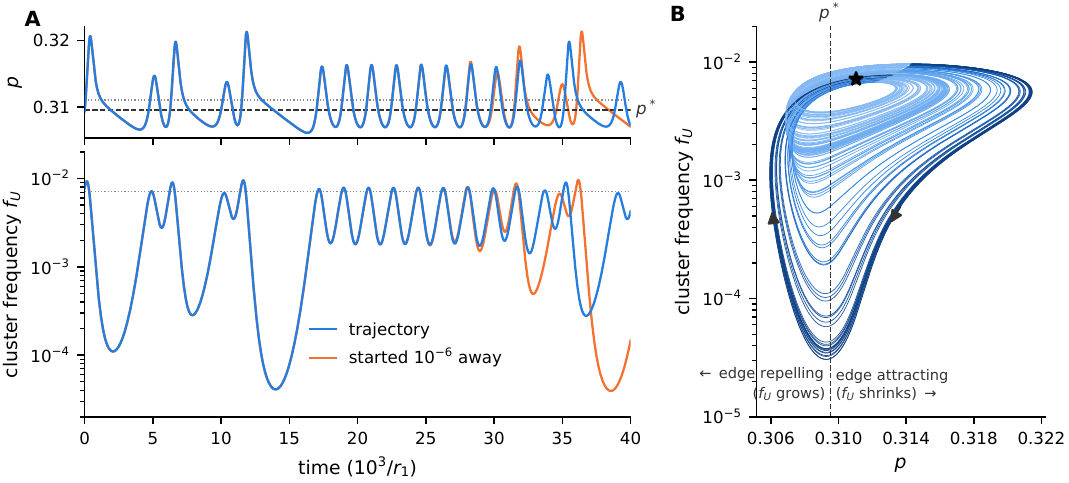}
\caption{\textbf{On the chaotic attractor, the cluster repeatedly comes close to being lost, by an amount that two nearby trajectories soon disagree on.}
(A) Pivot allele frequency $\pA$ and cluster frequency $\fU$ (log scale) over 17 oscillations on the attractor (blue), together with a trajectory started a relative distance $10^{-6}$ away (orange).
The two are indistinguishable for 11 oscillations and then diverge.
Dotted lines show the values at the unstable interior equilibrium.
Dashed lines show the threshold pivot frequency $\pA^*$, above which a rare cluster shrinks and below which it grows.
(B) The attractor projected onto $\pA$ and $\fU$ (115 loops), with each loop colored by its minimum cluster frequency (darker is deeper); arrows show the direction of travel, and the star is the interior equilibrium.
The cluster shrinks while $\pA > \pA^*$; once it is rare, $\pA$ drifts down only slowly, and the cluster recovers after $\pA$ passes below $\pA^*$.
Fitnesses as in Table~\ref{tab:chaos} ($\rr_2 = \rr_1/10$, $\tau - \tauH = 2.18$), for which $\pA^* = 0.3095$.
A transient of $3\e{5}$ (in units of $1/\rr_1$) is discarded; A shows the next $4\e{4}$, and B the next $3\e{5}$.
All results numerical.}
\label{fig:attractor}
\end{figure}

The largest Lyapunov exponent $\lambda_1$, the rate at which nearby trajectories separate, is positive in the chaotic range and indistinguishable from zero in the periodic windows (\fig{chaos}C).
For the fitnesses of Table~\ref{tab:chaos}, long runs with three different integrators give $\lambda_1 = (1.30 \pm 0.01)\e{-4}$ per unit time, or about 0.33 per oscillation, and two trajectories computed in quadruple precision separate at the same rate, so this is not a rounding artifact.
Two trajectories that start a relative distance $10^{-6}$ apart are indistinguishable for 11 oscillations and then diverge (\fig{attractor}A).
The Kaplan--Yorke estimate of the attractor's dimension is 2.03--2.05.
Successive depths $v$ fall very nearly on a single one-humped curve (\fig{chaos}D): the dynamics are strongly contracting in all but two directions, so the return map is effectively two-dimensional, like the H\'enon map, but so dissipative that it is nearly one-dimensional, which explains the period-doubling route to chaos.

The proof is for the point $\tau = 6923/1250$ ($\tau - \tauH = 2.25$) of the family, where the attractor is also chaotic numerically (exact fitnesses in Appendix~\ref{app:data}).
It starts from an unstable periodic orbit with period 1833, about one oscillation: perturbations of it grow by a factor of 2.43 per period in one direction and shrink in all the others.
Numerically, there is a trajectory that leaves this orbit along the growing direction, makes a few large oscillations, and comes back to the orbit along the shrinking directions (a homoclinic orbit), after 26 passages through a cross-section of the flow.
In interval arithmetic, we show that 26 tiny boxes on the cross-section, one around the periodic orbit and 25 along the homoclinic orbit, are each stretched by the flow across the next box in the growing direction, while staying inside it in all the other directions (Appendix~\ref{app:verification}).
By a topological argument \citep{ZgliczynskiGidea2004}, it follows that for any sequence of two loops, either one period near the periodic orbit or a trip along the homoclinic orbit, there is a trajectory that follows it, and for every periodic sequence there is a periodic orbit; different sequences give different trajectories.
So there are infinitely many periodic orbits, and trajectories whose sequence of loops is as irregular as a sequence of coin tosses.

The basic mechanism underlying the chaos is that
on each oscillation, the whole cluster shrinks toward the edge where $b$ and $c$ are absent, and recovers only after $\pA$ has drifted back below the threshold $\pA^*$ at which a rare cluster stops growing (\fig{attractor}B).
Near that edge the pivot alleles are nearly neutral, so $\pA$ changes slowly, and small differences in where a trajectory arrives near the edge become large differences in how long the cluster lingers there and how deep the oscillation gets (\SIref{si:chaos}).
Like the cycle, the chaotic attractor has a limited basin of attraction, and it occupies a thin slab of parameter space interleaved with periodic windows: changing the fitnesses by a few parts in $10^6$ can replace it by a periodic orbit (\SIref{si:chaos}).

\section*{Discussion}

We have shown that constant, frequency-independent selection on haplotypes can maintain a stable polymorphism, a stable oscillation, and even chaotic fluctuations, once there are three or more recombining loci.
The equilibria and the cycle are proved to exist and to be stable, and the dynamics to be chaotic, by computer-assisted proofs in exact rational or interval arithmetic; that the chaos is attracting is established numerically.
All of these rely on the same architecture: a pivot locus that is nearly neutral on the common background, and a small cluster of haplotypes carrying minor alleles at two other loci, whose driver can grow only below a threshold pivot frequency.
With two loci the rare chromosomes always push the pivot toward the allele that helps them grow, a positive feedback; with three, an offshoot of the driver can make them push the other way, and a slowly decaying reservoir damps the resulting oscillation.
When the cluster grows too large for the reservoir to keep up, the damping fails, and the equilibrium can give way to a stable cycle, and further on to chaos.

The intuition that suggested that there should be no stable polymorphic equilibria was reasonable. 
Near a polymorphic equilibrium, a haplotype that rises in frequency favors the other haplotypes that share its alleles, and they in turn favor it, so the fluctuation grows instead of decaying.
With two loci this intuition is exactly correct.
The only haplotypes that share an allele with each of the two favored combinations $AB$ and $ab$ are $Ab$ and $aB$, and reciprocal sign epistasis makes these the unfit ones, so when $ab$ rises, the recombinants it produces with $AB$ are selected against.
However, we see that with three loci this intution fails, because there is room for a fit haplotype that shares alleles with the rising haplotype at some loci and with its opponents at others, and so acts as a bridge between them.
In our examples this bridge is the offshoot $ABc$.
It shares the minor allele $c$ with the driver $abc$ and is produced from it by crossovers between the partner loci, so it rises whenever the driver rises; but it carries the pivot allele $A$, so as it rises it pushes the pivot toward $A$, the allele under which the driver declines.
A rise of the driver therefore sets off a negative feedback instead of a positive one, and the reservoir damps the oscillation that such a loop produces.

Stable polymorphisms and cycles under constant diploid viability selection have long been known \citep{Akin1982, Hastings1981, HofbauerIooss1984}, but they rely on dominance and on epistasis that cannot be written as a sum (or product) of haplotype fitnesses.
Whenever the fitness of a diploid is not additive across its two haplotypes, random union of gametes already makes haplotype fitnesses frequency-dependent; without this, recombination is the only source of effective frequency dependence, so it takes more loci, and a more specific architecture, to achieve the same effect.
To our knowledge, our stable three-locus examples, along with that of \citet{ShenFeldman2026}, are the first stable polymorphisms under constant selection on haplotypes, and Table~\ref{tab:cycle} the first stable cycle.
We are also not aware of any previous example of chaos under constant selection, with or without dominance; chaos has been reported under cyclically varying selection \citep{KirzhnerEtAl1996, KirzhnerEtAl1998} and frequency-dependent selection \citep{Altenberg1991}.

The mechanism found here seems possible in nature but unlikely to be common.
It requires a specific pattern of sign epistasis, in which the pivot allele that is favored in the offshoot is disfavored in the driver and the reservoir, and very weak direct selection on the pivot (by \eq{equilibrium-example}, of order the cluster frequency times the reservoir's decay rate, divided by $\rr_2$).
In a finite population, genetic drift would also matter, since the cluster is rare and the pivot alleles are nearly neutral on the background, so a stable deterministic equilibrium would act only as a weak restoring force.
On the other hand, the ingredients are not exotic: nearly neutral polymorphisms are frequent and the stable states need neither extremely rare haplotypes nor more than moderate tuning.
For instance, in the examples we have found, one could imagine that the pivot locus and the partner loci are in a pair of genes whose proteins must bind for some function, with the $A/a$ and $B/b$ loci at the active sites. 
The $c$ allele destabilizes the partner protein, making the function more dependent on having the precise pairings $AB$ or $ab$, but improving binding in these cases.  

More important than the specific mechanism found here is the conclusion that the most basic equations of evolution allow for a much wider range of behavior than we believed.
In a real population, there are far more than a handful of polymorphic loci, and all of them have epistatic interactions with each other (most presumably very weak, but a few strong), with recombination rates among different pairs of loci spanning orders of magnitude.
What kinds of dynamics can such systems produce? 
Is it possible that behavior that seems exotic for small systems could be common? 
On the other hand, these results also represent a narrowing of the possibilities.
While it has long been known that mean fitness need not increase under the combined action of selection and recombination \citep{Moran1964, Burger2000}, one could reasonably have hoped that some other function
balancing fitness and linkage disequilibrium would always be increasing;
the existence of stable limit cycles and chaos shows that no such generic function exists.

\section*{Data availability}

Code to reproduce all figures and calculations, the exact rational data for every example, and the verification scripts will be made available on GitHub, with a guide to which files produce each result.

\section*{Acknowledgments}

Claude Opus 5.5 was used extensively for both analysis and writing.
We thank Marc Feldman, Daniel Fisher, and Nick Barton for helpful discussions.
This work was supported by NSF 2146260.

\bibliography{refs}

\appendix
\renewcommand{\thesection}{\Alph{section}}
\renewcommand{\theequation}{\Alph{section}\arabic{equation}}
\renewcommand{\thetable}{\Alph{section}\arabic{table}}
\makeatletter\@addtoreset{equation}{section}\@addtoreset{table}{section}\makeatother

\section{Verification}
\label{app:verification}

Treating all $2^\nloci$ frequencies as independent, the Jacobian of \eq{dynamics} is
\begin{equation}
J_{\gen i \gen j} = (\gnum{\fit}{i} - \bar \fit)\delta_{\gen i \gen j} - \gnum{\freq}{i}\gnum{\fit}{j} + \sum_{k=1}^{\nloci-1}\rr_k\left(\ind_{\le k}(\gen i, \gen j)\, \rgt{k} + \lft{k}\,\ind_{> k}(\gen i, \gen j) - \delta_{\gen i\gen j}\right),
\label{jacobian}
\end{equation}
where $\ind_{\le k}(\gen i, \gen j) = 1$ if $\gen i$ and $\gen j$ agree at loci $1, \dots, k$, and $\ind_{> k}(\gen i, \gen j) = 1$ if they agree at loci $k+1, \dots, \nloci$ \citep[cf.][Eq.~D3]{NovakBarton2017}.
The tangent space of the simplex, $\sum_{\gen i} \delta\gnum{\freq}{i} = 0$, is invariant, and the stability of an equilibrium is decided by the $(2^\nloci - 1)\times(2^\nloci-1)$ matrix $M$ obtained by restricting $J$ to it (eliminating one haplotype frequency).
When some haplotype frequency is below about $10^{-12}$, eigenvalues of $M$ computed in double precision can be badly wrong, so all stability claims in this paper rest on exact rational or rigorous interval arithmetic, or, where labeled numerical, on eigenvalues computed at 40--120 digits.

\subsection*{Polymorphic equilibria}

We find example poylmorphic equilibria in two ways.
In the first method (``frequency-first''), we take exact rational haplotype frequencies and crossover rates, compute the fitnesses exactly from \eq{eqfitness}, and form $M$ with rational entries; the equilibrium condition then holds exactly.
We compute the characteristic polynomial of $M$ exactly and check the Routh--Hurwitz conditions \citep{Gantmacher1959}: all coefficients and all leading Hurwitz determinants positive, which holds if and only if all eigenvalues have negative real parts.
All arithmetic is exact (SymPy, cross-checked with FLINT via python-flint), and the tabulated examples were re-verified with independently written code.

Our second method for finding equilibria is ``fitness-first''. 
For these examples, the fitnesses are prescribed rational numbers and the equilibrium frequencies are not known in closed form.
We computed the equilibrium by Newton's method at 150-digit precision (200 digits for $\rr_2 = 1.25\,\rr_1$), and applied the Krawczyk test \citep{Krawczyk1969} in ball arithmetic \citep[Arb, via python-flint;][]{Johansson2017} at 500 bits (700 for $\rr_2 = 1.25\,\rr_1$) to a box of relative radius $10^{-60}$ around it, with the seven independent frequencies as unknowns.
The Krawczyk image of the box lies strictly inside it, which proves that the box contains exactly one equilibrium for the prescribed fitnesses.
We then evaluated the characteristic polynomial of $M$ in ball arithmetic over the whole box and checked that every coefficient and every entry in the first column of the Routh array is certainly positive, so that the equilibrium is linearly stable.
As a cross-check, the rational point at the centre of the box is an exact equilibrium for fitnesses within $10^{-140}$ of the prescribed ones, and it passes the exact Routh--Hurwitz test above.

\subsection*{Stable limit cycle}

Periodic orbits were computed by Newton shooting on the period and initial condition in additive log-ratio coordinates, with Floquet multipliers from the monodromy matrix; the cycle of Table~\ref{tab:cycle} has nontrivial multipliers $0.242 \pm 0.366i$ (modulus 0.44).
We verified this cycle, with the fitnesses exactly as given, by a computer-assisted proof in interval arithmetic with directed rounding, using a Lohner-type Taylor integrator of order 30 with QR-based propagation of sets.
The Poincar\'e map on the section $\log(\freq_{ABc}/\freq_{ABC}) = -7.56$, computed as a composition of 16 section-to-section maps, maps a box of radius $10^{-10}$ around the numerical fixed point into its interior and is a contraction there, with constant at most 0.671 in a suitable norm.
Hence there is a unique periodic orbit through the box, with period in $[1616.41, 1616.44]$, and all its nontrivial Floquet multipliers have modulus at most 0.671, so the cycle is asymptotically stable.

\subsection*{Chaos}

 The proof of chaos is for the fitnesses at $\tau = 6923/1250$ (Appendix~\ref{app:data}), with the CAPD library \citep{Kapela2021}, in interval arithmetic with directed rounding and with the exact rational parameters enclosed in intervals.
On the cross-section $\log(\freq_{ABc}/\freq_{ABC}) = -7.525$ (crossed with the ratio increasing), we take 26 small parallelograms: $N_0$, centred on the unstable period-1 orbit, and $H_0, \dots, H_{24}$, centred on successive points of a numerically computed homoclinic orbit to it.
Each has one expanding direction, along the orbit's unstable direction, with half-width $2\e{-8}$ (one has $3\e{-8}$), and five contracting directions with half-width $5\e{-9}$ (one has $10^{-9}$).
For each parallelogram we enclose the image under the flow, up to its next passage through the cross-section (by way of intermediate sections), as a quadratic polynomial in the expanding coordinate plus an interval remainder.
We then check, in the coordinates of the target parallelogram, that the image does not touch its faces in the contracting directions and that the two ends of the image lie beyond opposite ends of it in the expanding direction.
These two conditions imply a ``covering relation'' \citep[][Theorem~16]{ZgliczynskiGidea2004}, and they hold for $N_0 \Rightarrow N_0$ and for $N_0 \Rightarrow H_0 \Rightarrow H_1 \Rightarrow \dots \Rightarrow H_{24} \Rightarrow N_0$; in the contracting directions, the images reach at most 0.28 of the target's half-width.
Since the map on each parallelogram is a single continuous map, the theorem of \citet[][Theorem~9 and Corollary~12]{ZgliczynskiGidea2004} on chains of covering relations gives a periodic orbit for every periodic sequence of the two loops $N_0 \Rightarrow N_0$ and $N_0 \Rightarrow H_0 \Rightarrow \dots \Rightarrow N_0$, and a trajectory for every infinite sequence.
Four returns after the start of a loop, a trajectory is in $H_3$ if the loop is the long one and in $N_0$, $H_0$, $H_1$, or $H_2$ if it is the short one, and $H_3$ is disjoint from these four.
In the same computation, we check that each of these maps is the first return to the cross-section (the enclosure of the trajectories crosses it in the increasing direction only at the end), so the returns of a trajectory are determined by the trajectory itself, and different sequences give different trajectories.
The computation took about 30 core-hours; details are in \SIref{si:chaos}.

\paragraph{The chaotic attractor (numerical).} We integrated the dynamics in additive log-ratio coordinates with a compiled 8th-order Runge--Kutta integrator with analytic Jacobian and variational equations, and computed Lyapunov exponents by integrating tangent vectors with periodic re-orthonormalization \citep{Benettin1980}, with standard errors from block averages; the step-size control must include the tangent vectors.
The value of $\lambda_1$ for Table~\ref{tab:chaos} comes from five runs of $4\e{6}$--$4\e{7}$ time units with three integrators (8th-order Runge--Kutta, LSODA, and a Taylor-series method of order 30), which agree to within about 2\%; further checks are in \SIref{si:chaos}.

\section{Data for the examples}
\label{app:data}

All examples are also provided in machine-readable form with the code (see Data availability): the frequency-first examples with their exact rational frequencies, and the fitness-first examples with their exact rational fitnesses, the rational centres of their certified boxes, and their certificates.
Below, fitness vectors list the haplotypes $ABC$, $aBC$, $AbC$, $abC$, $ABc$, $aBc$, $Abc$, and $abc$, in that order, with $\rr_1 = 1$.

\subsection*{Fitness-first polymorphic equilibria}

 All are certified as described in Appendix~\ref{app:verification}.
\begin{itemize}
\item The simple example (Table~\ref{tab:example}): $\rr_2 = 1/10$ and $\fit = (0,\allowbreak\ 10^{-8},\allowbreak\ -1/1000,\allowbreak\ 0,\allowbreak\ 73/100,\allowbreak\ -10^4,\allowbreak\ -10^4,\allowbreak\ 2/5)$.
The equilibrium frequencies, to 13 significant figures, are $\freq_{ABC} = 0.3000202905359$, $\freq_{aBC} = 0.6999757584076$, $\freq_{AbC} = 1.178034653697\e{-6}$, $\freq_{abC} = 2.752392835844\e{-6}$, $\freq_{ABc} = 8.847589465071\e{-9}$, $\freq_{aBc} = 7.636797793546\e{-13}$, $\freq_{Abc} = 3.534063705080\e{-13}$, and $\freq_{abc} = 1.178030327305\e{-8}$.
The eigenvalues are $-9.372\e{-7} \pm 4.5987\e{-5}i$, $-2.976\e{-4}$, $-0.03995$, $-1.0007$, $-10000.3$, and $-10000.8$.
The same fitnesses with $\bgsel = 10^{-7}$ are also certified ($\fU = 3.95\e{-5}$; slow eigenvalues $-7.677\e{-6} \pm 1.4951\e{-4}i$ and $-2.810\e{-4}$).
\item Moderate fitnesses: $\rr_2 = 1/5$ and $\fit = (0,\allowbreak\ 3/100000,\allowbreak\ -19/600,\allowbreak\ 1/600,\allowbreak\ 23/30,\allowbreak\ -6,\allowbreak\ -6,\allowbreak\ 294/695)$.
Its slow eigenvalues are $-3.35\e{-5} \pm 2.48\e{-3}i$.
\item Equal crossover rates: $\rr_2 = 1$ and $\fit = (0,\allowbreak\ 4\e{-9},\allowbreak\ -137/8000,\allowbreak\ 103/8000,\allowbreak\ 9/10,\allowbreak\ -100,\allowbreak\ -100,\allowbreak\ 304/203)$.
Its slow eigenvalues are $-2.22\e{-8} \pm 3.164\e{-5}i$.
\item With $\rr_2 = 5/4$ (not in Table~\ref{tab:examples}): $\fit = (0,\allowbreak\ 10^{-11},\allowbreak\ -28837/56160000,\allowbreak\ 27323/56160000,\allowbreak\ 11/10,\allowbreak\ -1000,\allowbreak\ -1000,\allowbreak\ 28045/16028)$.
At equilibrium $\fU = 4.9\e{-8}$, the rarest haplotype has frequency $2.6\e{-16}$, and the slow eigenvalues are $-4.05\e{-8} \pm 1.586\e{-6}i$ and $-1.31\e{-5}$.
\end{itemize}

\subsection*{Frequency-first polymorphic equilibria} 

These are given by exact rational frequencies; their fitnesses follow exactly from \eq{eqfitness}, and Table~\ref{tab:moderate-cluster} shows one of them rounded.
\begin{itemize}
\item Small cluster ($\rr_2 = 1/10$; the start of the family that gives the limit cycle and chaos):
\begin{center}
\small
\begin{tabular}{ll}
$\freq_{ABC} = 1553156887/(5\e{9})$ & $\freq_{aBC} = 3440282551/(5\e{9})$ \\
$\freq_{AbC} = 217329/(6.25\e{8})$ & $\freq_{abC} = 8457997/10^{10}$ \\
$\freq_{ABc} = 495953/10^{10}$ & $\freq_{aBc} = 8797/(2\e{9})$ \\
$\freq_{Abc} = 38991/(5\e{9})$ & $\freq_{abc} = 567943/10^{10}$
\end{tabular}
\end{center}
\item Moderate frequencies (Table~\ref{tab:moderate-cluster}; $\rr_2 = 67576/893507$; slow eigenvalues $-2.53\e{-4} \pm 2.98\e{-3}i$): $\gnum{\freq}{i} = n_{\gen i}/(10^{12}+1)$ with
\begin{center}
\small
\begin{tabular}{llll}
$n_{ABC} = 342310990925$ & $n_{aBC} = 641297097198$ & $n_{AbC} = 5170719244$ & $n_{abC} = 9926412824$ \\
$n_{ABc} = 302697043$ & $n_{aBc} = 132300728$ & $n_{Abc} = 219655522$ & $n_{abc} = 640126517$
\end{tabular}
\end{center}
\item Background favors $A$ ($\rr_2 = 67905/964211$; a large cluster, just above the fold at which the stable equilibrium appears):
\begin{center}
\small
\begin{tabular}{ll}
$\freq_{ABC} = 348197840897/10^{12}$ & $\freq_{aBC} = 155194317503/(2.5\e{11})$ \\
$\freq_{AbC} = 405324013/(4\e{10})$ & $\freq_{abC} = 18426148767/10^{12}$ \\
$\freq_{ABc} = 94833687/(2\e{11})$ & $\freq_{aBc} = 311044697/10^{12}$ \\
$\freq_{Abc} = 507711237/10^{12}$ & $\freq_{abc} = 117271563/10^{11}$
\end{tabular}
\end{center}
\item Largest cluster ($\rr_2 = 172062/69414757 \approx 2.48\e{-3}$, cluster 4.0\%), $\rr_2 = 3/10$ (cluster 2.0\%), and $\rr_2 \approx 0.0225$ and $0.103$ (clusters 1.4\% and 1.5\%, all haplotype frequencies above $2\e{-4}$): exact frequencies provided with the code.
\item Four to six loci, with crossover rates $(1, 1/10, 1)$, $(1, 1/10, 1, 1)$, and $(1, 1/10, 1, 1, 1)$: exact frequencies provided with the code; their leading eigenvalues are $-1.17\e{-4}$, $-3.0\e{-4}$, and $-4.6\e{-5}$.
\end{itemize}

\begin{table}[ht]
\centering
\caption{\textbf{A stable three-locus polymorphism with no extreme numbers.}
Haplotype frequencies and Malthusian fitnesses (in units of $\rr_1$) of the example with moderate frequencies of Table~\ref{tab:examples}, with $\rr_2 = (67576/893507)\,\rr_1 \approx 0.0756\,\rr_1$; the frequencies are exact rationals rounded to six significant figures, and the fitnesses are computed exactly from them by \eq{eqfitness}.
The cluster has total frequency $\fU = 0.0164$, and every haplotype has frequency at least $1.3\e{-4}$.
Stability verified in exact arithmetic.}
\label{tab:moderate-cluster}
\small
\begin{tabular}{llrr}
\toprule
role & haplotype & frequency $\gnum{\freq}{i}$ & fitness $\gnum{\fit}{i}$ \\
\midrule
background & $ABC$ & 0.342311 & 0 \\
           & $aBC$ & 0.641297 & $+2.18324\e{-7}$ \\
reservoir  & $AbC$ & $5.17072\e{-3}$ & $-0.0192549$ \\
           & $abC$ & $9.92641\e{-3}$ & $+0.00353873$ \\
driver     & $Abc$ & $2.19656\e{-4}$ & $-0.289005$ \\
           & $abc$ & $6.40127\e{-4}$ & $+0.198225$ \\
offshoot   & $ABc$ & $3.02697\e{-4}$ & $+0.464621$ \\
           & $aBc$ & $1.32301\e{-4}$ & $-1.54293$ \\
\bottomrule
\end{tabular}
\end{table}

\subsection*{Chaos} 

Table~\ref{tab:chaos} gives the fitnesses of the chaotic attractor of \figs{chaos}{attractor}.
The proof of chaos is for another point on the same family, $\tau = 6923/1250$ ($\tau - \tauH = 2.24999\ldots$), with $\rr_2 = 1/10$ and the exact equilibrium frequencies
\begin{center}
\small
\begin{tabular}{ll}
$\freq_{ABC} = 3859909765573/(1.25\e{13})$ & $\freq_{aBC} = 341970107719/(5\e{11})$ \\
$\freq_{AbC} = 1504568667/(7.8125\e{11})$ & $\freq_{abC} = 58554713231/(1.25\e{13})$ \\
$\freq_{ABc} = 3433482619/(1.25\e{13})$ & $\freq_{aBc} = 60901631/(2.5\e{12})$ \\
$\freq_{Abc} = 269934693/(6.25\e{12})$ & $\freq_{abc} = 3931869389/(1.25\e{13})$
\end{tabular}
\end{center}
(the small-cluster example with all six cluster frequencies multiplied by $\tau$ at fixed pivot frequency).
Its fitnesses follow exactly from \eq{eqfitness}; to ten significant figures, $\fit = (0,\allowbreak\ 7.365804771\e{-6},\allowbreak\ -0.06979870726,\allowbreak\ 0.02111354614,\allowbreak\ 0.6874473641,\allowbreak\ -9.201415157,\allowbreak\ -1.479340474,\allowbreak\ 0.3153633780)$, and the exact values are provided with the code.

\begin{table}[ht]
\centering
\caption{\textbf{Fitnesses that produce a chaotic attractor.}
Malthusian fitnesses in units of $\rr_1$, with $\rr_2 = \rr_1/10$ (\figs{chaos}{attractor}; $\tau - \tauH = 2.18$ on the family through the example with a small cluster).
The last digits matter: rounded to six significant figures, these fitnesses give a stable orbit of period 14 (reached after a chaotic transient of about $10^6$ time units), and rounded to four, a period-4 orbit, although rounding to five figures leaves the dynamics chaotic.
The interior equilibrium, an unstable focus, is given for reference.
All results for this example are numerical.}
\label{tab:chaos}
\small
\begin{tabular}{llrr}
\toprule
role & haplotype & fitness & equilibrium frequency \\
\midrule
background & $ABC$ & 0 & 0.30882 \\
           & $aBC$ & $+7.272774\e{-6}$ & 0.6840 \\
reservoir  & $AbC$ & $-0.06979917$ & $1.901\e{-3}$ \\
           & $abC$ & $+0.02111304$ & $4.625\e{-3}$ \\
driver     & $Abc$ & $-1.479302$ & $4.264\e{-5}$ \\
           & $abc$ & $+0.3153770$ & $3.106\e{-4}$ \\
offshoot   & $ABc$ & $+0.6874418$ & $2.712\e{-4}$ \\
           & $aBc$ & $-9.201585$ & $2.405\e{-5}$ \\
\bottomrule
\end{tabular}
\end{table}

\clearpage
\setcounter{section}{0}\setcounter{subsection}{0}\setcounter{equation}{0}\setcounter{figure}{0}\setcounter{table}{0}
\counterwithout{equation}{section}\counterwithout{figure}{section}\counterwithout{table}{section}
\renewcommand{\thesection}{S\arabic{section}}
\renewcommand{\theequation}{S\arabic{equation}}
\renewcommand{\thefigure}{S\arabic{figure}}
\renewcommand{\thetable}{S\arabic{table}}
\renewcommand{\theHsection}{S\arabic{section}}
\renewcommand{\theHequation}{S\arabic{equation}}
\renewcommand{\theHfigure}{S\arabic{figure}}
\renewcommand{\theHtable}{S\arabic{table}}
\renewcommand{\fig}[1]{Fig.~\ref{S-fig:#1}}
\renewcommand{\figs}[2]{Figs.~\ref{S-fig:#1} and \ref{S-fig:#2}}
\addtocontents{toc}{\protect\setcounter{tocdepth}{3}}
\begin{center}{\Large\bfseries Supplementary Information for ``Constant selection on haplotypes can maintain genetic diversity and lead to cycles and chaos''\par}\end{center}
\bigskip
This Supplementary Information collects the derivations, extensions, and numerical details that the main text does not need for its claims.
Section, equation, figure, and table numbers with an ``S'' refer to this document; equation, figure, and table numbers without one, and Appendices~\ref{app:verification} and \ref{app:data}, refer to the main text.
Section~\ref{S-si:model} gives the model with general recombination schemes, its Jacobian, and numerical methods.
Section~\ref{S-si:model} also shows that selection drops out of the Jacobian at an equilibrium in log-ratio coordinates, and Section~\ref{S-si:det2} uses this to derive the two-locus determinant \eq{det2} by hand.
Section~\ref{S-si:family} treats the family of fitnesses of the main text's simple example in detail, including larger clusters and the Hopf bifurcation, and Section~\ref{S-si:theory} gives the small-cluster theory for general fitnesses, with the two numbers that decide stability.
Section~\ref{S-si:search} describes how the frequency-first examples were found and the one-parameter families through them, Section~\ref{S-si:robustness} the evidence that the stable equilibria are not knife-edge cases, Section~\ref{S-si:cycle} the proof of the Hopf bifurcation, and Section~\ref{S-si:chaos} the numerical evidence for chaos and the details of its proof.
Section~\ref{S-si:diploid} compares our results with diploid models.
Table~\ref{S-tab:symbols} lists the symbols used throughout.

\begin{table}[ht]
\centering
\caption{\textbf{Frequently used symbols.}}
\label{S-tab:symbols}
\small
\begin{tabular}{lp{0.74\textwidth}}
\toprule
Symbol & Definition \\
\midrule
$\gen i$, $\gnum{\freq}{i}$, $\gnum{\fit}{i}$ & haplotype, its frequency, and its (Malthusian) fitness \\
$\nloci$ & number of loci \\
$\rr_k$ & crossover rate between loci $k$ and $k+1$; time is measured in units of $1/\rr_1$ \\
$A/a$ & alleles at the pivot locus (locus 1); $A$ is the allele that suppresses the cluster \\
$\pA$ & frequency of $A$ (so $a$ has frequency $1-\pA$) \\
$\bgsel$ & fitness of $aBC$ relative to $ABC$: direct selection on the pivot on the common background \\
$\clset$, $\fU$ & the cluster (the set of haplotypes carrying $b$ or $c$) and its total frequency \\
$\grow(\pA)$ & growth rate of a rare cluster when the pivot allele frequency is $\pA$ \\
$\pA^*$ & threshold pivot frequency at which $\grow(\pA^*) = 0$ \\
$\wD$, $\wO$, $\sres$ & fitnesses of the driver $abc$ and the offshoot $ABc$, and cost of the reservoir haplotype $AbC$ ($\fit_{AbC} = -\sres$), in the family of the main text's simple example \\
$\goff$ & decay rate of the offshoot in units of $\rr_2$ \eq{nu-def} \\
$\ydrv$, $\zoff$, $\Rres$ & frequencies of the driver ($abc$), the offshoot ($ABc$), and the reservoir ($abC$ and $AbC$) \\
$\Hdrv$ & push of the driver and the offshoot on the pivot per unit driver frequency; in the family of the main text, the net flux of $A$ from $c$ to $C$ chromosomes \eq{S-export-H} \\
$\Pres$, $\hy$ & push of the reservoir, and net push of the cluster, on the pivot per unit driver frequency \eq{export} \\
$\omega$, $\mu$ & angular frequency of the slow oscillation of the pivot and the cluster, and eigenvalues \\
$\lowpass$ & low-pass factor: how well the reservoir keeps up with the oscillation \eq{S-lowpass} \\
$\sres_{\max}$ & largest reservoir cost at which a small cluster is stable \eq{S-smax} \\
$\epsr$; $\sresc$, $\bgselc$ & small parameter of the main text's expansion, $\epsr = \rr_2$; coefficients $\sres = \sresc\epsr^3$, $\bgsel = \bgselc\epsr^8$ \eq{param-scaling} \\
$\ts$; $\Pv$, $\Yv$, $\Zv$, $\Rv$ & slow time $\epsr^4 t$; rescaled $\pA - \pA^*$, $\ydrv$, $\zoff$, $\Rres$ \eq{var-scaling} \\
$\kres$ & $\pA^*\sresc$: the reservoir decays at rate $\pA^*\sres = \kres\epsr^3$ (Section~\ref{S-si:family}) \\
$\xoff$, $\greg$ & the offshoot's lag and recycling \eq{S-export-H} \\
$\Jpd$ & Jacobian of the planar pivot--driver system \eq{S-planar-full} at the equilibrium \eq{S-jacobian-full} \\
$\Kregen$, $\Xoff$ & $\rr_2\greg$ and $\epsr^7\xoff\hat\Yv$: recycling and the offshoot's lag in the slow Jacobian in the original variables \eq{S-jacobian-t} \\
$\Ty$ & damping coefficient of the slow oscillation for general fitnesses, per unit driver frequency \eq{S-sloweigs} \\
$\Gpush$, $\Qreg$ & the two dimensionless numbers that decide the stability of a small cluster \eq{S-two-groups} \\
\bottomrule
\end{tabular}
\end{table}

\tableofcontents

\section{The model: general recombination, the Jacobian, and numerics}
\label{S-si:model}

The model, the equilibrium fitnesses, and the Jacobian extend directly to recombination schemes other than single crossovers; we use this in Section~\ref{S-si:det2} and to test double crossovers in Section~\ref{S-si:robustness}.
In general, a recombination event divides the loci into two complementary nonempty sets $\mathcal S$ and $\mathcal S^c$: the new haplotype inherits the loci in $\mathcal S$ from one of the two recombining haplotypes and those in $\mathcal S^c$ from the other.
Since the two recombining haplotypes are a random pair, the event is described by the unordered bipartition $\{\mathcal S, \mathcal S^c\}$, and we write $\rho_{\mathcal S}$ ($= \rho_{\mathcal S^c}$) for its rate.
Then \eq{dynamics} becomes
\begin{equation}
\frac{d\gnum{\freq}{i}}{dt} = (\gnum{\fit}{i} - \bar \fit)\gnum{\freq}{i} + \sum_{\{\mathcal S, \mathcal S^c\}} \rho_{\mathcal S}\left(\freq_{\mathcal S}(\gen i) \freq_{\mathcal S^c}(\gen i) - \gnum{\freq}{i}\right),
\label{S-dynamicsgeneral}
\end{equation}
where the sum runs over the $2^{\nloci - 1} - 1$ bipartitions, each counted once, and $\freq_{\mathcal S}(\gen i)$ is the frequency of haplotypes that match $\gen i$ on the loci in $\mathcal S$.
Single crossovers between loci $k$ and $k+1$ are the bipartition $\{\{1, \dots, k\}, \{k+1, \dots, \nloci\}\}$, with rate $\rr_k$; all other bipartitions then have rate zero.
Setting the right-hand side to zero gives the equilibrium fitnesses
\begin{equation}
\gnum{\fit}{i} = \bar \fit + \sum_{\{\mathcal S, \mathcal S^c\}} \rho_{\mathcal S} \left( 1 - \frac{\freq_{\mathcal S}(\gen i) \freq_{\mathcal S^c}(\gen i)}{\gnum{\freq}{i}} \right),
\label{S-eqfitnessgeneral}
\end{equation}
which reduces to \eq{eqfitness} for single crossovers.

The Jacobian of the right-hand side of \eq{S-dynamicsgeneral}, treating all $2^L$ frequencies as independent, is
\begin{equation}
J_{\gen i \gen j} = (\gnum{\fit}{i} - \bar \fit)\delta_{\gen i \gen j} - \gnum{\freq}{i}\gnum{\fit}{j} + \sum_{\{\mathcal S, \mathcal S^c\}}\rho_{\mathcal S}\left(\ind_{\mathcal S}(\gen i, \gen j) \freq_{\mathcal S^c}(\gen i) + \freq_{\mathcal S}(\gen i)\ind_{\mathcal S^c}(\gen i, \gen j) - \delta_{\gen i\gen j}\right),
\label{S-jacobian}
\end{equation}
where $\ind_{\mathcal S}(\gen i, \gen j) = 1$ if $\gen i$ and $\gen j$ agree on $\mathcal S$ \citep[cf.][Eq.~D3]{NovakBarton2017}.
On the simplex, every column of $J$ sums to $\sum_{\{\mathcal S, \mathcal S^c\}}\rho_{\mathcal S} - \bar\fit$, so the tangent space of the simplex, $\sum_{\gen i} d\freq_{\gen i} = 0$, is invariant.
The stability of an equilibrium is determined by the $(2^L - 1)\times(2^L-1)$ matrix $M$ obtained by restricting $J$ to this tangent space (eliminating one haplotype frequency).

Fix one haplotype $\gen j$ and use the log-ratios $\log(\gnum{\freq}{i}/\gnum{\freq}{j})$, $\gen i \neq \gen j$, as coordinates on the interior of the simplex.
By \eq{S-dynamicsgeneral}, the mean fitness and the terms $-\gnum{\freq}{i}$ cancel from their time derivatives, which are
\begin{equation}
\frac{d}{dt}\log\frac{\gnum{\freq}{i}}{\gnum{\freq}{j}} = \gnum{\fit}{i} - \gnum{\fit}{j} + \sum_{\{\mathcal S, \mathcal S^c\}} \rho_{\mathcal S}\left(\frac{\freq_{\mathcal S}(\gen i) \freq_{\mathcal S^c}(\gen i)}{\gnum{\freq}{i}} - \frac{\freq_{\mathcal S}(\gen j) \freq_{\mathcal S^c}(\gen j)}{\gnum{\freq}{j}}\right).
\label{S-logratio}
\end{equation}
Selection contributes only the constant drift $\gnum{\fit}{i} - \gnum{\fit}{j}$, so at any equilibrium the Jacobian of \eq{S-logratio} is that of the recombination terms alone: it depends on where the equilibrium is, but not on the fitnesses that put it there.
(At an equilibrium, the Jacobians in these coordinates and in the haplotype frequencies are related by conjugation with the derivative of the change of coordinates, so they have the same eigenvalues and determinant.)
This follows directly from \citet{NovakBarton2017}'s result: the equilibrium frequencies determine the fitnesses through \eq{S-eqfitnessgeneral}, and in these coordinates they visibly determine the stability as well, with no fitnesses to substitute.
Section~\ref{S-si:det2} uses this to compute the determinant of the two-locus Jacobian.

The unnormalized dynamics \eq{dynamics} have an unstable, unphysical direction that changes $\sum_{\gen i}\gnum{\freq}{i}$, so we integrate in log or additive log-ratio coordinates, with implicit methods (Radau and LSODA in SciPy; \citealp{Virtanen2020}).
Rare haplotypes cause a numerical pitfall: when the smallest haplotype frequency is below about $10^{-12}$, eigenvalues computed in double precision can be badly wrong (we found spurious negative leading eigenvalues as large as $-0.9$).
All stability claims in this paper are therefore based on exact rational arithmetic or rigorous interval arithmetic (Appendix~\ref{app:verification}), or, where labeled as numerical, on eigenvalues computed at 40--120 digits.

\section{Determinant of the two-locus Jacobian}
\label{S-si:det2}

The main text shows that every non-neutral interior two-locus equilibrium is unstable, because the determinant \eq{det2} of its Jacobian is positive.
This instability is part of Theorem~S.2 of \citet{BankEtAl2012}, who also showed that there is at most one interior equilibrium; \citet[][Theorem~4]{PontzFeldman2020} gave a shorter proof of the uniqueness.
Both papers obtain the instability indirectly, from an index theorem \citep{Hofbauer1990}: given that the unique interior equilibrium can exist only when two of the monomorphisms are stable, the indices force it to have an odd number of eigenvalues with positive real part.
Here we compute the determinant directly.
The calculation is short because selection with constant fitnesses drops out of the Jacobian at an equilibrium, once the dynamics are written in log-ratio coordinates (Section~\ref{S-si:model}).

With two loci, let $\lr_x = \log(\freq_x/\freq_{ab})$ for $x \in \{AB, Ab, aB\}$, and let $\sgnx_x = +1$ for $x = AB, ab$ and $\sgnx_x = -1$ for $x = Ab, aB$.
The recombination term of \eq{dynamics} for haplotype $x$ is $-\sgnx_x\rr_1\LD$, with $\LD = \freq_{AB}\freq_{ab} - \freq_{Ab}\freq_{aB}$, so
\begin{equation}
\frac{d\lr_x}{dt} = \fit_x - \fit_{ab} - \rr_1\LD\beta_x, \qquad \beta_x = \frac{\sgnx_x}{\freq_x} - \frac{1}{\freq_{ab}}.
\label{S-det2-drift}
\end{equation}
At an equilibrium, the fitnesses drop out of the Jacobian (Section~\ref{S-si:model}), so $M$ has the same determinant as $-\rr_1$ times the $3\times3$ matrix of derivatives $\partial(\LD\beta_x)/\partial\lr_y$, i.e., $\det M = -\rr_1^3\det[\partial(\LD\beta_x)/\partial\lr_y]$.
Since $\freq_x = e^{\lr_x}/(1 + \sum_y e^{\lr_y})$ and $\freq_{ab} = 1/(1 + \sum_y e^{\lr_y})$, we have $\partial\freq_x/\partial\lr_y = \freq_x(\delta_{xy} - \freq_y)$ and $\partial\freq_{ab}/\partial\lr_y = -\freq_{ab}\freq_y$.
So $\partial\beta_x/\partial\lr_y = -(\sgnx_x/\freq_x)\delta_{xy} + \beta_x\freq_y$, and, writing $m_{AB} = \freq_{AB}\freq_{ab}$ and $m_{Ab} = m_{aB} = \freq_{Ab}\freq_{aB}$ for the two products whose difference is $\LD$, $\partial\LD/\partial\lr_y = \sgnx_y m_y - 2\LD\freq_y$.
Together, the matrix is diagonal plus rank one:
\begin{equation}
\frac{\partial(\LD\beta_x)}{\partial\lr_y} = -\LD\,\mathcal F_{xy} + \beta_x n_y, \qquad \mathcal F = \mathrm{diag}\left(\frac{\sgnx_x}{\freq_x}\right), \qquad n_y = \sgnx_y m_y - \LD\freq_y.
\label{S-det2-rankone}
\end{equation}

For $\LD \neq 0$, the matrix determinant lemma says that $\det(-\LD\mathcal F + \boldsymbol\beta\gen n^{\mathsf T}) = \det(-\LD\mathcal F)\,(1 - S/\LD)$, with $S = \gen n^{\mathsf T}\mathcal F^{-1}\boldsymbol\beta$.
Here $\det\mathcal F = 1/(\freq_{AB}\freq_{Ab}\freq_{aB})$, since two of the three signs are negative, and $\mathcal F^{-1} = \mathrm{diag}(\sgnx_x\freq_x)$, so $S = \sum_x n_x(1 - \sgnx_x\freq_x/\freq_{ab})$.
Using $\sum_x \freq_x = 1 - \freq_{ab}$, the two sums in $S$ are $\sum_x n_x = \LD\freq_{ab} - \freq_{Ab}\freq_{aB}$ and $\sum_x \sgnx_x n_x\freq_x = \freq_{AB}^2\freq_{ab} + \freq_{Ab}\freq_{aB}(\freq_{Ab} + \freq_{aB}) - \LD(\freq_{AB}^2 - \freq_{Ab}^2 - \freq_{aB}^2)$, and expanding in the four haplotype frequencies (with $p_A = \freq_{AB} + \freq_{Ab}$ and $p_B = \freq_{AB} + \freq_{aB}$) gives
\begin{equation}
\freq_{ab}(\LD - S) = \LD^2 + p_A(1-p_A)p_B(1-p_B).
\label{S-det2-identity}
\end{equation}
So
\begin{equation}
\det\frac{\partial(\LD\beta_x)}{\partial\lr_y} = \frac{(-\LD)^3}{\freq_{AB}\freq_{Ab}\freq_{aB}}\cdot\frac{\LD - S}{\LD} = -\frac{\LD^2\left(\LD^2 + p_A(1-p_A)p_B(1-p_B)\right)}{\freq_{AB}\freq_{Ab}\freq_{aB}\freq_{ab}},
\end{equation}
and multiplying by $-\rr_1^3$ gives \eq{det2}.

If $\LD = 0$, then $\freq_x = \freq^{\le 1}_x\freq^{>1}_x$ for every haplotype, so by \eq{eqfitness} all four fitnesses are equal: the only interior equilibria with $\LD = 0$ are neutral.
At every other interior equilibrium, $\det M > 0$.
The complex eigenvalues of the real $3\times3$ matrix $M$ come in conjugate pairs, each contributing a positive factor $|\mu|^2$ to the determinant, so $M$ has at least one real eigenvalue, and the product of its real eigenvalues is positive.
Hence at least one real eigenvalue is positive, and every non-neutral interior two-locus equilibrium is unstable.

\section{The family of the main text's example}
\label{S-si:family}

This section derives the four equations \eq{split-dynamics} of the main text from \eq{dynamics}, lists every term that they drop, gives the steps of the eliminations and the linearization that the main text omits, and reports the numerical checks of every order stated there.
It then extends the small-cluster formulas to larger clusters, where the reservoir's lag limits the damping and stability is eventually lost through a Hopf bifurcation, shows that the Hopf bifurcations of this family that we examined are subcritical, and gives the effect of making the lethal haplotypes only nearly lethal.
Throughout, we write $\kres = \pA^*\sresc$, so that the reservoir decays at rate $\pA^*\sres = \kres\epsr^3$.

The main text follows the frequency $\pA_C$ of $A$ among $C$ chromosomes rather than the overall frequency $\pA_{\rm tot}$.
Let $\fc$ be the frequency of $c$ chromosomes and $\pA_c$ the frequency of $A$ among them.
Then, exactly,
\begin{equation}
\frac{d\pA_C}{dt} = \mathrm{Cov}_C(\fit, \ind_A) + (\rr_1 + \rr_2)\,\fc\,(\pA_c - \pA_C), \qquad \frac{d\fc}{dt} = \fc\,(\bar\fit_c - \bar\fit),
\label{S-split-exact}
\end{equation}
where $\mathrm{Cov}_C$ is the covariance of fitness and carrying $A$ among $C$ chromosomes and $\bar\fit_c$ is the mean fitness of $c$ chromosomes: recombination does not change the frequency of $c$, and it changes the composition of the $C$ chromosomes only by swapping pivot alleles with $c$ chromosomes, at every crossover between the pivot and the third locus [derived; checked numerically].
To get \eq{split-dynamics}, set $\freq_{Abc} = \freq_{aBc} = 0$ (lethal sinks), write the $C$ chromosomes as $\freq_{AbC} = \pA_C\Rres + D_C$, $\freq_{abC} = (1-\pA_C)\Rres - D_C$, $\freq_{ABC} = \pA_C(\freq_C - \Rres) - D_C$, and $\freq_{aBC} = (1-\pA_C)(\freq_C - \Rres) + D_C$, with $\freq_C = 1 - \fc$, and use the scalings \eq{param-scaling} and \eq{var-scaling}; below, $\pA$ is $\pA_C$.
The linkage disequilibrium $D_C$ between the pivot and $b$ on $C$ chromosomes is of order $\epsr^9$: it is created by the production of $abC$ from drivers (at rate $\rr_2\ydrv$) and by selection on $AbC$ (at rate $\pA(1-\pA)\sres\Rres$), both of order $\epsr^9$, and removed by pivot recombination at a rate of about one.
The mean fitness $\bar\fit$ is of order $\epsr^8$ (at the equilibrium, $\bar\fit = (1-\pA)\bgsel + \bigo{\epsr^9}$), and the overall frequency of $A$ differs from $\pA$ by $\pA_{\rm tot} - \pA = (1-\pA)\zoff - \pA\ydrv$, of order $\epsr^8$.
Here are the exact equations for the four variables and the terms that \eq{split-dynamics} drops, with their orders in the units of \eq{split-dynamics} (i.e., after dividing the equations for $\pA$, $\Rres$, $\ydrv$, and $\zoff$ by $\epsr^8$, $\epsr^9$, $\epsr^{12}$, and $\epsr^9$).
In every line, replacing $\pA$ by $\pA^*$ in the coefficients costs $\bigo{\epsr^4}$.
\begin{itemize}
\item $\pA$: the covariance in \eq{S-split-exact} is $-\pA(1-\pA)(\bgsel + \sres\Rres/\freq_C) + \pA(1-\pA)\bgsel\Rres/\freq_C - [(1-\pA)\sres + \pA\bgsel]D_C/\freq_C$, and the exchange term is exactly $(1+\rr_2)[(1-\pA)\zoff - \pA\ydrv]$.
Dropped: $-(1-\pA)\sres D_C/\freq_C$, $\bigo{\epsr^4}$; the other terms, $\bigo{\epsr^6}$ or less.
\item $\Rres$: $d\Rres/dt = -\sres\freq_{AbC} - \bar\fit\Rres + \rr_2(\ydrv\freq_C - \Rres\fc)$.
Dropped: $-\sres D_C$, $\bigo{\epsr^3}$; $-\bar\fit\Rres$, $\bigo{\epsr^5}$; $-\rr_2(\ydrv + \Rres)\fc$, $\bigo{\epsr^6}$.
\item $\ydrv$: $d\ydrv/dt = (\wD - \bar\fit)\ydrv - \pA_{\rm tot}\ydrv + \rr_2[(\ydrv + \freq_{abC})\fc - \ydrv]$.
Dropped: $-\bar\fit\ydrv$ and $-(\pA_{\rm tot} - \pA)\ydrv$, both $\bigo{\epsr^4}$; $\rr_2\ydrv\fc$, $\bigo{\epsr^5}$; $-\rr_2 D_C\fc$, $\bigo{\epsr^6}$.
\item $\zoff$: $d\zoff/dt = (\wO - \bar\fit)\zoff - (1-\pA_{\rm tot})\zoff + \rr_2[(\freq_{ABC} + \zoff)\fc - \zoff]$.
Dropped: $-\rr_2\pA(\Rres + \fc)\fc$ and $-\rr_2 D_C\fc$, $\bigo{\epsr^6}$; $-\bar\fit\zoff$, $(\pA_{\rm tot} - \pA)\zoff$, and $\rr_2\zoff\fc$, $\bigo{\epsr^7}$ or less.
\end{itemize}
These orders hold whenever $\Pv$, $\Yv$, $\Zv$, and $\Rv$ are of order one, once $D_C$ has relaxed.
On the slow manifold, $D_C = -\rr_2\ydrv[1 + \bigo{\epsr}]$, so the remainder of the reservoir's line is $\epsr^3\sresc\Yv + \bigo{\epsr^4}$, and $\hat\Rres = \rr_2\hat\ydrv(1 + \sres)/(\pA^*\sres)$ to relative order $\epsr^4$ [derived symbolically].
Some stated orders are conservative: the formal expansion to higher order gives $\hat\Yv = \pA^*(1-\pA^*)\bgselc/\hy + \bigo{\epsr^5}$, and $\hat\Pv = \epsr^3\greg\hat\Yv/\kres - \epsr^4(1-\pA^{*2})\bgselc + \bigo{\epsr^5}$.
The relative error $\bigo{\epsr}$ of $\hat\pA - \pA^* = \rr_2\greg\hat\Rres$ in \eq{S-equilibrium-full} comes from the two $\bigo{\epsr^4}$ terms of the driver's line; including them gives $\hat\pA - \pA^* = \rr_2\greg\hat\Rres - (1-\pA)\bgsel - \pA(1-\pA)\bgsel/(1+\rr_2)$ (using $d\pA/dt = 0$), to relative order $\epsr^2$ ($-0.66\%$ at $\epsr = 0.1$, $-0.03\%$ at $\epsr = 0.025$), while with the mean fitness alone it is not [numerical].
For general fitnesses (nothing lethal), the push of the driver and the offshoot is likewise the exchange flux of pivot alleles between $c$ and $C$ chromosomes (Section~\ref{S-si:theory}).

The main text keeps only the leading terms: the leading-order forms \eq{slaved} of the offshoot and the reservoir (with the reservoir's first-order lag), the planar system \eq{planar} and its Jacobian \eq{reduced-jacobian} through order $\epsr^2$, and the leading orders of the equilibrium and the slow eigenvalues.
Here we carry the expansion through order $\epsr^3$, which brings in the offshoot's lag and recycling, the two effects that amplify the oscillation, and gives the damping rate to relative order $\epsr^2$.

\emph{The offshoot.}
By the last line of \eq{split-dynamics}, $\Zv$ relaxes at rate $\goff/\epsr^3$, so after a transient of duration of order $\epsr^3$ it follows the driver.
Writing $\Zv = (\pA^*/\goff)\Yv + \epsr^3\Zv_1 + \bigo{\epsr^4}$ in that line, and using $d\Yv/d\ts = -\Pv\Yv + \bigo{\epsr^3}$ from the third, gives $\Zv_1 = (2+\epsr)\pA^*\Pv\Yv/\goff^2$, so
\begin{equation}
\Zv = \frac{\pA^*}{\goff}\,\Yv\left[1 + \epsr^3\,\frac{(2+\epsr)\Pv}{\goff}\right] + \bigo{\epsr^4}.
\label{S-offshoot-slaved}
\end{equation}
Of the factor $2 + \epsr$, one comes from the offshoot's lag behind the changing driver, and $1 + \epsr$ from the dependence of its loss rate on $\pA$.
Substituting \eq{S-offshoot-slaved} into the other three lines of \eq{split-dynamics} leaves three slow equations,
\begin{align}
\frac{d\Pv}{d\ts} &= \Hdrv\Yv - \pA^*(1-\pA^*)\bgselc - \epsr(1-\pA^*)\kres\Rv + \epsr^3\xoff\Pv\Yv + \bigo{\epsr^4}, \nn\\
\epsr\frac{d\Rv}{d\ts} &= \Yv - \kres\Rv + \bigo{\epsr^3}, \nn\\
\frac{d\Yv}{d\ts} &= \left(-\Pv + \epsr^3\greg\Rv\right)\Yv + \bigo{\epsr^4},
\label{S-slow-dynamics}
\end{align}
with the order-one coefficients
\begin{equation}
\Hdrv = (1+\epsr)\,\pA^*\left(\frac{1-\pA^*}{\goff} - 1\right), \qquad
\xoff = \frac{(1+\epsr)(2+\epsr)\,\pA^*(1-\pA^*)}{\goff^2}, \qquad
\greg = (1-\pA^*)\left(1 + \frac{\pA^*}{\goff}\right).
\label{S-export-H}
\end{equation}
Here $\Hdrv\Yv$ is the net flux of $A$ from $c$ to $C$ chromosomes, so that $\hy = \Hdrv - \epsr(1-\pA^*)$ \eq{export}; $\epsr^3\xoff\Pv\Yv$ is the offshoot's extra push when $\pA > \pA^*$, from its lag and its slower loss; and $\epsr^3\greg\Rv\Yv$ is recycling, in which the factor $1-\pA^*$ of $\greg$ is the share of $abC$ in the reservoir, and the terms $1$ and $\pA^*/\goff$ come from drivers that are spared and offshoots that are turned back into drivers.

\emph{The reservoir.}
By the second line of \eq{S-slow-dynamics}, $\Rv$ relaxes at rate $\kres/\epsr$, so after a transient of duration of order $\epsr$ it too follows the driver, with a lag.
Iterating $\Rv = (\Yv - \epsr\,d\Rv/d\ts)/\kres + \bigo{\epsr^3}$ twice gives $\Rv = \Yv/\kres - \epsr\,\dot\Yv/\kres^2 + \epsr^2\ddot\Yv/\kres^3 + \bigo{\epsr^3}$, where dots denote derivatives with respect to $\ts$.
By the first and third lines of \eq{S-slow-dynamics}, $\dot\Yv = -\Pv\Yv + \bigo{\epsr^3}$ and $\ddot\Yv = -[\Hdrv\Yv - \pA^*(1-\pA^*)\bgselc - \Pv^2]\Yv + \bigo{\epsr}$, so
\begin{equation}
\Rv = \frac{\Yv}{\kres}\left[1 + \epsr\,\frac{\Pv}{\kres} - \epsr^2\,\frac{\Hdrv\Yv - \pA^*(1-\pA^*)\bgselc - \Pv^2}{\kres^2}\right] + \bigo{\epsr^3}.
\label{S-reservoir-slaved}
\end{equation}
Substituting \eq{S-reservoir-slaved} into the first and third lines of \eq{S-slow-dynamics} gives the planar system through order $\epsr^3$,
\begin{align}
\frac{d\Pv}{d\ts} &= \hy\Yv - \pA^*(1-\pA^*)\bgselc - \epsr^2\,\frac{(1-\pA^*)\Pv\Yv}{\kres} + \epsr^3\xoff\Pv\Yv
 + \epsr^3\,\frac{(1-\pA^*)\Yv\left[\hy\Yv - \pA^*(1-\pA^*)\bgselc - \Pv^2\right]}{\kres^2} + \bigo{\epsr^4}, \nn\\
\frac{d\Yv}{d\ts} &= -\Pv\Yv + \epsr^3\,\frac{\greg\Yv^2}{\kres} + \bigo{\epsr^4},
\label{S-planar-full}
\end{align}
of which \eq{planar} is the truncation at order $\epsr^3$ (in the last term of the first line, $\Hdrv$ is replaced by $\hy$, which changes it only at order $\epsr^4$).
The terms in $\Pv\Yv$ are the lags of the reservoir (order $\epsr^2$) and of the offshoot (order $\epsr^3$); the term in $\Yv^2$ is recycling; and the last term of the first line is a second-order correction to the reservoir's lag.

\emph{The equilibrium.}
At the equilibrium of \eq{S-planar-full}, the second line gives $\hat\Pv = \epsr^3\greg\hat\Yv/\kres + \bigo{\epsr^4}$.
In the first line, the $\epsr^2$ term and the offshoot's term are then of order $\epsr^5$ or smaller, and the last term is of order $\epsr^4$ or smaller, because $\hy\hat\Yv - \pA^*(1-\pA^*)\bgselc$ is then of order $\epsr^4$; so $\hat\Yv = \pA^*(1-\pA^*)\bgselc/\hy + \bigo{\epsr^4}$.
By \eq{S-reservoir-slaved} and \eq{S-offshoot-slaved}, $\hat\Rv = \hat\Yv/\kres + \bigo{\epsr^3}$ and $\hat\Zv = (\pA^*/\goff)\hat\Yv + \bigo{\epsr^4}$, and \eq{var-scaling} turns these into
\begin{equation}
\begin{gathered}
\hat\ydrv = \frac{\pA^*(1-\pA^*)\,\bgsel}{\hy}\left[1 + \bigo{\epsr^4}\right], \qquad
\hat\zoff = \frac{\pA^*}{\goff}\,\hat\ydrv\left[1 + \bigo{\epsr^4}\right], \\
\hat\Rres = \frac{\rr_2}{\pA^*\sres}\,\hat\ydrv\left[1 + \bigo{\epsr^3}\right], \qquad
\hat\pA - \pA^* = \rr_2\greg\hat\Rres\left[1 + \bigo{\epsr}\right],
\end{gathered}
\label{S-equilibrium-full}
\end{equation}
which sharpens \eq{equilibrium-example}.

\emph{The linearization.}
The Jacobian of \eq{S-planar-full} at the equilibrium is
\begin{equation}
\Jpd = \begin{pmatrix}
-\epsr^2\,\dfrac{(1-\pA^*)\hat\Yv}{\kres} + \epsr^3\xoff\hat\Yv + \bigo{\epsr^4} & \hy + \epsr^3\,\dfrac{\pA^*(1-\pA^*)^2\bgselc}{\kres^2} + \bigo{\epsr^4} \\[2ex]
-\hat\Yv + \bigo{\epsr^4} & \epsr^3\,\dfrac{\greg\hat\Yv}{\kres} + \bigo{\epsr^4}
\end{pmatrix}.
\label{S-jacobian-full}
\end{equation}
In the first row, the reservoir's second-order lag contributes only to the off-diagonal entry (its derivative with respect to $\Pv$ is of order $\epsr^6$), where we used $\hy\hat\Yv = \pA^*(1-\pA^*)\bgselc + \bigo{\epsr^4}$; in the second row, the diagonal entry is $-\hat\Pv + 2\epsr^3\greg\hat\Yv/\kres$.
With $\gamma = -\epsr^4\,\mathrm{tr}\,\Jpd/2$ and $\omega^2 = \epsr^8[\det\Jpd - (\mathrm{tr}\,\Jpd)^2/4]$, and $\epsr^6\hat\Yv/\kres = \hat\Rres[1 + \bigo{\epsr^3}]$ and $\epsr\kres = \pA^*\sres/\rr_2^2$, the damping rate and the frequency of the oscillation are
\begin{equation}
\begin{gathered}
\gamma = \tfrac12\hat\Rres\left[(1-\pA^*) - \rr_2\greg - \frac{\pA^*\xoff\,\sres}{\rr_2^2}\right]\left[1 + \bigo{\epsr^2}\right], \\
\omega^2 = \pA^*(1-\pA^*)\bgsel\left[1 + \frac{(1-\pA^*)\hat\Rres}{\pA^*\sres}\right]\left[1 + \bigo{\epsr^4}\right],
\end{gathered}
\label{S-damping-full}
\end{equation}
whose leading terms are \eq{damping-example}.
The three terms in the bracket of $\gamma$ are the three terms on the diagonal of $\Jpd$: the reservoir's lag, which damps the oscillation, and recycling and the offshoot's lag, which amplify it.
For the example, the bracket is $0.7 - 0.123 - 0.091 = 0.487$, and \eq{S-damping-full} gives $\gamma = 9.59\e{-7}$ and $\omega = 4.604\e{-5}$, 2.4\% and 0.1\% from the exact values (Table~\ref{tab:predictions}), against 47\% and $-0.4\%$ for the leading terms.

Within the ordering, the two amplifying terms are of relative order $\epsr$, so the equilibrium is stable whenever it exists with $\bgsel > 0$ (main text).
They decide stability only at the edges of the ordering.
The bracket of $\gamma$ vanishes when the reservoir's cost reaches
\begin{equation}
\sres_{\max} = \frac{\rr_2^2\left[(1-\pA^*) - \rr_2\greg\right]}{\pA^*\xoff} = \frac{\rr_2^2\goff^2\left[1 - \rr_2(1 + \pA^*/\goff)\right]}{\pA^{*2}(1+\rr_2)(2+\rr_2)},
\label{S-smax}
\end{equation}
so stability is lost through recycling when $\goff$ is of order $\rr_2$, and through the offshoot's lag when $\sres$ is of order $\rr_2^2$.
Together with $\hy > 0$, the requirement $\sres_{\max} > 0$ (i.e., $\rr_2\greg < 1 - \pA^*$) gives a window for the offshoot's decay rate:
\begin{equation}
\frac{\pA^*\,\rr_2}{1-\rr_2} < \goff < \frac{\pA^*(1-\pA^*)(1+\rr_2)}{\pA^*+\rr_2}.
\label{S-nu-window}
\end{equation}
The lower edge lies at $\goff$ of order $\rr_2$, outside the ordering, but both edges are exact in $\rr_2$ for a small cluster in the limit $\sres \to 0$ (below), so \eq{S-nu-window} holds there too.
The example has $\goff = 0.4$, inside the window $0.033 < \goff < 0.58$, and $\sres = 0.16\,\sres_{\max}$; \fig{window} shows these conditions.
There is also a lower limit on $\sres$: if the reservoir decays so slowly that it cannot keep up with the oscillation, its lag no longer damps it, while the offshoot's lag still antidamps it.
Within the ordering, $\omega/(\pA^*\sres) = \bigo{\epsr}$, so this does not arise; the low-pass factor \eq{S-lowpass} below describes it.

We checked each order stated in the main text's expansion along the family $\epsr = 0.2$, 0.1, 0.05, 0.025, 0.0125, with $\sresc = \bgselc = 1$, $\pA^* = 0.3$, and $\goff = 0.4$ fixed, in two ways.
The first check uses the eight-haplotype model with $\Wleth = 10^{14}$ (effectively lethal), with $\wD$ and $\wO$ chosen to give exactly these $\pA^*$ and $\goff$; it evaluates the remainders of \eq{split-dynamics} at the exact equilibrium and at three states away from it, with $\Pv - \hat\Pv$ and the relative deviations of $\Yv$, $\Zv$, and $\Rv$ between $-0.7$ and $1$, and with the fast variables (the two sinks and $D_C$) at their quasi-steady values.
The second check uses the exact equations for $\pA$, $D_C$, $\Rres$, $\ydrv$, and $\zoff$ with lethal sinks, derived symbolically from \eq{dynamics}; at a state with $\epsr = 0.1$ they agree with the eight-haplotype model with $\Wleth = 10^{14}$ to $5\e{-14}$.
Along a trajectory started at $\Pv = \hat\Pv + 0.5$, over one period of the oscillation (in which $\Pv$ ranges over about $\pm 0.5$ and $\Yv/\hat\Yv$ from 0.3 to 2.6), after the fast variables have settled onto the slow manifold, it gives the errors of the two eliminations \eq{S-offshoot-slaved} and \eq{S-reservoir-slaved} and the remainders of \eq{split-dynamics}, \eq{S-slow-dynamics}, and \eq{S-planar-full}.
At the equilibrium, it gives the entries of $\Jpd$, computed as the restriction of the exact Jacobian to the eigenspace of the slow pair, in the coordinates $(\delta\Pv, \delta\Yv)$ (the first check obtains the same entries from the eight-haplotype model), and the eigenvalues.
For each claim, Table~\ref{S-tab:asym-checks} gives the difference between the exact value and the stated terms, divided by the stated power of $\epsr$: a stated order is borne out if this stays bounded as $\epsr$ decreases, and every row does (most tend to a constant; those that tend to zero are smaller than stated).
The large constants of the reservoir's elimination and of the planar remainders come from powers of $1/\kres = 3.3$; the next terms of the formal expansion account for them [checked numerically].
The relative errors of the damping rate in \eq{S-damping-full} are 17\%, 1.8\%, 0.47\%, and 0.12\% at $\epsr = 0.2$, 0.1, 0.05, and 0.025.
For the certified example ($\Wleth = 10^4$), the constants differ from those of the lethal family at $\epsr = 0.1$ only by the $1/\Wleth$ corrections (largest for $\hat\Yv$, which depends on $\pA^*$ and $\goff$).

\begin{table}[ht]
\centering
\caption{\textbf{Numerically, every order stated in the main text's expansion holds along the family $\epsr \to 0$.}
Each row is (exact value $-$ stated terms)$/\epsr^k$, with $k$ the stated order, in the rescaled units of \eq{split-dynamics} (time $\ts$); a row that stays bounded as $\epsr$ decreases is consistent with the stated order.
Remainders and elimination errors: largest magnitude over the four states (first check) or over one period of a trajectory (second check) described in the text.
$\Jpd$: entries in the order (row, column) of \eq{S-jacobian-full}.
Parameters: $\sresc = \bgselc = 1$, $\pA^* = 0.3$, $\goff = 0.4$, lethal sinks [numerical].}
\label{S-tab:asym-checks}
\small
\begin{tabular}{lrrrrrr}
\toprule
quantity & $k$ & $\epsr = 0.2$ & 0.1 & 0.05 & 0.025 & 0.0125 \\
\midrule
\eq{split-dynamics}, remainder for $\Pv$ (4 states) & 4 & 3.52 & 2.54 & 2.18 & 2.03 & 1.96 \\
\quad for $\Yv$ & 4 & 1.31 & 0.795 & 0.953 & 1.02 & 1.05 \\
\quad for $\Zv$ & 4 & 1.6 & 1.37 & 1.24 & 1.18 & 1.15 \\
\quad for $\Rv$ & 3 & 1.42 & 1.37 & 1.48 & 1.57 & 1.61 \\
\eq{split-dynamics}, for $\Pv$, $\Yv$, $\Zv$ (trajectory) & 4 & 2.7 & 3.07 & 2.85 & 2.73 & 2.79 \\
\quad for $\Rv$ (trajectory) & 3 & 2.27 & 2.66 & 2.55 & 2.46 & 2.41 \\
error of \eq{S-offshoot-slaved} & 4 & 3.93 & 2.34 & 1.91 & 1.78 & 1.73 \\
\eq{S-slow-dynamics}, for $\Pv$ and $\Yv$ & 4 & 1.68 & 1.54 & 2.36 & 2.68 & 2.79 \\
\quad for $\Rv$ & 3 & 2.27 & 2.66 & 2.55 & 2.46 & 2.41 \\
error of \eq{S-reservoir-slaved} & 3 & 190 & 233 & 223 & 215 & 210 \\
\eq{S-planar-full}, remainder for $\Pv$ & 4 & 41.2 & 47.8 & 45.1 & 43.5 & 42.5 \\
\quad for $\Yv$ & 4 & 20.2 & 25.1 & 22.3 & 20.7 & 19.8 \\
$\Jpd_{11}$ & 4 & 8.22 & 4.54 & 4.44 & 4.54 & 4.61 \\
$\Jpd_{12}$ & 4 & 2.33 & 0.878 & 0.349 & 0.151 & 0.0695 \\
$\Jpd_{21}$ & 4 & 37.9 & 19.3 & 14.8 & 13.2 & 12.5 \\
$\Jpd_{22}$ & 4 & $-3.42$ & $-1.07$ & $-0.579$ & $-0.386$ & $-0.296$ \\
$\hat\Yv$ & 4 & $-4.69$ & $-0.399$ & $-0.0659$ & $-0.0137$ & $-0.00315$ \\
$\hat\Rv$ & 3 & 1.36 & 3.7 & 3.45 & 3.28 & 3.19 \\
$\hat\Pv$ & 4 & 0.0107 & $-0.575$ & $-0.776$ & $-0.85$ & $-0.882$ \\
damping rate $\epsr^{-4}\gamma$ & 4 & $-2.4$ & $-1.74$ & $-1.93$ & $-2.08$ & $-2.15$ \\
frequency squared $\epsr^{-8}\omega^2$ & 4 & $-4.87$ & $-4.42$ & $-4.17$ & $-4.03$ & $-3.94$ \\
reservoir eigenvalue $+\kres/\epsr$ & 2 & 2.4 & 2.44 & 2.42 & 2.41 & 2.4 \\
offshoot eigenvalue $+\goff/\epsr^3$ & 1 & $-0.096$ & $-0.0172$ & $-0.00361$ & $-0.000826$ & $-0.000197$ \\
\bottomrule
\end{tabular}
\end{table}

For larger clusters the reservoir no longer relaxes faster than the oscillation, so it cannot be eliminated as in the main text; the analysis below uses instead the Jacobian of the three slow equations \eq{S-slow-dynamics}, in the original variables $(\delta\pA, \delta\ydrv, \delta\Rres)$ and time $t$:
\begin{equation}
\Jt = \begin{pmatrix}
\Xoff + \bigo{\epsr^8} & \Hdrv + \bigo{\epsr^4} & -\pA^*(1-\pA^*)\sres + \bigo{\epsr^6} \\
-\hat\ydrv + \bigo{\epsr^{12}} & \bigo{\epsr^8} & \Kregen\hat\ydrv + \bigo{\epsr^{10}} \\
\bigo{\epsr^9} & \rr_2 + \bigo{\epsr^4} & -\pA^*\sres + \bigo{\epsr^6}
\end{pmatrix},
\label{S-jacobian-t}
\end{equation}
with $\Xoff = \epsr^7\xoff\hat\Yv = (1+\rr_2)(2+\rr_2)\pA^*(1-\pA^*)\hat\ydrv/(\rr_2\goff^2)$ and $\Kregen = \rr_2\greg = \rr_2(1-\pA^*)(1 + \pA^*/\goff)$.
Below, we drop its $\bigo{\cdot}$ terms, which, in the ordering of the main text, changes the damping rate at relative order $\epsr^2$ (the entry $-\sres\hat\Rres$ in the corner, for instance, changes it by $-0.15\%$ in the example).
For the example, with $\bgsel = 10^{-8}$ or $10^{-7}$, the slow eigenvalues of the truncated matrix differ from those of the linearized four equations by at most 0.3\% in the damping rate and 0.02\% in the frequency [checked numerically].

The ordering of the main text, $\bgsel = \epsr^8$, makes the oscillation slower than the reservoir's decay by a factor $\epsr$, so that the reservoir's lag behind the oscillation changes the damping only at relative order $\epsr^2$.
A ten times larger cluster, as for the member of the family with $\bgsel = 10^{-7}$, is better described by $\bgsel \sim \epsr^6$ ($\sres = \rr_2^3$ and $\bgsel = \rr_2^6/10$), and every rate and frequency is then a factor of order one times a power of $\rr_2$.
The offshoot relaxes at rate $\rr_2\goff = 0.04$, of order $\rr_2$, so it follows the driver.
The reservoir decays (at rate $\approx \pA\sres = 3\e{-4}$) and the pivot oscillates (at angular frequency $\omega = 1.5\e{-4}$) on a much slower time scale, of order $\rr_2^{-3}$, and the oscillation is damped more slowly still, at rate $7.7\e{-6}$, of order $\rr_2^4$.
So the slow variables are $\pA$, $\ydrv$, and $\Rres$; the reservoir frequency $\Rres = 3.9\e{-5}$ is of order $\rr_2^4$, and $\ydrv$ and $\zoff$ ($\approx 10^{-7}$) are of order $\rr_2^6$.
(The example of the main text, with $\bgsel = 10^{-8}$, has a ten times smaller cluster and an oscillation $\sqrt{10}$ times slower.)

Dropping a term $-\Xoff\Kregen\rr_2\hat\ydrv$, which is smaller than the others, the characteristic polynomial of \eq{S-jacobian-t} (without its $\bigo{\cdot}$ terms) can be arranged as
\begin{equation}
(\mu + \pA\sres)\left(\mu^2 + \omega_0^2\right) = \rr_2\hat\ydrv\left[\pA(1-\pA)\sres + \Kregen\mu\right] + \Xoff\mu\left(\mu + \pA\sres\right), \qquad \omega_0^2 = \hat\ydrv\Hdrv.
\label{S-cubic-arranged}
\end{equation}
On the left, the reservoir follows the driver but does not act back on the pivot; the right side contains the three weaker processes: the reservoir's push on the pivot, recycling, and the offshoot.
By the orders above, $\mu$, $\pA\sres$, and $\omega_0$ are all of order $\rr_2^3$, so the left side is of order $\rr_2^9$, while the reservoir's term on the right is of order $\rr_2^{10}$, and recycling ($\Kregen \sim \rr_2$) and the offshoot ($\Xoff \sim \rr_2^5$) are of order $\rr_2^{11}$.
To leading order in $\rr_2$, the right side vanishes, and the roots are $\mu = -\pA\sres$, the reservoir relaxing on its own, and $\mu = \pm i\omega_0$: the neutral pivot--driver oscillation of the main text.
Whether the oscillation decays is decided by the right side: first by the reservoir, then by recycling and the offshoot.

Measuring time in units of $1/\sres$ and scaling each of the four variables of \eq{split-dynamics} by its order in this ordering ($\pA - \pA^* \sim \sres$, $\ydrv, \zoff \sim \sres^2$, $\Rres \sim \rr_2\sres$, and $\bgsel \sim \sres^2$) leaves every coefficient of order one except three explicit small numbers: $\rr_2$, the reservoir's push; $\rr_2^2$, recycling; and $\sres/\rr_2$, the offshoot's lag (\eq{S-rescaled} below).
With $\sres = \rr_2^3$, as in the example, the reservoir's damping is of order $\rr_2$ relative to $\omega$, and recycling and the offshoot are both of order $\rr_2^2$.
To leading order in $\sres/\rr_2$, the offshoot follows the driver, and the three remaining equations give the equilibrium \eq{equilibrium-example} and the cubic \eq{S-cubic-arranged} without $\Xoff$; its Routh--Hurwitz conditions, $\hy > 0$ and $1 - \rr_2(1 + \pA/\goff) > 0$ (the two sides of \eq{S-nu-window}), are exact in $\rr_2$ and hold for any cluster size.
To leading order in $\rr_2$, the reservoir drops out of the pivot and driver equations, which form the Lotka--Volterra system of the main text, with the neutral cycle $\mu = \pm i\omega_0$ of \eq{S-cubic-arranged}.
The corrections of relative order $\rr_2$ (the reservoir) and $\rr_2^2$ (recycling), and the first correction in $\sres/\rr_2$ (the offshoot), then give \eq{S-damping-lowpass} and \eq{S-hopf-example} [derived; checked symbolically and numerically].
(A strict expansion to first order in $\rr_2$ would evaluate $\lowpass$ at $\omega_0$ rather than $\omega$, which is equally correct at that order but less accurate for $\bgsel = 10^{-7}$, where $\omega_0$ is 14\% above $\omega$.)
The remaining difference between \eq{S-damping-lowpass} and the exact eigenvalues of \eq{S-jacobian-t} (without its $\bigo{\cdot}$ terms) is of relative order $\gamma/\omega$ ($-5\%$ for $\bgsel = 10^{-7}$, where $\gamma/\omega = 0.05$).

In the ordering of the main text, the oscillation is slow compared with the reservoir's decay, $\omega/(\pA\sres) = \bigo{\epsr}$.
For larger clusters this fails.
Writing the slow pair of roots as $\mu = -\gamma \pm i\omega$, with $\gamma \ll \omega$, dividing \eq{S-cubic-arranged} by $\mu + \pA\sres$, and evaluating the small right side at $\mu = i\omega$ gives
\begin{equation}
\omega_0^2 - \omega^2 - 2i\gamma\omega \approx \frac{\rr_2\hat\ydrv\,\pA(1-\pA)\sres}{\pA\sres + i\omega} + \frac{\rr_2\hat\ydrv\,\Kregen\, i\omega}{\pA\sres + i\omega} + i\omega\Xoff,
\label{S-slow-pair-example}
\end{equation}
whose real and imaginary parts give $\omega$ and $\gamma$.
The first term, the reservoir's, is the response of a quantity that relaxes at rate $\pA\sres$ to a target that oscillates with frequency $\omega$, as in a low-pass filter.
Multiplying its numerator and denominator by $\pA\sres - i\omega$, its real part is $\rr_2\hat\ydrv(1-\pA)\lowpass$ and its imaginary part is $-\omega\hat\Rres(1-\pA)\lowpass$, where $\hat\Rres = \rr_2\hat\ydrv/(\pA\sres)$ and
\begin{equation}
\lowpass = \frac{1}{1 + (\omega/\pA\sres)^2}
\label{S-lowpass}
\end{equation}
is the low-pass factor.
So the reservoir damps the oscillation at the rate $\tfrac12\hat\Rres(1-\pA)\lowpass$, reduced by $\lowpass$ when the reservoir cannot keep up with the oscillation, and its in-phase part weakens the loop and lowers the frequency, to
\begin{equation}
\omega^2 \approx \hat\ydrv\left[\Hdrv - \lowpass(1-\pA)\rr_2\right].
\label{S-omega-lowpass}
\end{equation}
(Since $\omega$ and $\lowpass$ depend on each other, we solve for the two together; for a small cluster, $\lowpass \approx 1$ and $\omega^2 \approx \hat\ydrv\hy = \pA(1-\pA)\bgsel$, as in the main text.)
Recycling's term has the imaginary part $\omega\hat\Rres\Kregen\lowpass$, which reduces the damping by the same fraction $\Kregen/(1-\pA) = \rr_2(1 + \pA/\goff)$ as in the main text (its real part changes $\omega^2$ only by a relative amount of order $\rr_2^2$).
The offshoot relaxes fast enough to keep up with the oscillation, so its term, $\Xoff/2$, is not reduced by $\lowpass$.
Collecting the three contributions,
\begin{equation}
\gamma \approx \tfrac12\hat\Rres(1-\pA)\left[1 - \rr_2\left(1 + \frac{\pA}{\goff}\right)\right]\left(\lowpass - \frac{\sres}{\sres_{\max}}\right),
\label{S-damping-lowpass}
\end{equation}
which reduces to \eq{S-damping-full} for $\lowpass = 1$.
For $\bgsel = 10^{-7}$, $\omega = 0.50\,\pA\sres$ and $\lowpass = 0.80$; for the example of the main text ($\bgsel = 10^{-8}$), $\omega = 0.15\,\pA\sres$ and $\lowpass = 0.977$.

Table~\ref{S-tab:predictions-lowpass} compares these formulas with the exact equilibrium and eigenvalues for the example and for the same fitnesses with $\bgsel$ ten times larger.
The equilibrium and the frequency of the oscillation are predicted to within 1\%.
The damping rate and the decay rate of the reservoir are predicted to within 7\% for $\bgsel = 10^{-7}$ and within 1\% for the example; the errors grow with the cluster, as the frequency of the oscillation approaches the reservoir's decay rate.
For $\bgsel = 10^{-7}$ the low-pass factor matters: without it, \eq{S-damping-full} would overestimate the damping rate by 25\%, while for the example it overestimates it by 2.4\%.
Started from a perturbed state, the full model returns to the equilibrium along the predicted damped oscillation, with the reservoir lagging behind the driver and the offshoot (\fig{damped-loop}A,B).

\begin{table}[t]
\centering
\caption{\textbf{With the reservoir's low-pass factor, the formulas also predict a ten times larger cluster.}
Predictions from \eq{equilibrium-example}, \eq{S-omega-lowpass}, and \eq{S-damping-lowpass}, with $\pA^* = 0.3$ and $\goff = 0.4$, and exact values from the full model, for the fitnesses of Table~\ref{tab:example} with two values of $\bgsel$.
The predicted decay rate of the reservoir is $\pA\sres$; the exact one is the corresponding real eigenvalue of the Jacobian.}
\label{S-tab:predictions-lowpass}
\small
\begin{tabular}{lrrrr}
\toprule
& \multicolumn{2}{c}{$\bgsel = 10^{-7}$} & \multicolumn{2}{c}{$\bgsel = 10^{-8}$ (Table~\ref{tab:example})} \\
quantity & predicted & exact & predicted & exact \\
\midrule
driver frequency $\hat\ydrv$ & $1.183\e{-7}$ & $1.178\e{-7}$ & $1.183\e{-8}$ & $1.178\e{-8}$ \\
cluster frequency $\fU$ & $3.96\e{-5}$ & $3.95\e{-5}$ & $3.96\e{-6}$ & $3.95\e{-6}$ \\
frequency of the oscillation $\omega$ & $1.506\e{-4}$ & $1.495\e{-4}$ & $4.603\e{-5}$ & $4.599\e{-5}$ \\
damping rate $\gamma$ & $7.30\e{-6}$ & $7.68\e{-6}$ & $9.33\e{-7}$ & $9.37\e{-7}$ \\
damping rate without $\lowpass$ & $9.59\e{-6}$ & & $9.59\e{-7}$ & \\
reservoir decay rate & $3.00\e{-4}$ & $2.81\e{-4}$ & $3.00\e{-4}$ & $2.98\e{-4}$ \\
\bottomrule
\end{tabular}
\end{table}

\begin{figure}[t]
\centering
\includegraphics[width=\textwidth]{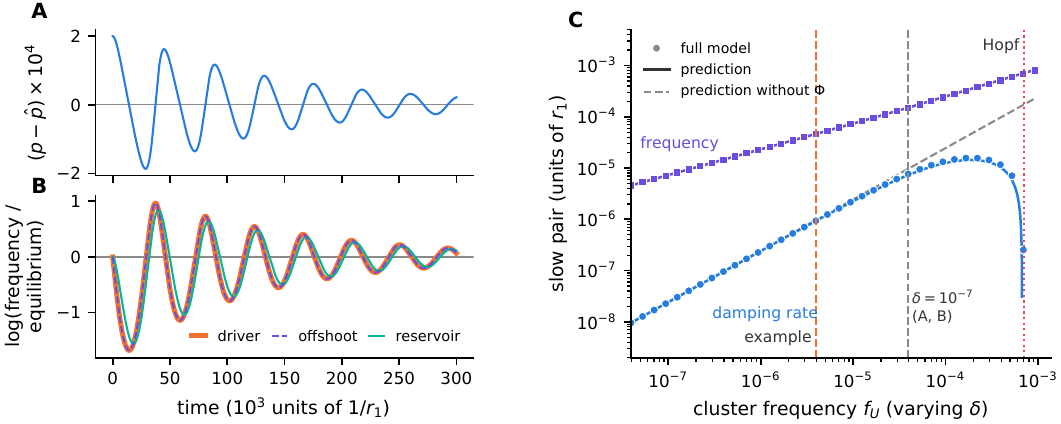}
\caption{\textbf{Perturbations decay as an oscillation damped by the reservoir's lag, and the damping fails, as predicted, when the cluster grows too large for the reservoir to keep up.}
(A) Pivot frequency and (B) the frequencies of the three parts of the cluster, relative to their equilibrium values, after the frequency of $A$ on the background is raised by $2\e{-4}$ (moving frequency from $aBC$ to $ABC$), for the member of the family with $\bgsel = 10^{-7}$, whose cluster is ten times larger than that of the example of Table~\ref{tab:example}.
The driver and the offshoot move together; the reservoir lags behind them.
Full model \eq{dynamics}, integrated in log-frequency coordinates (Radau, relative tolerance $10^{-10}$).
(C) The slow eigenvalues as the cluster is enlarged by increasing $\bgsel$ at fixed cluster fitnesses: frequency (squares) and damping rate (circles) of the slow oscillation in the full model, and the predictions with the reservoir's lag (solid lines; \eq{S-damping-lowpass} and \eq{S-omega-lowpass}).
The dashed gray line is the damping rate without the low-pass factor ($\lowpass = 1$), i.e., \eq{S-damping-full}, which is accurate only for small clusters.
The vertical lines mark the example of the main text ($\bgsel = 10^{-8}$; orange dashed), the member shown in A and B ($\bgsel = 10^{-7}$; gray dashed), and the exact Hopf bifurcation (dotted); beyond it the damping rate is negative and is not shown.}
\label{S-fig:damped-loop}
\end{figure}

The reservoir's decay rate $\pA\sres$ does not depend on the size of the cluster, but the frequency of the oscillation grows with it.
So as the cluster grows, $\lowpass$ falls, and the reservoir's damping weakens, while the offshoot's antidamping does not.
By \eq{S-damping-lowpass}, the damping vanishes when $\lowpass$ has fallen to $\sres/\sres_{\max}$, at a Hopf bifurcation.
Using $\Rres = \rr_2\ydrv/(\pA\sres)$ and \eq{S-omega-lowpass}, this happens at the cluster frequency
\begin{equation}
\hat\freq_{\clset}^{\rm Hopf} \approx \frac{\pA\,\rr_2\,(\sres_{\max} - \sres)}{\Hdrv - (1-\pA)\rr_2\,\sres/\sres_{\max}}.
\label{S-hopf-example}
\end{equation}
For $\sres \ll \sres_{\max}$, this largest stable cluster, $\pA\rr_2\sres_{\max}/\Hdrv$, does not depend on $\sres$: it is set by the offshoot's antidamping, and since $\sres_{\max}$ is of order $\rr_2^2$, it is of order $\rr_2^3$.
For the fitnesses of Table~\ref{tab:example}, the exact Hopf bifurcation is at $\bgsel = 1.79\e{-6}$, where the cluster frequency is $7.0\e{-4}$, against $6.8\e{-4}$ from \eq{S-hopf-example} and $\bgsel = 1.72\e{-6}$ from \eq{S-damping-lowpass} (\fig{damped-loop}C) [numerical].
This Hopf bifurcation is subcritical (numerically; below), so it does not give a stable cycle; the limit cycle of the main text comes from a different family (Section~\ref{S-si:cycle}).

The Hopf bifurcations of this family that we examined are subcritical, as averaging over the Lotka--Volterra orbits shows.
Through first order in $\epsr$, the planar system \eq{S-planar-full} conserves $V = \Pv^2/2 + \hy\Yv - \pA^*(1-\pA^*)\bgselc\ln\Yv$, so its other terms change $V$ slowly, and averaging $dV/d\ts$ over a Lotka--Volterra orbit gives whether that orbit grows or decays.
The terms odd in $\Pv$ average to zero, because the orbits are symmetric under $\Pv \to -\Pv$ (with time reversed), and on an orbit $\oint(\hy\Yv - c)\Yv\,d\ts = \oint\Pv^2\Yv\,d\ts$, with $c = \pA^*(1-\pA^*)\bgselc$.
So through order $\epsr^3$, every orbit of any amplitude changes at the average rate
\begin{equation}
\left\langle \frac{dV}{d\ts} \right\rangle = -\frac{\epsr^2}{\kres}\left[(1-\pA^*) - \epsr\greg - \epsr\kres\xoff\right]\left\langle \Pv^2\Yv \right\rangle,
\label{S-lv-average}
\end{equation}
with the bracket of the damping rate \eq{S-damping-full} [derived; checked symbolically].
So within the ordering of the main text every orbit with $\Pv$ and $\Yv$ of order one is damped, not only small ones; and where the bracket changes sign, \eq{S-lv-average} does not depend on the amplitude, so it cannot tell whether a cycle appears.
That is decided by higher orders, at the edges of the ordering.
At the offshoot's edge, with $\sres = \sresc\epsr^2$ and $\bgsel = \bgselc\epsr^6$ (so that the reservoir's and the offshoot's lags are both of order $\epsr^2$ relative to the oscillation, and the reservoir still keeps up), we reduced the model to its planar system through order $\epsr^4$ and averaged it in the same way.
Through order $\epsr^3$ the averaged terms are again all proportional to $\langle\Pv^2\Yv\rangle$; at order $\epsr^4$, the orbits on which $\langle dV/d\ts\rangle = 0$ lie on the stable side of the threshold, at a distance that grows with their amplitude, so these are unstable cycles around a stable equilibrium, and the Hopf bifurcation is subcritical.
The exact model confirms this: for $\rr_2 = 0.1$, $\pA^* = 0.3$, $\goff = 0.4$, and $\bgsel = 10^{-6}$, the Hopf bifurcation is at $\sres = 6.013\e{-3}$ (averaging: $5.99\e{-3}$); 1.2\% below it, oscillations with amplitude $\pA - \hat\pA$ up to $3\e{-4}$ decay, while those of $5\e{-4}$ or more grow (averaging: unstable cycle at $5\e{-4}$); and 2\% above it, a small oscillation grows over about 200 periods until the cluster frequency falls by more than 100 orders of magnitude, i.e., the cluster is lost [numerical].
The Hopf bifurcations reached by enlarging the cluster (above) and at the recycling edge of the window ($\goff \to \pA^*\rr_2/(1-\rr_2)$) are subcritical too: just below them, larger oscillations decay more slowly than small ones, and just above, they grow faster [numerical].

\fig{window} shows the stable region in the plane of $\rr_2$ and $\goff$ for three values of $\sres$, together with the leading-order window \eq{S-nu-window} and its first correction in $\sres$.
\begin{figure}[t]
\centering
\includegraphics[width=\textwidth]{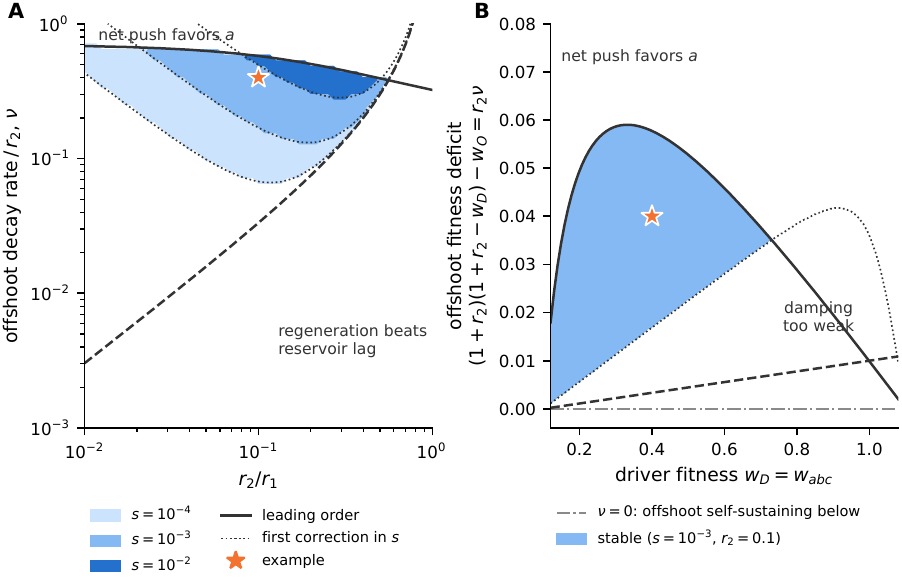}
\caption{\textbf{Stability is a window in the offshoot's decay rate, which a smaller reservoir cost fills more of.}
(A) Regions where the small-cluster equilibrium is stable (shading; $\hy > 0$ and $\Ty < 0$, computed from the full linearization) as a function of $\rr_2$ and of the offshoot's decay rate in units of $\rr_2$, $\goff$, for three values of the reservoir's fitness cost $\sres$, at the example's threshold $\pA^* = 0.3$.
Lines show the leading-order window \eq{S-nu-window} (solid: upper bound, where the net push vanishes; dashed: lower bound, where recycling balances the reservoir's lagged push) and the lower bound with its first correction in $\sres$, where the offshoot's antidamping cancels the damping of a small cluster (dotted; $\sres \approx \sres_{\max}$ of \eq{S-smax}).
Smaller $\sres$ fills more of the window.
(B) The same window in terms of the fitnesses, for $\rr_2 = 0.1$ and $\sres = 10^{-3}$.
The vertical axis is how far the offshoot's fitness $\wO$ lies below the value at which the offshoot would sustain itself, which by \eqs{pstar-example}{nu-def} is $\rr_2\goff$; lines as in A.
The star is the example of Table~\ref{tab:example}.}
\label{S-fig:window}
\end{figure}

In the family of the main text, a symbolic calculation of the exact small-cluster quantities gives $\Ty = T_{-1}/\sres + T_0 + \bigo{\sres}$, with
\begin{equation*}
T_{-1} = -\frac{\rr_2(1-\pA)\left[1 - \rr_2(1 + \pA/\goff)\right]}{\pA},
\end{equation*}
so that $\hat\ydrv T_{-1}/(2\sres)$ is the part of \eq{S-damping-full} without the offshoot term.
The next term, $T_0$, is positive and dominated by $\pA(1-\pA)(1+\rr_2)(2+\rr_2)/(\goff^2\rr_2)$, from the lagged, $\pA$-dependent decay of the offshoot, and $\sres < -T_{-1}/T_0$ is approximately the condition $\sres < \sres_{\max}$ of \eq{S-smax}.
The curves $T_{-1} + \sres T_0 = 0$ trace the edges of the exactly computed stable regions in \fig{window} closely [derived; checked numerically].

With lethal $Abc$ and $aBc$, the general quantities of Section~\ref{S-si:theory} reduce to those of the main text: $\grow' = -1$; $\Pdrv = -\pA(1+\rr_2)$ ($Abc$ acts as a sink of $A$); $\Zoff = \pA/\goff$ and $\Poff = \pA(1-\pA)(1+\rr_2)/\goff$ ($aBc$ acts as a sink of $a$), so that $\Hdrv$ is \eq{S-export-H}; only $abC$ recycles $c$ into a viable driver, giving $\Kregen = \rr_2(1-\pA)(1 + \pA/\goff)$; and $\eres \approx -\pA\sres$, $\Delta_R = -\sres$, so that $\gres = \pA$ and the reservoir's push per unit driver is $-(1-\pA)\rr_2$.
Then \eq{S-two-groups} gives the window \eq{S-nu-window}.
The first correction in $\sres$ to the lower edge of the window, the dotted lines of \fig{window}, comes from the next term in the expansion of $\Ty$ in powers of $\sres$ (below).

The example has $\fit_{Abc} = \fit_{aBc} = -\Wleth$ with $\Wleth = 10^4$ rather than $-\infty$, so that all eight haplotypes are present.
A sink occasionally recombines back before it dies, which raises the threshold by $\pA^*(1-\pA^*)/\Wleth$ and lowers the offshoot's decay rate $\rr_2\goff$ by $\pA^*(1-\pA^*)(1+\rr_2)^2/\Wleth$, and the other small-cluster quantities change by relative amounts of order $1/\Wleth$ (\eq{S-finiteW} below) [derived symbolically].
So we need $\Wleth \gg 1 - \pA^*$, so that $Abc$ is a sink for drivers rather than a second, viable driver, and $\Wleth \gg \pA(1-\pA)(1+\rr_2)^2/(\rr_2\goff)$ (about 6 in the example), so that $\goff$ is set by $\wO$ rather than by $\Wleth$.
For the example, the exact values are $\pA^* = 0.300021$ and $\goff = 0.3995$, and using them instead of $0.3$ and $0.4$ changes the predictions of Tables~\ref{tab:predictions} and \ref{S-tab:predictions-lowpass} by less than 0.5\%.
(Only the small shift $\hat\pA - \pA^* = \Kregen\hat\Rres = 4.8\e{-7}$ needs the exact threshold, since it is smaller than the shift of $\pA^*$ itself.)

With $\fit_{Abc} = \fit_{aBc} = -\Wleth$, the driver and offshoot fitnesses that give a prescribed exact threshold $\pA^*$ and exact offshoot decay rate $\rr_2\goff$ (minus the leading eigenvalue of $B_{\rm off}$ at $\pA^*$) are
\begin{equation}
\wD = \rr_2 + \frac{\pA^*(\Wleth + \rr_2)}{\Wleth + \rr_2 + 1 - \pA^*}, \qquad \wO = (1 + \rr_2)(1 - \pA^*) - \rr_2\goff - \frac{(1+\rr_2)^2\pA^*(1-\pA^*)}{\Wleth + (1+\rr_2)\pA^* - \rr_2\goff},
\label{S-exact-param}
\end{equation}
which reduce to \eqs{pstar-example}{nu-def} as $\Wleth \to \infty$.
In this parametrization, we expanded every small-cluster quantity to first order in $1/\Wleth$ (symbolically) [derived; checked numerically]:
\begin{align}
\grow' &= -1 + \frac{1 - 2\pA}{\Wleth}, \qquad \Pdrv = -\pA(1+\rr_2)\left(1 - \frac{1}{\Wleth}\right), \nn\\
\Poff &= \frac{\pA(1-\pA)(1+\rr_2)}{\goff}\left(1 + \frac{(1+\rr_2)(1-2\pA) - \rr_2\goff}{\Wleth}\right), \nn\\
\hy &= \frac{\pA(1-\pA)(1+\rr_2) - \goff(\pA+\rr_2)}{\goff} + \frac{\pA(1+\rr_2)\left[\goff\left(1 - (1-\pA)\rr_2\right) + (1+\rr_2)(1-\pA)(1-2\pA)\right]}{\goff\,\Wleth},
\label{S-finiteW}
\end{align}
the reservoir's push is unchanged, and $T_{-1}$ and $T_0$ change by similar relative amounts.
The edges of the window \eq{S-nu-window} move by
\begin{equation}
\frac{\delta\goff_{\rm lower}}{\goff_{\rm lower}} = \frac{3 - 2\pA - (1-\pA)\rr_2^2}{(1-\rr_2)\,\Wleth}, \qquad \frac{\delta\goff_{\rm upper}}{\goff_{\rm upper}} = \frac{(1+\rr_2)\left[2\pA(1-\pA) + \rr_2(1 - 3\pA + \pA^2)\right]}{(\pA + \rr_2)\,\Wleth},
\end{equation}
i.e., by at most about $4/\Wleth$ and $2/\Wleth$ for $\rr_2 \le 0.3$.
By contrast, at fixed fitnesses the threshold and the offshoot's decay rate themselves depend on $\Wleth$: expanding \eq{S-exact-param},
\begin{equation*}
\pA^* = \wD - \rr_2 + \frac{\pA^*(1-\pA^*)}{\Wleth} + \bigo{\Wleth^{-2}}, \qquad \rr_2\goff = (1-\pA^*)(1+\rr_2) - \wO - \frac{\pA^*(1-\pA^*)(1+\rr_2)^2}{\Wleth} + \bigo{\Wleth^{-2}}.
\end{equation*}
The second shifts $\goff$ by a relative amount $\pA(1-\pA)(1+\rr_2)^2/(\rr_2\goff\Wleth)$, whose coefficient is about $(1-\pA)/\rr_2^2$ near the lower edge of the window (98 for $\pA = 0.3$ and $\rr_2 = 0.1$); this condition on $\Wleth$ binds whenever $\rr_2$ is small, while for $\rr_2$ of order one all the conditions are of the form $\Wleth \gg 1$.

In the family of the main text, measure time in units of $1/\sres$ and scale each variable by its order when $\bgsel$ is of order $\sres^2$: $t' = \sres t$, $\tilde p = (\pA - \pA^*)/\sres$, $\tilde\ydrv = \ydrv/\sres^2$, $\tilde\zoff = \zoff/\sres^2$, $\tilde\Rres = \Rres/(\rr_2\sres)$, and $\bgres = \bgsel/\sres^2$.
With $\wO$ fixed, the offshoot's decay rate depends on the pivot frequency as $\rr_2\goff(\pA) = \rr_2\goff - (1+\rr_2)(\pA - \pA^*)$.
Then the four equations \eq{split-dynamics}, written in the original variables, become
\begin{align}
\frac{d\tilde p}{dt'} &= -\pA(1-\pA)\left(\bgres + \rr_2\tilde\Rres\right) + (1+\rr_2)\left[(1-\pA)\tilde\zoff - \pA\tilde\ydrv\right], \nn\\
\frac{d\tilde\ydrv}{dt'} &= -\tilde p\,\tilde\ydrv + \rr_2^2(1-\pA)\tilde\Rres\left(\tilde\ydrv + \tilde\zoff\right), \nn\\
\frac{\sres}{\rr_2}\frac{d\tilde\zoff}{dt'} &= \pA\tilde\ydrv - \goff\tilde\zoff + (1+\rr_2)\frac{\sres}{\rr_2}\,\tilde p\,\tilde\zoff, \nn\\
\frac{d\tilde\Rres}{dt'} &= \tilde\ydrv - \pA\tilde\Rres.
\label{S-rescaled}
\end{align}
with $\pA = \pA^*$ in the coefficients, up to corrections of relative order $\sres$.
Every coefficient is of order one except three explicit small numbers: $\rr_2$, the reservoir's push; $\rr_2^2$, recycling; and $\sres/\rr_2$, the offshoot's lag.
The other corrections of order $\sres$ (the curvature of $\pA(1-\pA)$, the mean fitness, the linkage disequilibrium on $C$ chromosomes) have coefficients of order one, and the corrections in $1/\Wleth$ are a separate expansion.
These three small numbers can be tied to a single small parameter $\epsr$ in more than one way.
With $\rr_2$ fixed and $\epsr = \sres$, the cubic \eq{S-cubic-arranged} is exact in $\rr_2$, but the first correction has a large coefficient, because the offshoot's correction is of order $\sres/\rr_2^3$ relative to the damping.
With $\rr_2 \propto \epsr^a$ and $\sres \propto \epsr^b$, the reservoir's damping, recycling and the offshoot are of order $\epsr^a$, $\epsr^{2a}$ and $\epsr^{b-a}$ relative to the oscillation frequency, so the offshoot is slaved only if $b > a$ and the reservoir dominates it only if $b > 2a$ (at $b = 2a$ the offshoot enters at the same order as the damping, and the condition $\sres < \sres_{\max}$ becomes a leading-order one); $b = 3a$ puts recycling and the offshoot at the same order, and $a = 1$, $b = 3$ (with $\bgsel \propto \epsr^6$), which the member with $\bgsel = 10^{-7}$ satisfies, is the simplest such choice; the main text takes the smaller $\bgsel = \epsr^8$, i.e., $\bgres = \epsr^2$, for which $1 - \lowpass = \bigo{\epsr^2}$.
The lower edge of the window \eq{S-nu-window}, where recycling matters at leading order, lies at $\goff$ of order $\rr_2$, outside this hierarchy; there the offshoot's decay rate is of order $\rr_2^2$, and the conditions on $\sres$ and on the sinks become correspondingly stricter, which is why we keep the formulas exact in $\rr_2$.
This hierarchy differs from that of the tight-linkage limit of Section~\ref{S-si:theory}, in which the driver's fitnesses, and with them all the slow rates, are proportional to $\rr_2$; in the family of the main text the driver is selected at rates of order one ($\grow' = -1$), and the slow rates are proportional to $\sres \ll \rr_2^2$.

\section{Small clusters with general fitnesses}
\label{S-si:theory}

In this section we show that, for general fitnesses with the roles of the main text's simple example, two numbers decide the stability of a small cluster.
Here the fitnesses and $\rr_2$ are given, and we derive the equilibrium and its stability from them, to leading order in the cluster frequency (Section~\ref{S-si:family} specializes the results to the family of the main text).
We label results as derived (algebra, checked numerically against the full model) or numerical.

Let $\pA$ be the frequency of $A$ and suppose that only $ABC$ and $aBC$ are present, with $\bgsel = \fit_{aBC} - \fit_{ABC} \to 0$, so that the pivot is neutral on this line.
Write the cluster frequencies in pivot pairs, ordered $(a\cdot, A\cdot)$: driver $(\freq_{abc}, \freq_{Abc})$, reservoir $(\freq_{abC}, \freq_{AbC})$, offshoot $(\freq_{aBc}, \freq_{ABc})$.
For a fixed $\pA$, the pivot-recombination terms for cluster haplotypes are exactly linear.
Linearizing the rest about the background line gives a block lower-triangular matrix
\begin{equation}
M_{\rm cl} = \begin{pmatrix} B_{\rm drv} & 0 & 0 \\ \rr_2 I & B_{\rm res} & 0 \\ \rr_2\Pi & 0 & B_{\rm off}\end{pmatrix},
\end{equation}
with $\mathcal K(\pA) = \begin{pmatrix} -\pA & 1-\pA \\ \pA & -(1-\pA)\end{pmatrix}$, $\Pi = \begin{pmatrix} 1-\pA & 1-\pA \\ \pA & \pA\end{pmatrix}$, and
\begin{align}
B_{\rm res} &= \mathrm{diag}(\fit_{abC}, \fit_{AbC}) + \rr_1 \mathcal K, \nn\\
B_{\rm drv} &= \mathrm{diag}(\fit_{abc} - \rr_2, \fit_{Abc} - \rr_2) + \rr_1 \mathcal K, \nn\\
B_{\rm off} &= \mathrm{diag}(\fit_{aBc}, \fit_{ABc}) + (\rr_1 + \rr_2)\mathcal K.
\end{align}
The driver block decides whether the cluster can grow; the reservoir and offshoot are fed from it by crossovers between $B$ and $C$ (rate $\rr_2$).
Write $\udrv = \fit_{abc} - \rr_2$ and $\vdrv = \fit_{Abc} - \rr_2$ for the net growth rates of the two driver haplotypes in the absence of pivot recombination.
A rare cluster then grows at the rate of a two-type branching process in which lineages switch from $a$ to $A$ at rate $\rr_1 \pA$ and back at rate $\rr_1 (1-\pA)$, the leading eigenvalue of $B_{\rm drv}$:
\begin{equation}
\grow(\pA) = \tfrac12\left(\trdrv + \sqrt{[\udrv - \vdrv + \rr_1(1-2\pA)]^2 + 4\rr_1^2\pA(1-\pA)}\right), \qquad \trdrv = \udrv + \vdrv - \rr_1.
\label{S-lambda}
\end{equation}
This crosses zero at the threshold
\begin{equation}
\pA^* = \frac{\udrv(\rr_1 - \vdrv)}{\rr_1(\udrv - \vdrv)}, \qquad \text{with slope} \qquad \grow'(\pA^*) = \frac{\rr_1(\udrv - \vdrv)}{\trdrv}.
\label{S-pstar}
\end{equation}
The threshold lies inside $(0,1)$ exactly when $0 < \udrv < \rr_1$ and $\vdrv < 0$: the driver must be favored with $a$ and disfavored with $A$, and $abc$ must not be able to outgrow its conversion to $Abc$ when $A$ is fixed.
Then $\trdrv < 0$, which is the other eigenvalue of $B_{\rm drv}$ at $\pA^*$, and $\grow'(\pA^*) < 0$.
For lethal $Abc$ ($\vdrv \to -\infty$), \eq{S-pstar} reduces to \eq{pstar-example}.
We also need $B_{\rm res}$ and $B_{\rm off}$ to be stable, and we write $\eres < 0$ for the leading eigenvalue of $B_{\rm res}$ and $-\Toff$ for that of $B_{\rm off}$.
In all our examples, pivot recombination and the other eigenvalues of the three blocks are fast (rates of order one or larger), the offshoot decays at an intermediate rate ($\Toff = 0.03$--$0.12$), and the reservoir decay $|\eres|$ and the slow oscillation are slow ($10^{-3}$--$10^{-2}$ or less), which is why the slow dynamics involve only $\pA$, the driver, and the reservoir.

At a pivot frequency $\pA$ near $\pA^*$, a rare cluster growing or shrinking at rate $\grow(\pA)$ has a fixed composition, the leading right eigenvector of $M_{\rm cl}$.
We normalize it per unit driver: the driver pair has composition $\xi_{\rm drv} \propto (\rr_1 (1-\pA) - \vdrv + \grow, \rr_1 \pA)$, summing to one; the reservoir per unit driver is $\xres = \rr_2(\grow - B_{\rm res})^{-1}\xi_{\rm drv}$; and the offshoot per unit driver is $\zeta = \rr_2(\grow - B_{\rm off})^{-1}\Pi\,\xi_{\rm drv}$, with total $\Zoff = \sum\zeta$.
The cluster frequency per unit driver is $\Mcl = 1 + \Zoff + \sum \xres$, and when the reservoir is nearly neutral $\sum \xres \approx \rr_2/|\eres|$.
The left eigenvector $\ell$ of $M_{\rm cl}$ for the same eigenvalue is supported on the driver, $\ell_{\rm drv} \propto (\rr_1\pA, \rr_1\pA - \udrv + \grow)$, normalized so that $\ell\cdot\xi_{\rm drv} = 1$.
The push of each part of the cluster on the pivot, per unit driver, is $\sum_{\gen i}(\cdot)_{\gen i}\gnum{\fit}{i}(\ind_A(\gen i) - \pA)$ over its haplotypes, with weights $\xi_{\rm drv}$, $\xres$, or $\zeta$; we call these $\Pdrv$, $\Pres$, and $\Poff$.
At the threshold the driver's composition is $\xi_{Abc} = \rr_1\pA/(\rr_1 - \vdrv)$, and using \eq{S-pstar} to eliminate $\udrv$ gives
\begin{equation}
\Pdrv = \frac{\pA\,\vdrv\,(\rr_1 + \rr_2)}{\rr_1 - \vdrv} < 0,
\label{S-driver-push}
\end{equation}
which tends to $-\pA(1+\rr_2)$ as $\vdrv \to -\infty$.
The reservoir's push is $\Pres = \pA(1-\pA)\Delta_R\sum \xres \approx -\pA(1-\pA)|\Delta_R|\rr_2/|\eres|$, with $\Delta_R = \fit_{AbC} - \fit_{abC}$.
We write $\Hdrv = \Pdrv + \Poff$ for the push of the driver together with its offshoot, and $\hy = \Hdrv + \Pres$ for the net push of the cluster per unit driver.

Projecting the full dynamics onto the cluster mode, with amplitude $\ydrv = \ell\cdot(\freq_{abc}, \freq_{Abc})$ (for lethal $Abc$, $\ell = (1, 0)$, so $\ydrv$ is the frequency of $abc$), gives to next order
\begin{equation}
\frac{d\pA}{dt} = -\pA(1-\pA)\bgsel + \ydrv\,\hy(\pA), \qquad \frac{d\ydrv}{dt} = \ydrv\left[\grow(\pA) - (1-\pA)\bgsel + \kapy\ydrv + (\ell'\cdot\xi_{\rm drv})\frac{d\pA}{dt}\right],
\label{S-slow}
\end{equation}
where $\hy(\pA)$ is evaluated with the composition at growth rate $\grow(\pA)$, and
\begin{equation}
\kapy = \rr_2(1 + \Zoff)\left(\ell\cdot \xres + 1\right) + \rr_2.
\end{equation}
The first term is recycling: recombination between the reservoir and $c$-carrying haplotypes, which puts the reservoir's partner alleles back onto $c$ and so spares drivers or turns other $c$-carrying haplotypes into drivers; the second is recombination between drivers and $c$-carrying haplotypes, and the last is the cluster's own contribution to the mean fitness.
At equilibrium $\hat\ydrv = \pA^*(1-\pA^*)\bgsel/\hy$ and $\hat\freq_{\clset} = \Mcl\hat\ydrv$, which for small clusters agrees with the exact equilibrium to about four digits [numerical].
Linearizing \eq{S-slow} about the equilibrium gives the slow pair
\begin{equation}
\mu_\pm \approx \tfrac12\hat\ydrv\,\Ty \pm i\omega, \qquad \omega^2 = \hat\ydrv\,\hy\,|\grow'| = \pA(1-\pA)\bgsel|\grow'|,
\label{S-sloweigs}
\end{equation}
with
\begin{equation}
\Ty = \pA(1-\pA)\left[\frac{\hy}{\pA(1-\pA)}\right]' + \kapy + \hy\,(\ell'\cdot\xi_{\rm drv}),
\label{S-Ty}
\end{equation}
where primes are derivatives with respect to $\pA$ at $\pA^*$, with the cluster composition evaluated for a cluster growing or shrinking at rate $\grow(\pA)$.
So the small-cluster equilibrium is stable if and only if $\hy > 0$ and $\Ty < 0$ (together with $\trdrv < 0$ and stable $B_{\rm res}$, $B_{\rm off}$).
This requires $\omega \ll |\eres|$, and it agrees with the full model to four or five digits as $\fU \to 0$ [numerical].
For the family of the main text, $\hat\ydrv\Ty/2$ is \eq{S-damping-full}; the low-pass factor \eq{S-lowpass} is a correction beyond this small-cluster limit.
The derivative in $\Ty$ is dominated by the dependence of the pool sizes on the growth rate: a pool fed by the driver and decaying at rate $\kappa_j$ has a size proportional to $1/(\kappa_j + \grow(\pA))$ per unit driver, so its push $P_j$ contributes about $P_j|\grow'|/\kappa_j$ to $\hy'$.
A pool that favors $a$ and decays slowly therefore damps the oscillation, and one that favors $A$ and decays slowly antidamps it; in the four examples of Table~\ref{S-tab:lag-decomposition}, the reservoir's term is the largest, opposed by the offshoot and by recycling.

With only the pivot and one other locus, the cluster consists of the driver pair alone ($ab$, $Ab$), with $\udrv = \fit_{ab}$, $\vdrv = \fit_{Ab}$ and no $\rr_2$ terms.
Then the push is $\rr_1 \pA \vdrv/(\rr_1 - \vdrv)$, which is \eq{S-driver-push} with $\rr_2 = 0$.
A threshold in $(0,1)$ requires $0 < \udrv < \rr_1$ and $\vdrv < 0$, so the push is negative, while $\grow' < 0$.
Thus $\grow' \hy > 0$: the feedback loop is always positive, and the equilibrium is unstable, consistent with \eq{det2}.

Let the reservoir fitnesses be of order $\sres \to 0$ with the other fitnesses fixed.
Then $\sum \xres \approx \rr_2/|\eres| \sim 1/\sres$ dominates the cluster, while the reservoir's push per unit driver, $\pA(1-\pA)|\Delta_R|\rr_2/|\eres|$, stays of order one.
The reservoir's lag term in $\Ty$ is of order $1/\sres$, and so is the recycling term, $\Kregen\sum \xres$, with $\Kregen = \rr_2(1+\Zoff)\,[(1-\pA)\ell_a + \pA\ell_A]$, while the other terms are of order one.
With $\fU \sim \Rres \sim \sres$, $\ydrv \sim \bgsel \sim \sres^2$, $\pA - \pA^* \sim \sres$, and time measured in units of $1/\sres$, the slow dynamics reduce to a minimal three-variable model with constant coefficients,
\begin{equation}
\frac{d\pA}{dt} = -\pA(1-\pA)\bgsel + \Hdrv\ydrv + \pA(1-\pA)\,\Delta_R\, \Rres, \qquad \frac{d\ydrv}{dt} = \ydrv\left[\grow(\pA) + \Kregen \Rres\right], \qquad \frac{d\Rres}{dt} = \eres \Rres + \rr_2 \ydrv,
\label{S-minimal}
\end{equation}
in which $\Rres$ is the reservoir frequency, $\eres = (1-\pA)\fit_{abC} + \pA\fit_{AbC} < 0$ its average growth rate, and the pivot composition of each pool is slaved to $\pA$.
The characteristic polynomial $\mu^3 + a_1\mu^2 + a_2\mu + a_3$ of its linearization has $a_1 = |\eres|$, $a_2 = \ydrv(\Hdrv|\grow'| - \Kregen\rr_2)$, $a_3 = \ydrv|\grow'||\eres|\hy$, and $a_1a_2 - a_3 = \ydrv\rr_2[\pA(1-\pA)|\Delta_R||\grow'| - \Kregen|\eres|]$, where $\hy = \Hdrv - \pA(1-\pA)|\Delta_R|\rr_2/|\eres|$.
The Hurwitz conditions $a_1, a_3 > 0$ and $a_1a_2 > a_3$ are independent of the cluster size and are equivalent to \eq{S-two-groups}, given $\eres < 0$ and $\grow' < 0$; they require $\Delta_R < 0$.
The reservoir enters only through $\gres = |\eres|/|\Delta_R|$, so its overall scale sets only the time scale of the slow dynamics and its share of the cluster, and it must be placed in a window, $\pA(1-\pA)\rr_2/\Hdrv < \gres < \pA(1-\pA)|\grow'|/\Kregen$, which exists if and only if $\Qreg < 1$.
The random clusters of \fig{two-numbers} had $\udrv$ uniform in $(0.02, 0.95)$, $\vdrv$, $\fit_{aBc}$, and $\rr_2$ log-uniform in $-(10^{-2}, 30)$, $-(0.1, 100)$, and $(0.01, 0.5)$, $\fit_{ABc}$ uniform in $(-0.5, 1.3)$, $\gres$ log-uniform in $(10^{-3}, 10)$, and reservoir scale $\sres = 10^{u}\min(\rr_2, \Toff)$ with $u$ uniform in $(-4, -1.5)$; we kept the 4000 draws with stable driver, reservoir, and offshoot blocks and a positive $\Hdrv$, and evaluated $\hy$ and $\Ty$ exactly (with finite $\sres$).
The false positives come from the terms of order one in $\Ty$ (mainly the offshoot's), which are of relative order $|\eres|/\Toff$, or larger when the offshoot is close to critical.

With only the background, $abc$, and $ABc$ present (the other cluster haplotypes lethal), the reduced system can be solved explicitly, and $\Ty > 0$ wherever $\hy > 0$, so there is never a stable small-cluster equilibrium.
Adding $abC$ alone still gives no stable equilibria on a grid of parameter values.
Beyond the small-cluster limit, we sampled $4\e{7}$ points of each of these two reduced models (haplotype frequencies log-uniform down to $10^{-8}$ or uniform on the simplex, $10^{-4} \le \rr_2/\rr_1 \le 1$) and found no stable equilibrium, whereas the same sampling finds stable equilibria at a rate of about $4\e{-6}$ when both reservoir haplotypes are present [numerical].

In the family of the main text, letting the reservoir's two fitnesses be $\fit_{abC} = (\pA^* - \gres)\sres$ and $\fit_{AbC} = (\pA^* - \gres - 1)\sres$ makes its ratio $\gres = |\eres|/|\Delta_R|$ a free parameter (the main text has $\gres = \pA^*$).
Then $\Qreg = \rr_2^2(1-\pA)(1+\pA/\goff)/\{\pA(1+\rr_2)[(1-\pA)/\goff - 1]\}$, which tends to $\rr_2^2/(1+\rr_2)$ as $\goff \to 0$; since a window in $\gres$ exists if and only if $\Qreg < 1$, there is a leading-order window for every $\rr_2/\rr_1 < (1 + \sqrt5)/2$.
The examples of Appendix~\ref{app:data} with moderate fitnesses, with $\rr_2 = \rr_1$, and with $\rr_2 = 1.25\,\rr_1$ were constructed in this way (with finite sinks).
(The example with $\rr_2 = \rr_1$ has $\Gpush = 1.16$ and $\Qreg = 0.75$.)

In the minimal model \eq{S-minimal}, the stability conditions hold to leading order independent of cluster size; the first corrections in $\fU$ give a Hopf bifurcation at
\begin{equation}
\freq_{\clset}^{\rm Hopf} \approx \frac{\rr_2\left[\pA(1-\pA)|\grow'| - \Kregen\gres\right]}{\Hdrv\left\{\Kregen + \gres\, \pA(1-\pA)\, [\Hdrv/\pA(1-\pA)]'\,|\grow'|/\rr_2\right\}}.
\end{equation}
This contains the reservoir's low-pass effect: for the family of the main text it reduces, up to corrections of relative order $\rr_2^2$, to the limit $\pA\rr_2\sres_{\max}/\Hdrv$ of \eq{S-hopf-example}.
At fixed fitnesses, $\freq_{\clset}^{\rm Hopf}$ is largest at $\Gpush = 1$, where the net push of the cluster on $A$ vanishes; maximizing also over the driver and offshoot fitnesses gives 0.036 at $\rr_2/\rr_1 = 0.1$, rising to about 0.056 as $\rr_2/\rr_1 \to 0$.
In the full model, with the driver and offshoot fitnesses of such an optimum at $\rr_2 \approx 2.5\e{-3}$, stability is lost at $\fU = 0.047$ as the reservoir becomes neutral, so the formula, which gives 0.055 there, overestimates the Hopf point of these much larger clusters by about one sixth; we have not checked the cause (corrections of relative order $\fU$ are one candidate).
For the example of the main text, along its $\bgsel$-family (the cluster fitnesses fixed), the equilibrium is stable for $0 < \bgsel < 1.79\e{-6}$, i.e., $0 < \fU < 0.070\%$ (\fig{damped-loop}C), and for the example with moderate fitnesses for $0 < \bgsel < 4.0\e{-5}$, i.e., $0 < \fU < 0.27\%$ [numerical].

The argument of the main text's simple example carries over to general fitnesses with the same roles.
The driver pair, $abc$ and $Abc$, fixes the threshold $\pA^*$; the pushes of the driver, the offshoot, and the reservoir set the size of the cluster; and the equilibrium is stable if the net push per unit driver is positive, $\hy > 0$, and the oscillation is damped, i.e., the damping coefficient $\Ty$ of the small-cluster slow pair \eq{S-sloweigs} is negative.
These conditions become explicit when the reservoir is nearly neutral, i.e., when its fitnesses are small compared with the others.
Then the reservoir's lag dominates the damping, the slow dynamics reduce to three variables (the pivot frequency, the driver, and the reservoir), and stability depends on the seven fitness differences and $\rr_2$ only through two dimensionless numbers:
\begin{equation}
1 < \Gpush < \frac{1}{\Qreg}, \qquad \Gpush = \frac{|\eres|\,\Hdrv}{\pA(1-\pA)|\Delta_R|\,\rr_2}, \qquad \Qreg = \frac{\Kregen\,\rr_2}{\Hdrv\,|\grow'|}.
\label{S-two-groups}
\end{equation}
Here $\Hdrv$ is the push of the driver and the offshoot per unit driver, $\eres < 0$ and $\Delta_R = \fit_{AbC} - \fit_{abC} < 0$ are the reservoir's average growth rate and the effect of the pivot on its fitness, $\Kregen$ is the rate of recycling, and $\grow' < 0$ is the slope of the driver's growth rate at the threshold (all defined above in terms of the fitnesses).
$\Gpush$ is the push of the driver and the offshoot relative to the reservoir's push against $A$, so $\Gpush > 1$ says that the loop is negative.
$\Qreg$ depends only on the driver and the offshoot: it compares recycling with the gain of the loop.
$\Gpush\Qreg < 1$ says that the reservoir's lagged push beats recycling, and a window exists if and only if $\Qreg < 1$.
In the family of the main text, $\Gpush > 1$ and $\Gpush\Qreg < 1$ are the two sides of \eq{S-nu-window}; the example has $\Gpush = 3.5$ and $\Qreg = 0.049$.

For 4000 random clusters with nothing lethal and a small reservoir scale, \eq{S-two-groups} agrees with the exact small-cluster conditions $\hy > 0$ and $\Ty < 0$ in 99.45\% of cases, with no false negatives (\fig{two-numbers}) [numerical].
Of these clusters, 7\% are stable; this fraction depends on the sampling distribution (given above), which is biologically arbitrary.
The damping is proportional to $|\Delta_R|$, which is why the reservoir is needed: without a reservoir whose fitness depends on the pivot, the driver and the offshoot can make the loop negative but cannot damp the oscillation.
Accordingly, in the models in which only the background, the driver $abc$, the offshoot $ABc$, and possibly the reservoir haplotype $abC$ are viable, we found no stable equilibria (see above) [numerical].

\begin{figure}[t]
\centering
\includegraphics[width=0.85\textwidth]{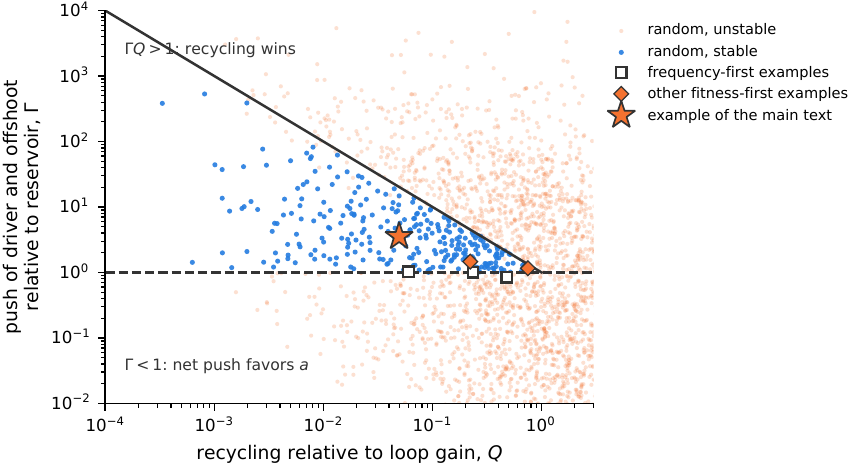}
\caption{\textbf{Two numbers decide the stability of a small cluster with a nearly neutral reservoir.}
Each point is one of 4000 random clusters (all six cluster fitnesses and $\rr_2$ drawn at random, nothing lethal), placed by its values of $\Qreg$ and $\Gpush$ \eq{S-two-groups} and colored by whether its small-cluster equilibrium is stable (computed from the full linearization, $\hy > 0$ and $\Ty < 0$).
The wedge $1 < \Gpush < 1/\Qreg$ between the lines is the prediction; it is right for 99.45\% of the clusters.
Markers show the examples of Table~\ref{tab:examples} and Appendix~\ref{app:data} at their cluster fitnesses (for the frequency-first examples, in the limit of a vanishing cluster).
All results numerical.}
\label{S-fig:two-numbers}
\end{figure}

At $\pA^*$ the cluster's total fitness per unit driver, $\sum \gnum{\fit}{i}(\xi_{\rm drv}, \xres, \zeta)_{\gen i}$ (in the notation above), equals $-\rr_2$ exactly: each crossover between a driver and the background turns one cluster haplotype into two, so in a stationary cluster selection must remove cluster haplotypes at rate $\rr_2$ per unit driver.
For any stationary rare cluster with the roles of the main text's example (nothing lethal), the push of the driver and the offshoot is the exchange flux of pivot alleles,
\begin{equation}
\Hdrv\ydrv = (\rr_1 + \rr_2)\left(\freq_{A,c} - \pA\fc\right),
\end{equation}
where $\fc$ is the frequency of $c$ chromosomes and $\freq_{A,c}$ the frequency of those that carry $A$; we checked this for 1641 random clusters, with a largest relative error of $3\e{-12}$ [numerical].
(Counting by selection instead gives the same export: at a stationary cluster the overall and the $C$-chromosome pivot frequencies change at the same rate, so the contribution of the $c$ chromosomes to $\mathrm{Cov}(\fit, \ind_A)$, from births of drivers and deaths of $Abc$, which remove $A$, and births of offshoots and deaths of $aBc$, which add it, equals the exchange term of \eq{S-split-exact}.)
With two loci the same identity holds with $b$ in place of $c$ and $\rr_1$ alone, and at the threshold \eq{S-pstar} the $b$ chromosomes carry $A$ with frequency $\rr_1\pA/(\rr_1 - \vdrv) < \pA$, so the exchange always pushes toward $a$, the allele that $b$ grows with.
The net push per unit cluster frequency, $\push = \hy/\Mcl$, satisfies
\begin{equation}
\push = (\grow + \rr_1)(\Xi_A - \pA) + \rr_2\left(\hat\xi_{ABc} - \pA\,\hat\xi_{\rm off}\right),
\end{equation}
where hats denote the composition normalized to sum to one, $\Xi_A$ is the fraction of the cluster carrying $A$, and $\hat\xi_{\rm off} = \hat\xi_{aBc} + \hat\xi_{ABc}$.
At equilibrium the pivot frequency is shifted from the threshold by $\hat\pA - \pA^* \approx \hat\ydrv(\hy/\pA - \kapy)/\grow'$.
When the net push is a small residual of opposing pushes, as in the frequency-first examples, the approximation $\sum \xres \approx \rr_2/|\eres|$ is not good enough to compute $\hy$ (it overestimates $\hy$ by a factor of 2.2 for Table~\ref{S-tab:small-cluster}), and the exact $\xres$ must be used.

Table~\ref{S-tab:lag-decomposition} splits the damping coefficient $\Ty$ \eq{S-Ty} into the contributions of the parts of the cluster [numerical].
In every case the reservoir term is the largest, and it is opposed by the offshoot and by recycling.
For the example of the main text, the reservoir, recycling and offshoot contributions are in the ratio $1 : 0.18 : 0.13$, as in \eq{S-damping-full}, where they are $1 : \rr_2(1 + \pA/\goff) : (\sres/\sres_{\max})[1 - \rr_2(1 + \pA/\goff)] = 1 : 0.175 : 0.13$.

\begin{table}[ht]
\centering
\caption{\textbf{The reservoir's lag dominates the damping, against the offshoot and recycling.}
Contributions to the damping coefficient $\Ty$ \eq{S-Ty} of the slow oscillation, per unit driver, at the cluster fitnesses of four examples (for the frequency-first examples, at the fitnesses of their branches as the cluster vanishes).
``Reservoir'', ``offshoot'', and ``driver'' are the derivatives of the pushes of these parts with respect to $\pA$, which include their lags; ``recycling'' is $\kapy$; the remainder (from the factor $\pA(1-\pA)$ and the shift of the driver composition) is less than 1 in magnitude.}
\label{S-tab:lag-decomposition}
\small
\begin{tabular}{lrrrr}
\toprule
contribution & Table~\ref{tab:example} & Table~\ref{S-tab:moderate-fitnesses} & Table~\ref{S-tab:small-cluster} & Table~\ref{tab:moderate-cluster} \\
\midrule
reservoir & $-233.4$ & $-26.7$ & $-42.9$ & $-7.83$ \\
offshoot & $+31.0$ & $+14.2$ & $+24.9$ & $+3.09$ \\
driver & $-0.8$ & $-0.8$ & $-0.5$ & $-0.17$ \\
recycling ($\kapy$) & $+41.2$ & $+9.3$ & $+3.2$ & $+2.12$ \\
total $\Ty$ & $-162.4$ & $-4.19$ & $-15.3$ & $-2.78$ \\
\bottomrule
\end{tabular}
\end{table}

Table~\ref{S-tab:moderate-fitnesses} shows the equilibrium of the example with moderate fitnesses of Table~\ref{tab:examples} (its exact fitnesses are listed in Appendix~\ref{app:data}).
In the family with a free reservoir ratio (Section~\ref{S-si:theory}), this example has $\pA^* = 1/4$ and $\goff = 2/3$ (for lethal sinks), $\sres = 1/30$, $\gres = 1/5$, sinks of fitness $-6$, and $\bgsel = 3\e{-5}$; we chose it by a random search within that family for points with all $|\fit| \le 10$, followed by rounding.
Its slow eigenvalues are $-3.35\e{-5} \pm 2.48\e{-3}i$, so perturbations decay over a time of about $3\e{4}$.
Its small-cluster quantities are $\grow' = -0.921$, $\Pdrv = -0.2583$, $\Poff = +0.5342$, $\Pres = -0.1893$, $\hy = 0.0865$, $\Zoff = 0.746$, $\sum \xres = 31.16$, $\eres = -6.46\e{-3}$, and $\Toff = 0.0899$.
The small-cluster theory predicts the cluster frequency $2.14\e{-3}$, against $2.02\e{-3}$ exact; with $\bgsel = 10^{-7}$ instead (also certified), it predicts $7.130\e{-6}$ against $7.129\e{-6}$, and slow eigenvalues $-4.54\e{-7} \pm 1.315\e{-4}i$ against $-4.53\e{-7} \pm 1.314\e{-4}i$.
Along its $\bgsel$-family the equilibrium is stable for $0 < \bgsel < 3.9985\e{-5}$, i.e., $0 < \fU < 0.2650\%$, with the damping rate largest ($4.57\e{-5}$) at $\bgsel \approx 2\e{-5}$ [numerical].

\begin{table}[ht]
\centering
\caption{\textbf{A stable three-locus polymorphism with moderate fitnesses, specified by its fitnesses.}
Malthusian fitnesses (exact, in units of $\rr_1$) with $\rr_2 = \rr_1/5$, grouped by their role, and the frequencies of the resulting stable equilibrium, rounded to six significant figures.
The equilibrium is enclosed rigorously for these exact fitnesses, and its stability is certified (Appendix~\ref{app:verification}).
The cluster has total frequency $\fU = 2.02\e{-3}$, and every haplotype has frequency at least $2.2\e{-6}$.}
\label{S-tab:moderate-fitnesses}
\small
\begin{tabular}{llrr}
\toprule
role & haplotype & fitness $\gnum{\fit}{i}$ & frequency $\gnum{\freq}{i}$ \\
\midrule
background & $ABC$ & 0 & 0.250094 \\
           & $aBC$ & $3/100000$ & 0.747883 \\
reservoir  & $AbC$ & $-19/600$ & $4.65389\e{-4}$ \\
           & $abC$ & $1/600$ & $1.44885\e{-3}$ \\
driver     & $Abc$ & $-6$ & $2.15671\e{-6}$ \\
           & $abc$ & $294/695$ & $5.97672\e{-5}$ \\
offshoot   & $ABc$ & $23/30$ & $3.94075\e{-5}$ \\
           & $aBc$ & $-6$ & $7.09231\e{-6}$ \\
\bottomrule
\end{tabular}
\end{table}

The reservoir and offshoot pairs can swap roles.
With $\rr_2 = 0.162$ there is a stable equilibrium, certified in exact arithmetic, in which $\fit_{abC} = -9.13$, $\fit_{AbC} = +0.119$, the offshoot is nearly neutral ($\fit_{ABc} = -0.0058$, $\fit_{aBc} = +0.033$) and makes up 94\% of the cluster, and the $bC$ pair, favoring $A$, plays the part of the offshoot; it lies on a branch that is stable all the way down to the background line, and remains stable as $abC$ is made lethal [numerical].
In terms of the lags, the reservoir is whichever pool fed by the driver decays slowly and favors $a$.

The frequency-first examples were refined by maximizing the stability margin, and the continuation of Table~\ref{S-tab:small-cluster} to small $\rr_2$ in this way (Section~\ref{S-si:robustness}) follows a different scaling from the family of the main text (\fig{r2-scaling}) [numerical].
The driver fitnesses are proportional to $\rr_2$ ($\fit_{abc} \approx 6.3\,\rr_2$ and $\fit_{Abc} \approx -9.7\,\rr_2$ at $\rr_2 = 10^{-4}$, so $\grow' \approx -15.5\,\rr_2$ and $\pA^* \approx 0.33$), and so are the reservoir fitnesses ($\fit_{abC} \approx 0.34\,\rr_2$, $\fit_{AbC} \approx -1.0\,\rr_2$, so $\eres \approx -0.11\,\rr_2$) and $\bgsel$ ($\approx 5\e{-5}\,\rr_2$ at a fixed cluster frequency of about $1.2\e{-3}$).
But $\fit_{ABc} \approx 0.63$ stays of order one, with an offshoot decay rate $\Toff \approx 0.035$ that does not scale, and $\fit_{aBc}$ is effectively lethal, with values between $-12$ and $-5800$ that vary erratically from point to point: once $|\fit_{aBc}| \gg \rr_1$ its value no longer matters, so the optimizer leaves it wherever it happens to be.
The groups converge, with $\Kregen/\rr_2 \to 1$, $\Gpush \to 1.03$, and $\Qreg \to 0.022$, and the slowest eigenvalue scales as $-0.029\,\rr_2$.
To see why, measure fitness differences in units of $\rr_2$ (written with hats) and time in units of $1/\rr_2$ ($t' = \rr_2 t$).
Pivot recombination is then fast compared with selection on the driver and reservoir, so each of these pairs has the pivot-averaged composition $(1-\pA, \pA)$.
The driver's growth rate becomes $\grow = \rr_2\hat\Delta_D(\pA - \pA^*)$, with $\hat\Delta_D = \hat\fit_{Abc} - \hat\fit_{abc} < 0$, its push per unit driver $\pA(1-\pA)\rr_2\hat\Delta_D$, $\Kregen \to \rr_2$, and $\Zoff \to 0$, while the fast offshoot contributes a push $\pA(1-\pA)\rr_2\hat\pi_O$ per unit driver, with $\hat\pi_O = (1 + \rr_2)/\Toff(\pA)$ when $aBc$ is lethal.
With $\ydrv$ and $\Rres$ suitably rescaled, the slow dynamics become
\begin{equation}
\frac{d\pA}{dt'} = \pA(1-\pA)\left[-\hat\bgsel + (\hat\Delta_D + \hat\pi_O(\pA))\,\ydrv + \hat\Delta_R\,\Rres\right], \qquad \frac{d\ydrv}{dt'} = \ydrv\left[\hat\Delta_D(\pA - \pA^*) + \Rres\right], \qquad \frac{d\Rres}{dt'} = \hat\eres(\pA)\,\Rres + \ydrv,
\label{S-tight-linkage}
\end{equation}
a Lotka--Volterra-like system with no small parameter.
Its small-cluster stability conditions are $\hat\Delta_D + \hat\pi_O > |\hat\Delta_R|/|\hat\eres|$ (the net push favors $A$) and
\begin{equation}
\pA(1-\pA)|\hat\Delta_R|\left(|\hat\Delta_D| - |\hat\Delta_R|\right) > |\hat\eres| + \hat\eres^{\,2}\left(2 + \pA(1-\pA)\hat\pi_O'\right),
\end{equation}
which is again the reservoir's lag against recycling; the term $-|\hat\Delta_R|$ arises because the reservoir's own growth rate depends on $\pA$, and the terms in $\hat\eres^{\,2}$ are corrections that do not vanish here because $|\hat\eres| \approx 0.1$ is not small.
Along the continuation, the two sides are 4.3 and 2.3 at small $\rr_2$, and $\Ty$ computed from \eq{S-tight-linkage} agrees with the exact value to 0.5\% at $\rr_2 = 2\e{-4}$, 5\% at $3\e{-3}$, and 28\% at $\rr_2 = 0.1$ [derived; checked numerically].
So the limit $\rr_2 \to 0$ is regular once time is scaled by $\rr_2$, and $-0.029$ is an eigenvalue of \eq{S-tight-linkage}; \eq{S-minimal} is the further limit $|\hat\eres| \to 0$.
(At the continuation points themselves, the cluster frequency is about $1.2\e{-3}$ and the three slow eigenvalues nearly coincide, which is what the optimizer aimed for; there a three-variable model with the $\pA$-dependence of all coefficients gets the slow eigenvalues only to about 25\%.)
The optimizer's family, with slow rates proportional to $\rr_2$, is more stable at small $\rr_2$ than the family of the main text, whose slow rates are proportional to $\sres \ll \rr_2^2$.

\begin{figure}[ht]
\centering
\includegraphics[width=\textwidth]{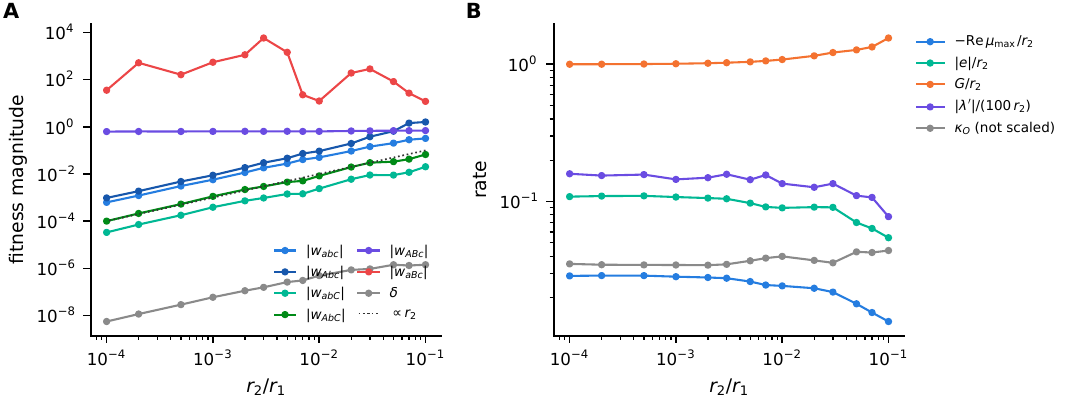}
\caption{\textbf{Under tight linkage, the slow problem becomes independent of $\rr_2$ once time is measured in units of $1/\rr_2$.}
Along the continuation of Table~\ref{S-tab:small-cluster} from $\rr_2 = 0.1\,\rr_1$ to $10^{-4}\,\rr_1$, maximizing the stability margin at each $\rr_2$:
(A) fitness magnitudes; the driver and reservoir fitnesses and $\bgsel$ scale with $\rr_2$, $\fit_{ABc}$ stays of order one, and $\fit_{aBc}$ is effectively lethal at erratic values.
(B) Rates divided by $\rr_2$ converge as $\rr_2 \to 0$: the slowest eigenvalue $\mu_{\max}$ of the full model, the reservoir growth rate $\eres$, the recycling rate $\Kregen$, and the slope $\grow'$ of the cluster growth rate (scaled down by 100); the offshoot decay rate $\Toff$ (not scaled) stays of order 0.04.
All results numerical.}
\label{S-fig:r2-scaling}
\end{figure}

\section{Finding stable equilibria}
\label{S-si:search}

In this section we show that stable equilibria can also be found by starting from the haplotype frequencies, and that each lies on a one-parameter family of equilibria.
There are two ways to find stable equilibria.
The first starts from the fitnesses: choose them inside the window \eq{S-nu-window} of the main text, or more generally inside the wedge \eq{S-two-groups}, and compute the equilibrium they produce; this is how we constructed the example of the main text, the example with moderate fitnesses, and the examples with $\rr_2 \ge \rr_1$ (Section~\ref{S-si:theory}).
The second starts from the frequencies: choose haplotype frequencies, compute the fitnesses that make them an equilibrium from \eq{eqfitness}, and check stability.
\citet{NovakBarton2017} took this route with uniformly sampled frequencies and equal recombination rates, and never found a stable equilibrium.
This section describes how we changed their search, the one-parameter families of equilibria that we used to follow the frequency-first examples, and what the small-cluster theory says about them.

By \eq{eqfitness}, any vector of positive haplotype frequencies is an equilibrium of exactly one fitness landscape, so we can search for stable equilibria over frequencies, computing the fitnesses as we go.
We changed the search of \citet{NovakBarton2017} in three ways.
First, we searched over log frequencies, so that haplotypes could be orders of magnitude rarer than uniform sampling allows (the stable equilibria have six of their eight frequencies of order $10^{-2}$ or smaller).
Second, we allowed the recombination rates between adjacent loci to differ.
Third, we optimized instead of sampling.
Minimizing the leading eigenvalue never found a negative value, because the optimizer was drawn toward linkage equilibrium or the boundary of frequency space, where the leading eigenvalue approaches zero from above.
What worked was to maximize, with CMA-ES \citep{HansenOstermeier2001}, the smallest coefficient of the characteristic polynomial of the Jacobian, each divided by the value it would have if every eigenvalue were replaced by its absolute value.
These normalized coefficients lie between $-1$ and $1$, must all be positive for stability, and do not change when all the eigenvalues are rescaled together.
During the search we kept every haplotype frequency above $10^{-6}$; we then refined the points found by maximizing the stability margin and verified their stability in exact arithmetic (Appendix~\ref{app:verification}).

Multiplying the frequencies of all six cluster haplotypes of an example by a factor $\tau$, adjusting the two background frequencies to keep $\pA$ the same, and recomputing the fitnesses from \eq{eqfitness} gives a one-parameter family of equilibria (a $\tau$-family), with $\tau = 1$ the example itself.
As $\tau \to 0$, the cluster vanishes, $\bgsel$ vanishes in proportion to it, and the fitnesses approach limits to which the small-cluster theory of Section~\ref{S-si:theory} applies; these limits are the cluster fitnesses at which the frequency-first examples appear in \fig{two-numbers}.
For Table~\ref{S-tab:small-cluster}, every member that we tested with $0 < \tau < \tauH \approx 3.29$ (on a grid of spacing $5\e{-4}$ in $\tau$, with the exact Routh--Hurwitz test; Table~\ref{S-tab:windows}) is stable, and the small-cluster slow pair \eq{S-sloweigs} agrees with the full model to within 0.1\% at $\tau = 10^{-3}$ (below).

For the frequency-first examples it is natural to normalize the cluster mode to sum to one instead of per unit driver.
The slow pair then reads $\mu_\pm \approx \tfrac12\hat\freq_{\clset}T_1 \pm i\sqrt{\hat\freq_{\clset}\push|\grow'|}$, with $\push = \hy/\Mcl$ and $T_1 = \Ty/\Mcl$, and the dynamics of $\fU$ are $d\fU/dt \approx \fU[\grow(\pA) - (1-\pA)\bgsel + \kappa_{\clset}\fU]$, with $\kappa_{\clset} = \ell\cdot\mathcal B(\hat\xi) - \hat\xi\cdot\gen w_{\rm cl}$, where $\mathcal B(\hat\xi)$ is the quadratic recombination term among cluster haplotypes evaluated on the normalized cluster composition $\hat\xi$ and $\gen w_{\rm cl}$ the vector of cluster fitnesses.
In this form, $T_1 = \pA(1-\pA)\{\push/[\pA(1-\pA)]\}' + \kappa_{\clset} + \push\,(\ell'\cdot\hat\xi)$.
At the fitnesses of the branch through Table~\ref{S-tab:small-cluster} in the limit $\tau\to0$ ($\fit_{AbC} = -0.06984$, $\fit_{abC} = 0.02107$, $\fit_{Abc} = -1.4763$, $\fit_{abc} = 0.3164$, $\fit_{ABc} = 0.6870$, $\fit_{aBc} = -9.2149$), $\pA^* = 0.3110$, $\grow' = -0.760$, and the contributions of the reservoir, driver, and offshoot to the net push per unit cluster frequency are $-0.0170$, $-0.0103$, and $+0.0275$, for a net $\push(\pA^*) = 2.17\e{-4}$ ($\Mcl = 20.3$).
The three terms of $T_1$ are $-0.935$, $0.159$, and $0.025$, so $T_1 = -0.751$, and the equilibrium is at $\hat \freq_{\clset} = \pA(1-\pA)\bgsel/\push(\pA^*) \approx 990\,\bgsel$.
(Along the $\tau$-family, $\bgsel$ is proportional to $\tau$ to high accuracy, so this relation continues to hold numerically even at $\tau = 1$, although the cluster there is too large for the expansion to be justified.)
With $\bgsel = 10^{-11}$, this predicts $\hat \freq_{\clset} = 9.8596\e{-9}$ and slow eigenvalues $-3.7025\e{-9}\pm 1.2759\e{-6} i$, matching the full model to five digits; the relative error grows in proportion to $\fU/\push$.
\fig{hopf} compares this prediction with the full model along the $\tau$-family.
The per-driver form of Section~\ref{S-si:theory} is more transparent, because the part of $\push\,(\ell'\cdot\hat\xi)$ that comes from the change of $\Mcl$ with $\pA$ cancels against part of the first term.
In all three frequency-first examples of this paper, and in nearly all the other stable equilibria we have checked, the slow dynamics involve three variables, the pivot frequency and the frequencies of the reservoir and of the driver.

\begin{figure}[ht]
\centering
\includegraphics[width=\textwidth]{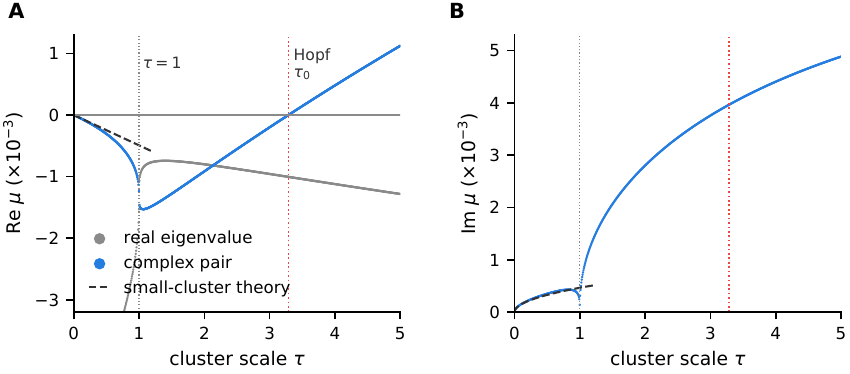}
\caption{\textbf{Stability is lost through a Hopf bifurcation as the cluster grows.}
Real (A) and imaginary (B) parts of the three slowest eigenvalues $\mu$ of the Jacobian along the family of equilibria obtained by scaling all cluster frequencies in Table~\ref{S-tab:small-cluster} by $\tau$ at fixed pivot frequency and recomputing the fitnesses.
Blue points are complex-conjugate pairs and gray points are real eigenvalues.
Dashed lines show the small-cluster predictions \eq{S-sloweigs}, with $\hat \freq_{\clset} \propto \tau$ (written per unit cluster frequency, with $T_1 = -0.751$).
The dotted gray line marks Table~\ref{S-tab:small-cluster} ($\tau = 1$); the dotted red line marks the Hopf bifurcation at $\tauH \approx 3.288$, where a complex pair crosses into the right half-plane with nonzero frequency.
(Near $\tau = 1$ the three slowest eigenvalues nearly coincide; this is where the optimization that produced Table~\ref{S-tab:small-cluster} placed it, since it maximized the stability margin.)}
\label{S-fig:hopf}
\end{figure}

The small-cluster theory is the leading order of an expansion in the cluster frequency $\fU$, and it describes the frequency-first examples quantitatively only when their clusters are small.
For instance, in Table~\ref{tab:moderate-cluster} the driver on its own would be declining at the equilibrium pivot frequency ($\pA = 0.348$ is above $\pA^* = 0.343$, where $\grow(\pA) = -1.8\e{-3}$); it persists because of recycling, recombination between the reservoir and $c$-carrying haplotypes, the $\Kregen\Rres$ term in \eq{S-minimal}.
In nearly all of the 68 stable three-locus equilibria that we recomputed (the exceptions are a few points optimized in the small-cluster limit, which have two slow variables), the slow dynamics are three-dimensional, spanned by the pivot frequency $\pA$, the reservoir frequency $\Rres$, and the driver frequency $\ydrv$ [numerical].
Let $\Jslow$ be the exact $3\times3$ Jacobian of these slow variables, and $\mu^3 + a_1\mu^2 + a_2\mu + a_3$ its characteristic polynomial, so that the slow modes are stable when $a_1 > 0$, $a_3 > 0$, and $a_1a_2 > a_3$.
Along a $\tau$-family, the last two conditions take the form
\begin{equation}
a_3 = \fU(\alpha_0 + \alpha_1\fU), \qquad a_1a_2 - a_3 = \fU(\beta_0 + \beta_1\fU),
\end{equation}
up to higher orders in $\fU$.
The leading coefficient of the first is
\begin{equation}
\alpha_0 = |\grow'(\pA^*)|\,|\Jslow_{\Rres\Rres}|\,\pA(1-\pA)\,\bgsel/\fU,
\end{equation}
which is exact as $\fU \to 0$, because $a_3$ is minus the product of the three slow eigenvalues: the slow pair contributes $-\hat\freq_{\clset}\push\grow' = -\pA(1-\pA)\bgsel\grow'$, and the third tends to $\Jslow_{\Rres\Rres}$, the eigenvalue of $B_{\rm res}$ closest to zero.
For a nearly neutral reservoir $\Jslow_{\Rres\Rres}$ reduces to the average growth rate $\eres$ of \eq{S-minimal}, but in general it is larger, by about $\pA(1-\pA)\Delta_R^2/\rr_1$; for the branch through Table~\ref{S-tab:small-cluster} it is $-0.00549$, while $\eres = -0.00720$.
Since $\bgsel \propto \fU$ along the family, $\alpha_0$ is constant.
The relative error of the leading-order expression grows linearly with $\fU$: at $\tau = 10^{-3}$ it is about 0.1\% for six of the seven frequency-first three-locus examples, but 11\% for Table~\ref{tab:moderate-cluster}, whose net push per unit cluster frequency is about 70 times smaller than in Table~\ref{S-tab:small-cluster}.
The sign of $\alpha_0$ is the sign of $\bgsel$, and $\alpha_0 > 0$ is the condition $\grow'\push < 0$, i.e., that the loop is negative.
The leading coefficient of the second follows from the entries of $\Jslow$ that are of order one ($\Jslow_{\pA\Rres}$, $\Jslow_{\pA\ydrv}$, $\Jslow_{\Rres\Rres}$, $\Jslow_{\Rres\ydrv}$) and of order $\fU$ (the rest):
\begin{equation}
\beta_0\fU = \Jslow_{\pA\Rres}\Jslow_{\Rres\ydrv}\Jslow_{\ydrv\pA} + \Jslow_{\Rres\Rres}\left(\Jslow_{\pA\Rres}\Jslow_{\Rres\pA} + \Jslow_{\Rres\ydrv}\Jslow_{\ydrv\Rres}\right) - \Jslow_{\Rres\Rres}^2\left(\Jslow_{\pA\pA} + \Jslow_{\ydrv\ydrv}\right),
\end{equation}
where, to leading order, $\Jslow_{\ydrv\pA} = \grow'\ydrv$, $\Jslow_{\Rres\ydrv} = \rr_2$, and $\Jslow_{\ydrv\Rres} = \Kregen\ydrv$.
Its positive first term is the lagged push of the reservoir, which requires $\Delta_R = \Jslow_{\pA\Rres}/[\pA(1-\pA)] < 0$.
Numerically, $\alpha_1 > 0$ and $\beta_1 < 0$ in all four examples of Table~\ref{S-tab:windows}, so the stable window along the family is
\begin{equation}
\max\left(0, -\alpha_0/\alpha_1\right) < \fU < \beta_0/|\beta_1|.
\end{equation}
When $\bgsel > 0$ (so that $\Gpush > 1$) the window starts at the background line, $\fU = 0$; when $\bgsel < 0$ it starts at a fold (saddle-node bifurcation), where $a_3$ changes sign.
In both cases, it ends at a Hopf bifurcation, where $a_1a_2 - a_3$ changes sign.
So the sign of $\bgsel$ is not a structural feature of the mechanism: it is the sign of the net push.
Table~\ref{tab:moderate-cluster} is of the first kind: scaling its cluster, the equilibrium stays stable all the way down to $\fU \to 0$, and loses stability in a Hopf bifurcation at $\fU \approx 1.9\%$.
Table~\ref{S-tab:large-cluster} is of the second kind: background selection favors $A$ ($\bgsel < 0$) and the net push of the cluster favors $a$ ($\Gpush < 1$), so the branch leaves the background line as a saddle and becomes stable only after a fold; the equilibrium sits just above the fold, so its basin of attraction is tiny.
Coefficients fitted at small $\fU$ capture the windows qualitatively but underestimate them in every example (Table~\ref{S-tab:windows}).

\begin{table}[ht]
\centering
\caption{\textbf{The expansion in the cluster frequency captures the stable windows qualitatively, but underestimates them.}
Windows of cluster frequency $\fU$ with stable equilibria along the $\tau$-family through each example.
Predicted windows use the coefficients $\alpha_0,\alpha_1,\beta_0,\beta_1$ estimated from the three slowest eigenvalues at $\tau = 0.01$ and $0.05$.
Actual windows were found with the exact Routh--Hurwitz test on a grid of spacing $5\e{-4}$ in $\tau$, with each edge refined by bisection.}
\label{S-tab:windows}
\small
\begin{tabular}{lccc}
\toprule
example & sign of $\bgsel$ & predicted window & actual window \\
\midrule
Table~\ref{S-tab:small-cluster} & $+$ & 0--0.33\% & 0--0.43\% \\
Table~\ref{tab:moderate-cluster} & $+$ & 0--1.74\% & 0--1.90\% \\
Table~\ref{S-tab:large-cluster} & $-$ & 2.93--3.16\% & 3.06--3.39\% \\
$\rr_2 \approx 0.0225$ (Appendix~\ref{app:data}) & $-$ & 1.27--1.54\% & 1.33--1.77\% \\
\bottomrule
\end{tabular}
\end{table}

In terms of \eq{S-two-groups}, the three frequency-first examples that we analyzed in detail sit close to the edge $\Gpush = 1$ of the wedge: at the fitnesses of their branches as $\tau \to 0$, $\Gpush = 1.03$, $1.002$, and $0.84$ for Tables~\ref{S-tab:small-cluster}, \ref{tab:moderate-cluster}, and \ref{S-tab:large-cluster} (Fig.~\ref{S-fig:two-numbers}).
At $\Gpush = 1$ the net push vanishes, so in these examples the net push is a small residual of the opposing pushes of the parts, less than 1\% of the offshoot's push in Tables~\ref{S-tab:small-cluster} and \ref{tab:moderate-cluster}, and 9\% in Table~\ref{S-tab:large-cluster}, where it has the opposite sign.
This made the mechanism look finely tuned, but it is not a requirement: the examples constructed from the fitnesses have $\Gpush = 3.5$ (the example of the main text) and $1.46$ (Table~\ref{S-tab:moderate-fitnesses}).
Part of the reason is how the frequency-first examples were found: the cluster frequency at which stability is lost is largest where the net push vanishes (Section~\ref{S-si:theory}), so a search that rewards large clusters is drawn toward $\Gpush = 1$.
(This does not explain why Table~\ref{S-tab:small-cluster}, which was found by maximizing the stability margin, is also close to $\Gpush = 1$.)

Table~\ref{tab:moderate-cluster} lies on a path of stable equilibria that runs from Table~\ref{S-tab:small-cluster} to Table~\ref{S-tab:large-cluster}, computed by numerical continuation in haplotype-frequency space, re-solving the fitnesses at each step and checking the leading eigenvalue (at most $-4.9\e{-7}$ along the 1274-step path).
55 vertices of that path, including Tables~\ref{S-tab:small-cluster} and \ref{tab:moderate-cluster}, were certified in exact arithmetic, as were 19 points on the short straight segment (linear in the frequencies and in $\rr_2$, and changing no haplotype frequency by more than 0.03\%) that joins its last vertex to Table~\ref{S-tab:large-cluster}; the stretches between these points were only checked numerically.
Along the path the sign of $\bgsel$ changes several times, while the signs of all the fitness effects, of each part's push on the pivot, and of the pairwise linkage disequilibria stay the same.
We have not checked whether the examples constructed from the fitnesses are connected to this path.

Table~\ref{S-tab:large-cluster} gives a third frequency-first example, at the end of the path.
Its exact frequencies are in Appendix~\ref{app:data} (``Background favors $A$''), and its eigenvalues are $-1.505$, $-1.111$, $-1.009$, $-0.117$, $-7.56\e{-4}$, and $-5.76\e{-4} \pm 2.2\e{-5}i$.

\begin{table}[ht]
\centering
\caption{\textbf{A stable three-locus polymorphism with a large cluster, but a tiny basin of attraction.}
As Table~\ref{tab:moderate-cluster}, but with $\rr_2 = (67905/964211)\,\rr_1 \approx 0.0704\,\rr_1$.
Allele frequencies are $\pA = 0.3593$ ($A$), $0.03024$ ($b$), and $2.466\e{-3}$ ($c$); the cluster has total frequency $\fU = 0.0310$, and every haplotype has frequency at least $3.1\e{-4}$.
Here $\bgsel < 0$, and the equilibrium sits just above a fold (saddle-node) bifurcation.
Stability verified in exact arithmetic.}
\label{S-tab:large-cluster}
\small
\begin{tabular}{llrr}
\toprule
role & haplotype & frequency $\gnum{\freq}{i}$ & fitness $\gnum{\fit}{i}$ \\
\midrule
background & $ABC$ & 0.348198 & 0 \\
           & $aBC$ & 0.620777 & $-8.59433\e{-5}$ \\
reservoir  & $AbC$ & 0.0101331 & $-0.0162095$ \\
           & $abC$ & 0.0184261 & $+0.00251019$ \\
driver     & $Abc$ & $5.07711\e{-4}$ & $-0.122642$ \\
           & $abc$ & $1.17272\e{-3}$ & $+0.149288$ \\
offshoot   & $ABc$ & $4.74168\e{-4}$ & $+0.347553$ \\
           & $aBc$ & $3.11045\e{-4}$ & $-0.893850$ \\
\bottomrule
\end{tabular}
\end{table}

\begin{table}[ht]
\centering
\caption{\textbf{A stable three-locus polymorphism found by the frequency-first search, with a small cluster.}
Haplotype frequencies and Malthusian fitnesses (in units of $\rr_1$) at a stable equilibrium with $\rr_2 = \rr_1/10$; the frequencies are exact rationals rounded to six significant figures, and the fitnesses are computed exactly from them by \eq{eqfitness}.
The cluster has total frequency $\fU = 1.31\e{-3}$.
This example is the starting point for the family of equilibria, limit cycles, and chaos of the main text.
Stability verified in exact arithmetic (Appendix~\ref{app:verification}).}
\label{S-tab:small-cluster}
\small
\begin{tabular}{llrr}
\toprule
role & haplotype & frequency $\gnum{\freq}{i}$ & fitness $\gnum{\fit}{i}$ \\
\midrule
background & $ABC$ & 0.310631 & 0 \\
           & $aBC$ & 0.688057 & $+1.33065\e{-6}$ \\
reservoir  & $AbC$ & $3.47726\e{-4}$ & $-0.0698288$ \\
           & $abC$ & $8.45800\e{-4}$ & $+0.0210811$ \\
driver     & $Abc$ & $7.79820\e{-6}$ & $-1.47686$ \\
           & $abc$ & $5.67943\e{-5}$ & $+0.316244$ \\
offshoot   & $ABc$ & $4.95953\e{-5}$ & $+0.687087$ \\
           & $aBc$ & $4.39850\e{-6}$ & $-9.21243$ \\
\bottomrule
\end{tabular}
\end{table}

\section{Robustness of the stable equilibria}
\label{S-si:robustness}

This section collects the evidence that the stable equilibria are not knife-edge cases: how much all their fitnesses can be changed at once, how large perturbations of the frequencies they withstand, which recombination rates allow them, and whether they survive other recombination schemes and discrete generations.

To test how finely tuned the examples are, we multiplied every fitness by an independent random factor $1 + \pert u$, with $u$ uniform on $[-1,1]$ ($\fit_{ABC} = 0$ stays 0), re-solved for the equilibrium by Newton's method from the unperturbed one (in double precision in log coordinates, then at 40 digits), and checked that it is interior, that the cluster has not collapsed, and that all eigenvalues of the restricted Jacobian, computed at 40 digits, have negative real parts.
Table~\ref{S-tab:robustness} gives the fraction of 200 such changes that leave the equilibrium stable, for a grid of sizes $\pert$ [numerical].
These are random changes, not worst cases: a change in a particular direction can destabilize an equilibrium at smaller $\pert$.
Relative changes leave the small fitness $\bgsel$ small, which is appropriate, since $\bgsel$ only sets the size of the cluster, and any $\bgsel$ between zero and the Hopf point gives a stable equilibrium.
The example of the main text, which lies in the middle of its window, survives all 200 random changes of 1\%.
The frequency-first examples are less robust, as expected from their position close to the edge $\Gpush = 1$ of the stable region (Section~\ref{S-si:search}), and the two least robust ones, the example in which background selection favors $A$ (Table~\ref{S-tab:large-cluster}) and the example with $\rr_2 = 0.3\,\rr_1$, are destabilized by most changes of 0.01\%.

\begin{table}[ht]
\centering
\caption{\textbf{Most stable equilibria survive random changes of all fitnesses by 0.05--1\%.}
Percentage of 200 random changes of all fitnesses (each multiplied by $1 + \pert u$, $u$ uniform on $[-1,1]$) after which the recomputed equilibrium is stable, for each example of Table~\ref{tab:examples} and each size $\pert$; blank entries were not computed (the scan stopped once fewer than half were stable, and the column $\pert = 1\%$ was then computed separately).
All results numerical.}
\label{S-tab:robustness}
\small
\setlength{\tabcolsep}{4pt}
\begin{tabular}{lrrrrrrrrrrr}
\toprule
& \multicolumn{11}{c}{size $\pert$ of the random changes} \\
example & 0.01\% & 0.02\% & 0.05\% & 0.1\% & 0.2\% & 0.5\% & 1\% & 2\% & 5\% & 10\% & 20\% \\
\midrule
example of Table~\ref{tab:example} & 100 & 100 & 100 & 100 & 100 & 100 & 100 & 98 & 47 &  &  \\
moderate fitnesses & 100 & 100 & 100 & 100 & 100 & 90 & 69 & 50 & 20 &  &  \\
equal crossover rates & 100 & 99.5 & 70 & 58 & 52 & 38 & 16 &  &  &  &  \\
small cluster & 100 & 100 & 100 & 99.5 & 88 & 64 & 54 & 33 &  &  &  \\
moderate frequencies & 100 & 100 & 100 & 96 & 82 & 62 & 59 & 50 & 38 &  &  \\
largest cluster & 100 & 100 & 100 & 100 & 100 & 100 & 95 & 70 & 61 & 62 & 45 \\
background favors $A$ & 34 &  &  &  &  &  & 0 &  &  &  &  \\
$\rr_2 = 0.3\,\rr_1$ & 11 &  &  &  &  &  & 0 &  &  &  &  \\
\bottomrule
\end{tabular}
\end{table}

To check basins, we integrated the full model in log-frequency coordinates, evaluating the recombination terms with log-sum-exp so that haplotypes far below the double-precision range are handled correctly (Radau, relative tolerance $10^{-10}$), for more than 13 times the decay time of the slowest mode.
We used two kinds of perturbation: shifting $\pA$ on the background (moving frequency between $ABC$ and $aBC$), and multiplying all six cluster frequencies by a common factor at fixed $\pA$ (adjusting the two background frequencies).

For the member of the main text's family with $\bgsel = 10^{-7}$ (cluster frequency $3.95\e{-5}$; integration time $3\e{6}$), shifts of $\pm 10^{-4}$, $\pm 2\e{-4}$, $\pm 3\e{-4}$, $\pm 5\e{-4}$, $\pm 7\e{-4}$, and $\pm 10^{-3}$ and factors from 0.01 to 30 all return to the equilibrium, with every haplotype frequency within a relative $10^{-8}$ of its equilibrium value at the end.
Along the way the cluster frequency falls to a minimum of 0.58 and 0.51 times its equilibrium value for shifts of $-10^{-4}$ and $+10^{-4}$, 0.14 and 0.065 for $-3\e{-4}$ and $+3\e{-4}$, 0.017 and $1.9\e{-3}$ for $-5\e{-4}$ and $+5\e{-4}$, $1.0\e{-3}$ and $1.4\e{-5}$ for $-7\e{-4}$ and $+7\e{-4}$, and $5.6\e{-6}$ and $3.3\e{-9}$ for $-10^{-3}$ and $+10^{-3}$; for factors of 5, 10, and 30 the minimum is 0.13, 0.022, and $1.4\e{-3}$ times the equilibrium value [numerical].

For the example with moderate fitnesses (Table~\ref{S-tab:moderate-fitnesses}; integration time $4\e{5}$), shifts of $\pm 5\e{-4}$, $\pm 1\e{-3}$, $\pm 1.5\e{-3}$, $\pm 2\e{-3}$, $-2.5\e{-3}$, and $+3\e{-3}$ decay, as does multiplying all cluster frequencies by 0.25, 0.3, 0.5, 0.7, 1.3, 1.5, 1.7, 2, 2.5, or 2.75; along these trajectories the cluster frequency never falls below 0.22 times its equilibrium value.
Shifts of $-3\e{-3}$, $+3.5\e{-3}$, and $\pm 4\e{-3}$, and factors of 0.1, 0.2, and 3, instead make the cluster frequency fall by more than six orders of magnitude (to below $10^{-8}$), after which, in the deterministic model, the offshoot haplotype $ABc$ sweeps to fixation [numerical].

For Table~\ref{S-tab:small-cluster}, we checked by direct integration that perturbations of relative size $10^{-4}$ to $10^{-2}$ decay.
For Table~\ref{tab:moderate-cluster}, shifting $\pA$ on the background by between $-4\e{-3}$ and $+7\e{-3}$ decays, as does multiplying all cluster frequencies by a factor between 0.3 and 1.8, with the two background frequencies adjusted either to keep $\pA$ fixed or in proportion to their own frequencies; the cluster frequency then never falls below $1/300$ of its equilibrium value.
For shifts of $-5\e{-3}$ or $+1\e{-2}$, or factors of 1.85 or more, the cluster frequency instead falls by $10^{15}$ to more than $10^{100}$ before it slowly recovers, which in any finite population means that the cluster is lost.
How the perturbation is compensated matters: a twofold increase of the cluster decays if the added frequency is taken entirely from $aBC$, while a twofold decrease leads to loss of the cluster if the freed frequency goes entirely to $ABC$.
For Table~\ref{S-tab:large-cluster}, which lies close to a fold, only much smaller perturbations decay (shifting $\pA$ by $5\e{-6}$ decays, while $+2\e{-5}$ leads to loss of the cluster).
In the frequency-first examples the linearized dynamics are strongly non-normal, so even perturbations that eventually decay can be transiently amplified by factors of 30--300 [numerical; not rechecked for the example of the main text].

For the comparison of Table~\ref{tab:examples}, we perturbed all eight equilibrium haplotype frequencies at once: each was multiplied by an independent log-normal factor $e^{\pert Z}$, with $Z$ standard normal, and the frequencies were renormalized.
We then integrated the full model in log coordinates (Radau, relative tolerance $10^{-8}$) until every log frequency came within $\min(10^{-4}, \pert/10)$ of its equilibrium value, well inside the linear regime (the trajectory returned), or the cluster frequency fell below $10^{-3}$ times its equilibrium value (in any finite population the cluster would then be lost), or 60 decay times of the slowest mode had passed.
For each $\pert$ on the grid 0.001\%, 0.002\%, 0.005\%, 0.01\%, \dots, we drew 20 perturbations, stopping the scan at the first one that did not return; the table gives the largest $\pert$ at which all 20 returned.
Failures came early, within about one period of the oscillation, when the perturbation shifted $\pA$ far enough that the cluster collapsed before $\pA$ came back below the threshold; one perturbation of the example with the largest cluster, at $\pert = 5\%$, instead neither returned nor lost the cluster within the allotted time.
For the example with equal crossover rates the scan was split: all 20 perturbations returned at $\pert = 0.001\%$ and at $0.005\%$ (0.002\% was not completed), and one did not at $0.01\%$ [numerical].

For the limit cycle of Table~\ref{tab:cycle}, the main text's fractions of trajectories that reach the cycle after a log-normal perturbation of the equilibrium frequencies were estimated from 50, 100, and 50 samples for standard deviations of 1\%, 2\%, and 5\%.

With moderate numbers (every haplotype frequency at least $10^{-6}$ and every fitness at most $10\,\rr_1$ in magnitude), the frequency-first search found stable equilibria only for $\rr_2/\rr_1$ between 0.02 and 0.13 and at 0.3 (see below).
But tight linkage is not required.
In the nearly-neutral-reservoir limit, a family like that of the main text, with the reservoir's two fitnesses free, has a stable window for any $\rr_2/\rr_1 < (1+\sqrt5)/2 \approx 1.62$ (Section~\ref{S-si:theory}).
Using this, we constructed and certified stable equilibria with $\rr_2 = \rr_1$ (Table~\ref{tab:examples}) and with $\rr_2 = 1.25\,\rr_1$ (Appendix~\ref{app:data}).
They are extreme (haplotype frequencies down to $10^{-11}$ and $3\e{-16}$), so unequal recombination rates make stable equilibria much easier to find, and allow far less extreme ones, but they are not necessary.
In the opposite limit of very tight linkage, stable equilibria persist down to at least $\rr_2/\rr_1 = 10^{-4}$, with all slow rates proportional to $\rr_2$ (below).
All 68 stable three-locus equilibria from the frequency-first searches that we recomputed are stable in exact arithmetic (frequencies as stored, fitnesses recomputed exactly).
The 19 of them with every haplotype frequency at least $10^{-6}$ and every fitness smaller than $10\,\rr_1$ in magnitude have $\rr_2/\rr_1$ between 0.020 and 0.13, except for two at $\rr_2/\rr_1 = 0.3$.
Continuing Table~\ref{S-tab:small-cluster} to smaller $\rr_2$ while maximizing the stability margin, the leading eigenvalue was $-2.4\e{-4}$ at $\rr_2/\rr_1 = 0.01$, $-2.8\e{-5}$ at $10^{-3}$, and $-2.9\e{-6}$ at $10^{-4}$, scaling as $-0.029\,\rr_2$ (each computed point verified in exact arithmetic); along this continuation the driver and reservoir fitnesses and $\bgsel$ are proportional to $\rr_2$, so that the slow problem becomes independent of $\rr_2$ once time is measured in units of $1/\rr_2$ (Section~\ref{S-si:theory}).
Continuing to larger $\rr_2$, the stable points needed increasingly extreme values (at $\rr_2/\rr_1 = 0.5$, rarest haplotype frequencies $\sim 10^{-10}$ and fitness magnitudes $\sim 10^6\,\rr_1$), and the frequency-first searches found no stable equilibria with $\rr_2 \ge \rr_1$, although these searches were limited.

The frequency-first stable equilibria that we tested persist with double crossovers, up to at least 30\% of the single-crossover rate $\rr_1$ (we have not checked this for the fitness-first examples) [numerical].
In the discrete-generation model with fitnesses $1 + \alpha\gnum{\fit}{i}$ and crossover probabilities $\alpha \rr_1$ and $\alpha \rr_2$ in the two intervals, with selection followed by recombination, we followed the equilibrium of Table~\ref{S-tab:small-cluster} as a fixed point from $\alpha = 10^{-7}$ upward, at 50-digit precision.
It stays interior, and is stable for $\alpha < 1.178\e{-3}$, where a complex pair of multipliers leaves the unit circle (a Neimark--Sacker bifurcation, the discrete-time counterpart of the Hopf bifurcation that gives the main text's limit cycle; \citealp{Kuznetsov2004}).
Just beyond it, trajectories near the fixed point converge to an attracting closed invariant curve whose amplitude grows as the square root of the distance from the bifurcation, so the discrete model has stable oscillations as well [numerical].
\section{The limit cycle}
\label{S-si:cycle}

The main text proves the existence and stability of the limit cycle of Table~\ref{tab:cycle} directly (Appendix~\ref{app:verification}); here we prove that it arises in a supercritical Hopf bifurcation, and give the numerical details.

Along the $\tau$-family through Table~\ref{S-tab:small-cluster} (Section~\ref{S-si:search}), a complex pair of eigenvalues crosses the imaginary axis at $\tauH = 3.2884047213384\ldots$.
To show that this is a supercritical Hopf bifurcation, we need three facts at $\tau = \tauH$: exactly one pair of eigenvalues is on the imaginary axis while all the others are stable; the pair crosses with nonzero speed; and the nonlinear terms are stabilizing.
Along the family, the fitnesses and the Jacobian are rational functions of $\tau$, so after clearing denominators we computed the characteristic polynomial $\sum_k a_k(\tau)\mu^{7-k}$ and its Hurwitz determinants $\Delta_1(\tau), \dots, \Delta_6(\tau)$ as exact polynomials.
On $[3.28, 3.30]$, $a_7$ and $\Delta_1,\dots,\Delta_5$ have no real roots and are positive, and $\Delta_6$ has exactly one root, $\tauH$ (enclosed to $\pm 2\e{-60}$), where it is simple and changes sign from positive to negative.
By the criterion of \citet{Liu1994}, exactly one pair of eigenvalues crosses the imaginary axis at $\tauH$, transversally, with all others in the left half-plane; the eigenvalues there are $\pm 0.0039675\,i$, corresponding to a period of 1584.
We then enclosed the critical eigenvectors in ball arithmetic \citep{Johansson2017} using a Krawczyk-type test \citep{Krawczyk1969}, and evaluated the first Lyapunov coefficient by the standard formula \citep[][Ch.~3 and 5]{Kuznetsov2004}, in the coordinates $(\gnum{\freq}{i})_{\gen i \ne ABc}$, with the right eigenvector $q$ normalized to unit Euclidean length and the left eigenvector $\tilde q$ to $\langle \tilde q, q\rangle = 1$.
This gives $l_1 = -27066.10\ldots$ with a rigorous error bound of order $10^{-38}$ (its magnitude, but not its sign, depends on the coordinates and normalization).
Since $l_1 < 0$, the bifurcation is supercritical: for $\tau$ slightly above $\tauH$, the model has an orbitally asymptotically stable limit cycle at fixed, constant fitnesses.

For the Newton shooting of Appendix~\ref{app:verification}, the variational equations were integrated by an 8th-order Runge--Kutta method (relative tolerance $10^{-12}$).

\section{The chaotic attractor: route, return map, Lyapunov exponents, mechanism, and proof}
\label{S-si:chaos}

Everything in this section is numerical, except the proof of chaos in the last paragraphs.
It gives the route to chaos in detail, the return map, the Lyapunov exponents and how they were computed, the mechanism that stretches nearby trajectories apart, how thin the chaotic parameter set is, and the proof that the dynamics are chaotic.

Along the $\tau$-family through Table~\ref{S-tab:small-cluster}, the period of the cycle lengthens slowly, from 1584 at the Hopf bifurcation to 1701 at $\tau - \tauH = 1.25$.
At $\tau - \tauH = 1.3494$ a Floquet multiplier passes through $-1$, and at $2.0928$ the cycle doubles again, to period 4; this branch does not double further, and disappears in a fold between 2.146 and 2.147.
Meanwhile, a second period-4 orbit appears in a fold near $\tau - \tauH = 2.1416$ and doubles to period 8 at $2.1443290$, 16 at $2.1454634$, 32 at $2.1457398$, and 64 at $2.1458006$, accumulating at $\tau - \tauH \approx 2.14582$ (Fig.~\ref{fig:chaos}B).
The widest periodic windows in the chaotic range are a period-5 window from 2.1893 to 2.1918 and a period-3 window from 2.2032 to 2.2425; in a scan of 686 values of $\tau - \tauH$ between the accumulation point and the boundary crisis, 50\% were clearly chaotic and 36\% periodic, and the rest could not be resolved.

After the first period doubling, the period of the doubled cycle grows from 3524 at $\tau - \tauH = 1.5$ to 4920 at $2.0$.
Within the period-3 window (2.2032 to 2.2425) the orbit doubles to period 6 and back more than once before the window ends in a crisis; many of the unresolved points of the scan are slowly converging orbits inside this window.
Just beyond the boundary crisis at $\tau - \tauH \approx 2.262$ there is a narrow window, from 2.2632 to 2.2635, with a stable period-4 orbit.
Beyond the crisis, trajectories behave chaotically for a long time (of order $3\e{5}$ time units at $\tau - \tauH = 2.263$) before leaving the interior.
Some then go to fixation of $ABc$, while in the others the whole cluster first becomes vanishingly rare (frequencies below $10^{-20}$, so in a finite population it would be lost) and, in the deterministic model, later regrows and $abc$ goes to fixation.
Just past the crisis the two outcomes are about equally common (13 and 11 of 24 trajectories at $\tau - \tauH = 2.263$); further from it, fixation of $ABc$ dominates (all 8 at 2.28).

Each time the offshoot haplotype $ABc$ reaches a minimum relative to the background haplotype $ABC$, we record the depth $v$ of the minimum.
Since the whole cluster rises and falls together, $v$ measures how close the cluster came to being lost in that oscillation; a simple cycle gives a single value of $v$, a cycle that alternates between a shallow and a deep oscillation gives two values, and so on.
This Poincar\'e section (local minima of $\log(\freq_{ABc}/\freq_{ABC})$) is crossed transversally once per oscillation everywhere on the attractor, so successive depths define a return map, from the depth of one oscillation to the depth of the next.
Successive depths fall close to a single one-humped curve (Fig.~\ref{fig:chaos}D).
At the unstable period-1 orbit embedded in the attractor of Table~\ref{tab:chaos}, the nontrivial Floquet multipliers are $-2.34$, $-0.049$, and four with modulus below $10^{-14}$, so the return map is effectively two-dimensional, but nearly one-dimensional.
The second dimension shows up on close inspection: the steep branch of the curve consists of two thin strands.
(For the longer periodic orbits embedded in the attractor, the second Floquet multiplier is much smaller than for the period-1 orbit.)

As one-dimensional evidence for a horseshoe, we looked for two intervals $J_1$, $J_2$ of $v$, on either side of the maximum of the return map, such that the second-return map takes each across $J_1 \cup J_2$.
For a one-dimensional map, such intervals would give a ``horseshoe'', implying chaotic dynamics on an invariant set with topological entropy at least $\tfrac12\ln 2$ per oscillation.
At $\tau - \tauH = 2.2$, 2.25, and 2.26, the endpoints of $J_1$ and $J_2$ themselves are mapped beyond the ends of $J_1 \cup J_2$ (re-integrating the endpoints at relative tolerance $10^{-13}$), with margins of 0.24--0.26 in $v$ at 2.2 and 0.58--1.0 at 2.25 and 2.26.
At 2.18 this endpoint test fails (margins $-0.008$ and $-0.004$), because the second image of the maximum lands just above the preimage of the fixed point.
There, the deepest oscillations follow oscillations of depth $v \approx -0.85$ rather than the shallowest ones, and the intervals are still stretched across $J_1 \cup J_2$ by way of this second, shallow turning point on the steep branch, where the map is visibly two-dimensional, but with a margin of only about 0.03 (judged from about 4700 successive returns).
Because the return map is two-dimensional, even the wide margins are evidence for a horseshoe, not a proof; we prove chaos by a different route at the end of this section.

Appendix~\ref{app:verification} describes the integrator (a compiled 8th-order Runge--Kutta method in additive log-ratio coordinates, with analytic Jacobian and variational equations), the computation of Lyapunov exponents by periodic re-orthonormalization of tangent vectors \citep{Benettin1980}, with standard errors from block averages, and the runs behind the value of $\lambda_1$ for Table~\ref{tab:chaos}; here we give further details and checks.
The compiled integrator agrees with our other implementations to $2\e{-13}$.
Its step-size control must include the tangent vectors: with control on the state alone, $\lambda_1$ was overestimated by two to three orders of magnitude.
The mean time between oscillations is about 2550.
Two nearby trajectories integrated in quadruple precision separate at the rate $\lambda_1$, and double-precision trajectories follow the quadruple-precision one until their separation becomes of order one, after $1.5$--$2\e{5}$ time units, as expected.
The full spectrum at $\tau - \tauH = 2.2$ (below) gives the Kaplan--Yorke dimension $2 + \lambda_1/|\lambda_3| = 2.035$ (2.05 for Table~\ref{tab:chaos}).

On the attractor the system is only mildly stiff (the most negative eigenvalue is about $-9.6$, so explicit integrators run near their stability limit).
Periodic orbits and their bifurcations were located by Newton shooting, with monodromy matrices computed as products over segments of the orbit to avoid underflow.
In the chaotic parts of the scan, $\lambda_1$ is mostly (5th--95th percentiles) between $0.6\e{-4}$ and $1.7\e{-4}$ per unit time, or 0.16--0.57 per oscillation (median 0.34), since the time between oscillations also varies.
For the full spectrum the re-orthonormalization must be frequent: if it is done every $\Delta t$ time units, rounding error hides any exponent below about $\ln(10^{-16})/\Delta t \approx -36/\Delta t$, so we used $\Delta t = 1$.
At $\tau - \tauH = 2.2$ this gives, per unit time, $\lambda_1 = (0.92 \pm 0.17)\e{-4}$ from a run of $10^6$ time units (longer runs give $\lambda_1 = (0.97 \pm 0.02)\e{-4}$), $\lambda_2 = (-0.01 \pm 0.10)\e{-4}$ (the direction of the flow, where the exponent is zero), $\lambda_3 = -2.77\e{-3}$, $\lambda_4 = -4.73\e{-2}$, and $\lambda_5, \lambda_6, \lambda_7 = -1.043$, $-2.363$, $-9.570$.
The exponents sum to $-13.027$, which equals the time average of the trace of the Jacobian along the attractor, as it must.
For Table~\ref{tab:chaos}, $\lambda_3 = -2.50\e{-3}$.
Estimates of $\lambda_1$ from runs of $10^6$ time units fluctuate by about 10\%, which is why the main-text value comes from much longer runs (about $9\e{7}$ time units in total, with relative tolerances $10^{-10}$ to $10^{-16}$ depending on the integrator).
Short runs started from a fresh tangent vector are biased by its initial alignment.
An independent implementation (SciPy LSODA, relative tolerance $10^{-11}$; a two-trajectory estimate with renormalization every 2000 time units over $10^6$ time units, after discarding a transient of $3\e{5}$) gives $\lambda_1 = (1.52 \pm 0.05)\e{-4}$ for Table~\ref{tab:chaos}, about two standard deviations high given the run-to-run scatter at that length (about $\pm 0.1\e{-4}$), while the same code applied to the limit cycle of Table~\ref{tab:cycle} gives $(0.02 \pm 0.04)\e{-4}$, as it should.
The scan found no periodic window at $\tau - \tauH = 2.18$ itself; the nearest are narrow windows of periods 7 and 14, about 0.001 away.

On each oscillation, the trajectory spirals out from the unstable interior equilibrium, and then the whole cluster shrinks together, toward the background edge where $b$ and $c$ are absent, before recovering (\fig{chaotic-attractor}A,B; panels A and B are Fig.~\ref{fig:attractor} of the main text).
For the fitnesses of Table~\ref{tab:chaos}, the cluster frequency falls by up to a factor of about $e^{5.5}$ below its equilibrium value (deeper excursions occur further along the family).
Near that edge, the cluster is effectively a rare mutant on the background, and whether it grows or shrinks depends on the pivot frequency, exactly as in the main text's simple example: the edge is attracting (the cluster shrinks) for $\pA$ above a threshold near 0.3095, and repelling (the cluster grows) below it.
The deepest oscillations pass by the edge at $\pA \approx 0.3092$--$0.3093$, just below the threshold, where the cluster's growth rate is nearly zero.
There, small differences in where the trajectory arrives translate into large differences in how long the cluster lingers near loss and how deep the oscillation gets, which is the stretching that produces the hump in the return map (\fig{chaotic-attractor}C).
Because the pivot alleles are nearly neutral on the background ($\bgsel \approx 7\e{-6}$), $\pA$ drifts only very slowly while the cluster is rare, so the edge acts as a near-continuum of slow states rather than a single saddle point.
(In particular, the chaos does not come from a homoclinic orbit to the interior equilibrium, a classic route to chaos in three-dimensional flows: trajectories never come closer to it than about 0.08 in log-frequency coordinates.)
Along the chaotic trajectory, the pivot frequency stays between 0.305 and 0.322 and all haplotypes remain present.

\begin{figure}[tp]
\centering
\includegraphics[width=\textwidth]{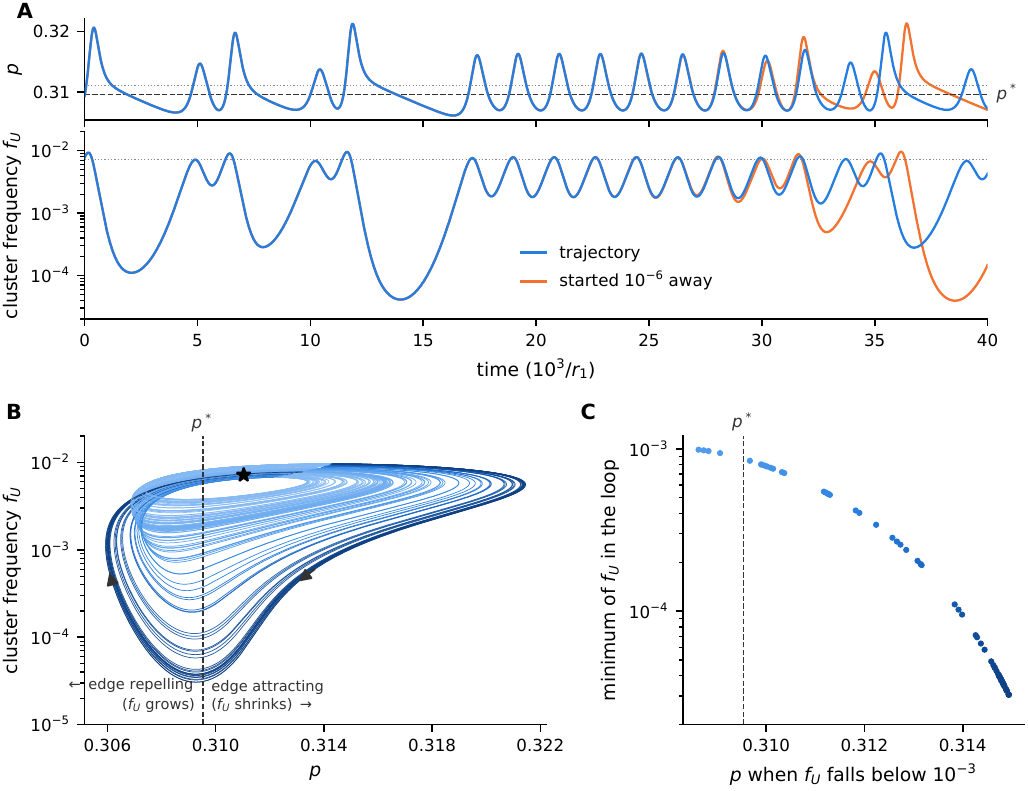}
\caption{\textbf{On the chaotic attractor, the cluster repeatedly comes close to being lost, by an amount that is unpredictable from one oscillation to the next.}
(A) Pivot allele frequency $\pA$ and cluster frequency $\fU$ (log scale) over 17 oscillations on the attractor (blue), together with a trajectory started a relative distance $10^{-6}$ away (orange).
The two are indistinguishable for 11 oscillations and then diverge.
Dotted lines show the values at the unstable interior equilibrium.
Dashed lines (all panels) show the threshold pivot frequency $\pA^*$ \eq{S-pstar}: a rare cluster shrinks if $\pA > \pA^*$, i.e., the edge where $b$ and $c$ are absent is attracting, and grows if $\pA < \pA^*$, where the edge is repelling.
(B) The attractor projected onto $\pA$ and $\fU$ (115 loops), with each loop colored by its minimum cluster frequency (darker is deeper, as in C); arrows show the direction of travel, and the star is the interior equilibrium.
The cluster shrinks while $\pA > \pA^*$, by up to a factor of $e^{5.5}$ below its equilibrium value; once it is rare, $\pA$ drifts down only slowly, at rate $\approx \pA(1-\pA)\bgsel$, and the cluster recovers after $\pA$ passes below $\pA^*$.
(C) Minimum cluster frequency in each loop against the pivot frequency at the moment $\fU$ falls below $10^{-3}$, for the 69 of 233 loops that go that low.
The depth of a loop is set by where it arrives near the edge: the further above $\pA^*$ the cluster becomes rare, the longer it keeps shrinking before $\pA$ drifts below $\pA^*$.
Fitnesses as in Table~\ref{tab:chaos} ($\rr_2 = \rr_1/10$, $\tau - \tauH = 2.18$), for which $\pA^* = 0.3095$.
The trajectory starts a relative distance $10^{-4}$ from the interior equilibrium, with the frequencies of haplotypes carrying $A$ lowered and those carrying $a$ raised (from about half of random directions at this distance, trajectories instead leave the interior within $3\e{4}$ time units); after a transient of $3\e{5}$ (in units of $1/\rr_1$) is discarded, A shows the next $4\e{4}$, B the next $3\e{5}$, and C the next $6\e{5}$.
All results numerical.}
\label{S-fig:chaotic-attractor}
\end{figure}

The chaotic parameter set is a thin slab: along the family, the entire chaotic range corresponds to changing $\fit_{aBc}$ by about $3\e{-4}$ (a relative change of $3\e{-5}$), the other cluster fitnesses by less than $10^{-4}$, and $\fit_{aBC}$ by about $1.5\e{-7}$.
Random relative perturbations of $10^{-6}$ to all fitnesses left the dynamics chaotic in all five of our tests, while perturbations of $10^{-5}$ landed in a periodic window in three of eight.
The attractor coexists with stable boundary states, so its basin of attraction is limited.

Changing $\rr_2$, with the fitnesses re-solved for the same equilibrium, shows the same interleaving of chaos and periodic windows as moving along the family, but where the windows fall depends on the point along the family.
At $\tau - \tauH = 2.2$, $\rr_2 = 0.098$, 0.099, and 0.102 give chaos, while $\rr_2 = 0.1005$ and 0.101 give period-3 orbits; at the point of Table~\ref{tab:chaos}, $\rr_2 = 0.1005$, 0.101, and 0.102 give chaos, while $\rr_2 = 0.098$ gives a period-4 orbit.

We did not prove the horseshoe directly.
A direct proof would rigorously enclose the second-return Poincar\'e map on two sets, each an interval in $v$ times a small ball in the contracting directions, and verify that each is stretched across both.
We tried this with the rigorous integrator used for the limit cycle, but the enclosures grew too quickly: interval enclosures of the Jacobian over a set overestimate it, and the strong stretching during each excursion amplifies the overestimate, so that even sets of width $10^{-7}$ along the unstable direction lose their enclosure within one oscillation, while the second-return map takes up to about $1.2\e{4}$ time units.
Carrying the unstable direction as a polynomial (below) solves this for small sets, but for sets of width of order 0.1 in $v$ we estimated that it would take of order $10^4$ core-hours or more.

Instead, we prove chaos with a chain of covering relations between tiny sets around an unstable periodic orbit and a homoclinic orbit to it.
The proof is for the point $\tau = 6923/1250$ ($\tau - \tauH = 2.25$; exact data in Appendix~\ref{app:data}), between the period-3 window and the boundary crisis, where the attractor is chaotic numerically (at exactly these fitnesses, a run of $4\e{6}$ time units after a transient gives $\lambda_1 = 1.28\e{-4}$ per unit time, and its last 200 returns show no period up to 64) and the one-dimensional test above has wide margins.
We integrate in additive log-ratio coordinates relative to $ABC$, and use the cross-section on which $\log(\freq_{ABc}/\freq_{ABC}) = -7.525$, crossed with the ratio increasing.
The unstable period-1 orbit has period 1833.04 and nontrivial Floquet multipliers $-2.426$, $-0.046$, and four of modulus below $10^{-12}$ (numerical).
A homoclinic orbit to it was computed by multiple shooting, with 26 points $q_0, \dots, q_{25}$ on the cross-section (mismatches at most $4.3\e{-12}$): it leaves the periodic orbit along its unstable direction, makes an excursion that reaches a distance of about 0.08 from it, with one return time of 5510, and comes back along the stable directions, so that $q_{25}$ is within $2.7\e{-11}$ of the periodic orbit's crossing point.
(This is a homoclinic orbit to a periodic orbit embedded in the attractor, not to the interior equilibrium; see the mechanism above.)
One trip along it takes 26 returns to the cross-section and about 51,200 time units.

We use h-sets in the sense of \citet{ZgliczynskiGidea2004}: $N_0$, centred on the periodic orbit's crossing point, and $H_j$, centred on $q_j$ ($j = 0, \dots, 24$).
Each is a parallelogram in the six-dimensional cross-section, the image of a cube under an affine map, with one expanding edge direction and five contracting ones.
The expanding direction is the periodic orbit's unstable direction transported along the homoclinic orbit, and the contracting directions span the kernel of its unstable left eigenvector transported backward, so that they lie close to the true stable directions.
The half-widths are $2\e{-8}$ in the expanding direction ($3\e{-8}$ for $H_{18}$) and $5\e{-9}$ in the contracting ones ($10^{-9}$ for $H_{16}$).
For each h-set, we split it into two halves along the expanding direction and enclose the image of each half under the flow, up to the next return to the cross-section, as a polynomial of degree 2 in the expanding coordinate, plus a linear term in the contracting coordinates and an interval remainder (the same image of $N_0$ is checked against both $N_0$ and $H_0$).
To do this we use CAPD \citep{Kapela2021}: a Taylor method of order 20 for the polynomial part, restarted every 5 time units, with a Lagrange remainder from a higher-order jet, and Lohner-type enclosures of the derivative for the contracting directions and the remainder.
The trajectory passes through a fixed sequence of intermediate sections, chosen once for each h-set from its centre, so that the map on each h-set is a single continuous map, a composition of section-to-section maps of the flow; the derivative at each landing on a section is computed in closed form (the derivative of the flow plus a rank-one correction for the variable landing time), which keeps the enclosures from growing at each landing.
All arithmetic is interval arithmetic with directed rounding, and the fitnesses are rational numbers enclosed in intervals.
We then check two conditions in the coordinates of the target h-set: no point of the image that lies within the target's extent in the expanding direction reaches the target's faces in the contracting directions, and the images of the two expanding ends of the source lie beyond opposite ends of the target.
By Theorem~16 of \citet{ZgliczynskiGidea2004}, these conditions imply a covering relation (of degree $\pm 1$).
All 27 covering relations, $N_0 \Rightarrow N_0$ and $N_0 \Rightarrow H_0 \Rightarrow \dots \Rightarrow H_{24} \Rightarrow N_0$, hold, with the images reaching at most 0.28 of the target's half-width in the contracting directions.
The computation consists of 52 independent pieces (two halves for each h-set) and took about 30 core-hours, including the first-return check below.

To state what is proved, call $N_0 \Rightarrow N_0$ loop A (one return) and $N_0 \Rightarrow H_0 \Rightarrow \dots \Rightarrow H_{24} \Rightarrow N_0$ loop B (26 returns).
For a closed chain of covering relations $N_0 \Rightarrow N_1 \Rightarrow \dots \Rightarrow N_k = N_0$, each with its own continuous map, Theorem~9 of \citet{ZgliczynskiGidea2004} gives a point of $N_0$ whose successive images lie in the interiors of $N_1, \dots, N_k$ and which returns to itself; their Corollary~12 gives the same for infinite chains, without the return (it is stated for chains infinite in both directions, but for one-sided ones it also follows from Theorem~9: every finite string of loops is a closed chain, and the sets of points of $N_0$ that follow longer and longer strings are nested, nonempty, and compact).
Each h-set comes with one continuous map (its route), which is used whenever the chain passes through that h-set, so $N_0$ has the same map whether it is followed by $N_0$ or by $H_0$.
So every periodic sequence of A's and B's is followed by a periodic orbit of the flow, and every infinite sequence by a trajectory.
Each route map is the first return to the cross-section.
In the same interval computation, we enclose the trajectories of the whole h-set on every sub-step and check that each enclosure either misses the cross-section or crosses it only with $\log(\freq_{ABc}/\freq_{ABC})$ decreasing; the exceptions are the start, where the ratio is increasing away from the cross-section, and the final landing, which approaches the cross-section from below with the ratio increasing.
(A control run with the cross-section moved to $-7.60$, which the trajectories cross upward shortly before they return, fails this check, as it should.)
So the successive returns of a trajectory are determined by the trajectory itself, and different sequences give different trajectories.
The sequence of loops can be read off the returns: $H_2, \dots, H_{22}$ are disjoint from $N_0$ (by at least $2.3\e{-8}$ in the maximum norm, checked in exact arithmetic from the numbers that define the h-sets), and four returns after the start of a loop a trajectory is in $H_3$, at least $1.26\e{-7}$ from the centre of $N_0$, if the loop is B, and in $N_0$, $H_0$, $H_1$, or $H_2$, all within $7.8\e{-8}$ of it, if the loop is A.
We do not claim a bound on the topological entropy, hyperbolicity of the chaotic set, or that it attracts typical trajectories.

\section{Comparison with diploid models, and further open questions}
\label{S-si:diploid}

The main text compares our results with diploid models only briefly; here is the longer comparison.
Stable cycles under constant diploid viability selection were found decades ago \citep{Akin1982, Hastings1981, HofbauerIooss1984}, and diploid models routinely have stable polymorphisms through over- or underdominance in fitness, including the dominance in fitness induced by stabilizing selection on an additive trait \citep{GavriletsHastings1993}.
But these examples rely on dominance, and on epistasis that cannot be written as a sum (or product) of haplotype fitnesses.
They also assume no position effects, i.e., the double heterozygotes $AB/ab$ and $Ab/aB$ have the same fitness \citep[][Sect.~II.1.4]{Burger2000}, whereas in diploids, selection on haplotypes with epistasis necessarily comes with position effects (in continuous time, two-locus haplotype-additive fitnesses without position effects are additive across loci, so that mean fitness always increases, as it does for additive fitnesses in discrete time; \citealp{Ewens1969}).
\citet{KirzhnerEtAl1998}, who found chaos under cyclically varying selection, cite only the limit cycles of \citet{Akin1979} and \citet{Hastings1981} as complex dynamics under constant selection.
When selection and recombination are weak, a stable cycle of the continuous-time model should persist as an attracting closed invariant curve of the discrete-generation model \citep[cf.][]{Akin1982, HofbauerIooss1984}, as we observed for one example (Section~\ref{S-si:robustness}); what happens with strong selection and recombination, where the continuous-time approximation breaks down, is open.
Fluctuating selection can maintain variation in two-locus haploid models \citep{KirzhnerEtAl1994, NovakBarton2017}; whether it interacts with the feedback mechanism described here is also open.
\end{document}